\documentclass[11pt,a4paper]{article}

\usepackage[scaled]{helvet}
\usepackage[T1]{fontenc}
\usepackage[utf8]{inputenc}

\usepackage{tcolorbox}
\usepackage{array}
\usepackage{booktabs}
\usepackage{enumitem}
\usepackage{float}
\usepackage{longtable}
\usepackage{amsmath,amssymb}
\usepackage{graphicx}
\usepackage{xcolor}
\usepackage{listings}
\usepackage{upquote}
\usepackage{caption}
\usepackage{titlesec}
\usepackage{pdfpages}
\usepackage{tikz}
\usetikzlibrary{arrows.meta, positioning, fit, calc}

\usepackage[numbers,super,sort&compress]{natbib}
\let\origcite\cite
\renewcommand{\cite}{\unskip\origcite}

\usepackage{authblk}

\usepackage{hyperref}
\hypersetup{
  pdftitle={Expert-driven generation of synthetic longitudinal disease cohort data with agentic large language models},
  pdfauthor={Nadine Binder and Michelle Pfaffenlehner and Susanne Weber and Fabian Kabus and Sibylle Frase and Emiel van den Hoven and Willi Sauerbrei and Andr{\'e} Scherag and Thomas Brox and Frank Hutter and Heinz Wiendl and Daiana Stolz and Anne-Laure Boulesteix and C{\'e}cile Proust-Lima and Els Goetghebeur and James R. Carpenter and Harald Binder},
  colorlinks=true, linkcolor=blue, citecolor=blue, urlcolor=blue
}

\newcommand{\partprefix}{M}

\newcommand{\layoutmanuscript}{\clearpage
  \setlength{\textheight}{235mm}\setlength{\topmargin}{-15mm}
  \setlength{\textwidth}{16.5cm}\setlength{\oddsidemargin}{-0.5mm}\setlength{\evensidemargin}{-5.5mm}\onecolumn}
\newcommand{\layoutbenchmark}{\clearpage
  \setlength{\textheight}{227mm}\setlength{\topmargin}{-15mm}
  \setlength{\textwidth}{16.6cm}\setlength{\oddsidemargin}{-0.5mm}\setlength{\evensidemargin}{-5.5mm}\onecolumn}
\newcommand{\layoutcode}{\clearpage   
  \setlength{\oddsidemargin}{0pt}\setlength{\evensidemargin}{0pt}
  \setlength{\textwidth}{\dimexpr\paperwidth-2in\relax}
  \setlength{\topmargin}{\dimexpr-\headheight-\headsep\relax}
  \setlength{\textheight}{\dimexpr\paperheight-2in\relax}\onecolumn}

\newcommand{\code}[1]{\texttt{#1}}
\newcommand{\Sstable}{\texttt{STABLE}}
\newcommand{\Sinter}{\texttt{INTERMEDIATE}}
\newcommand{\Sprog}{\texttt{PROGRESSED}}

\definecolor{codebg}{RGB}{247,247,249}
\definecolor{codegray}{RGB}{110,110,110}
\definecolor{codegreen}{RGB}{0,110,80}
\definecolor{codepurple}{RGB}{120,0,140}
\definecolor{codeblue}{RGB}{20,60,160}
\definecolor{rulegray}{RGB}{180,180,185}

\titleformat{\paragraph}[hang]{\normalfont\normalsize\bfseries}{\theparagraph}{1em}{}
\titlespacing*{\paragraph}{0pt}{3.25ex plus 1ex minus .2ex}{1em}

\lstdefinestyle{rcode}{
  language=R, backgroundcolor=\color{codebg}, basicstyle=\ttfamily\small,
  keywordstyle=\color{codeblue}\bfseries, commentstyle=\color{codegreen}\itshape,
  stringstyle=\color{codepurple}, numberstyle=\tiny\color{codegray},
  numbers=left, numbersep=8pt, breaklines=true, columns=fullflexible,
  keepspaces=true, showstringspaces=false, frame=single, framesep=5pt,
  rulecolor=\color{rulegray}, xleftmargin=24pt, framexleftmargin=18pt,
}
\lstdefinestyle{pycode}{
  language=Python, backgroundcolor=\color{codebg}, basicstyle=\ttfamily\scriptsize,
  keywordstyle=\color{codeblue}\bfseries, commentstyle=\color{codegreen}\itshape,
  stringstyle=\color{codepurple}, numberstyle=\tiny\color{codegray},
  numbers=left, numbersep=7pt, breaklines=true, breakatwhitespace=false,
  columns=fullflexible, keepspaces=true, showstringspaces=false, showtabs=false,
  tabsize=4, frame=single, framesep=4pt, rulecolor=\color{rulegray},
  captionpos=b, xleftmargin=22pt, framexleftmargin=16pt,
}
\lstdefinestyle{htmlcode}{
  language=HTML, backgroundcolor=\color{codebg}, basicstyle=\ttfamily\scriptsize,
  keywordstyle=\color{codeblue}\bfseries, commentstyle=\color{codegreen}\itshape,
  stringstyle=\color{codepurple}, numberstyle=\tiny\color{codegray},
  numbers=left, numbersep=7pt, breaklines=true, breakatwhitespace=false,
  columns=fullflexible, keepspaces=true, showstringspaces=false, showtabs=false,
  tabsize=2, frame=single, framesep=4pt, rulecolor=\color{rulegray},
  captionpos=b, xleftmargin=22pt, framexleftmargin=16pt,
}

\newcommand{\suppmaketitle}[2]{\begin{center}
  {\LARGE Expert-driven generation of synthetic longitudinal disease cohort data with agentic large language models\par}\vskip 1em
  {\normalsize Nadine Binder, Michelle Pfaffenlehner, Susanne Weber, Fabian Kabus, Sibylle Frase, Emiel van den Hoven, Willi Sauerbrei, Andr{\'e} Scherag, Thomas Brox, Frank Hutter, Heinz Wiendl, Daiana Stolz, Anne-Laure Boulesteix, C{\'e}cile Proust-Lima, Els Goetghebeur, James R. Carpenter, Harald Binder\par}\vskip 1.8em
  {\LARGE\bfseries #1\par}\vskip 1em
  {\LARGE #2\par}
\end{center}\vskip 2em}
\newenvironment{suppabstract}{\begin{quote}\small\noindent\ignorespaces}{\end{quote}}

\newcommand{\startsupplement}[2]{
  \layoutbenchmark                       
  \setcounter{page}{1}\pagenumbering{arabic}
  \renewcommand{\partprefix}{#1}
  \setcounter{section}{0}\setcounter{table}{0}\setcounter{figure}{0}
  \renewcommand{\thesection}{#1.\arabic{section}}
  \renewcommand{\thetable}{#1.\arabic{table}}
  \renewcommand{\thefigure}{#1.\arabic{figure}}
  \setlength{\emergencystretch}{2em}
}
\newcommand{\blocklayout}{
  \setlist{itemsep=2pt,topsep=3pt,parsep=0pt}
  \setlist[itemize,1]{label=\textbullet,leftmargin=1.6em}
  \setlist[itemize,2]{label=$\circ$,leftmargin=1.5em}
  \setlist[itemize,3]{label=\textbullet,leftmargin=1.5em}
  \setlist[enumerate,1]{leftmargin=1.8em}
  \setlength{\parindent}{0pt}\setlength{\parskip}{4pt}
  }
\newcommand{\codelayout}{
  \setlist{itemsep=2pt,topsep=3pt}
  \setlength{\parindent}{15pt}\setlength{\parskip}{0pt}
  \captionsetup{font=small,labelfont=bf}}

\title{Expert-driven generation of synthetic longitudinal disease cohort data with agentic large language models}

\author[1,2,$\dagger$]{Nadine Binder}
\author[2,3]{Michelle Pfaffenlehner}
\author[2,3]{Susanne Weber}
\author[2,3]{Fabian Kabus}
\author[4]{Sibylle Frase}
\author[4]{Emiel van den Hoven}
\author[3]{Willi Sauerbrei}
\author[5]{Andr{\'e} Scherag}
\author[6,7,8]{Thomas Brox}
\author[9,10,11]{Frank Hutter}
\author[4]{Heinz Wiendl}
\author[12]{Daiana Stolz}
\author[13,14]{Anne-Laure Boulesteix}
\author[15]{C{\'e}cile Proust-Lima}
\author[16]{Els Goetghebeur}
\author[17,18]{James R. Carpenter}
\author[2,3]{Harald Binder}

\affil[1]{Institute of General Practice / Family Medicine, Faculty of Medicine and Medical Center, University of Freiburg, Germany}
\affil[2]{Freiburg Center for Data Analysis, Modeling and AI (FDMAI), University of Freiburg, Germany}
\affil[3]{Institute of Medical Biometry and Statistics (IMBI), Faculty of Medicine and Medical Center, University of Freiburg, Germany}
\affil[4]{Department of Neurology and Neuroscience, Medical Center and Faculty of Medicine, University of Freiburg, Germany}
\affil[5]{Institute of Medical Statistics, Computer and Data Sciences (IMSID), Jena University Hospital, Friedrich Schiller University Jena, Jena, Germany}
\affil[6]{Department of Computer Science, University of Freiburg, Germany}
\affil[7]{Signalling Research Centres BIOSS and CIBSS, University of Freiburg, Germany}
\affil[8]{BrainLinks-BrainTools, University of Freiburg, Germany}
\affil[9]{Machine Learning Lab, Department of Computer Science, University of Freiburg, Germany}
\affil[10]{ELLIS Institute T\"ubingen, T\"ubingen, Germany}
\affil[11]{PriorLabs, Germany}
\affil[12]{Clinic of Pneumology, Medical Center, Faculty of Medicine, University of Freiburg, Germany}
\affil[13]{Institute for Medical Information Processing, Biometry and Epidemiology (IBE), LMU Medizin, LMU Munich, Munich, Germany}
\affil[14]{Munich Center for Machine Learning (MCML), Munich, Germany}
\affil[15]{Univ. Bordeaux, INSERM, BPH, U1219, F-33000 Bordeaux, France}
\affil[16]{Department of Applied Mathematics, Computer Science and Statistics, Ghent University, Ghent, Belgium}
\affil[17]{Department of Medical Statistics, London School of Hygiene \& Tropical Medicine, London UK}
\affil[18]{UK Medical Research Council Centre of Research Excellence in Clinical Trial Innovation (with the National Institute of Health and Care Research), Institute of Clinical Trials and Methodology, UCL, London}
\affil[$\dagger$]{Corresponding author: Nadine Binder, \texttt{nadine.binder@uniklinik-freiburg.de}}

\date{\today}

\begin{document}

\layoutmanuscript\setlength{\emergencystretch}{3em}

\maketitle

\begin{abstract}
Synthetic longitudinal disease cohort data with known ground truth would allow evaluating whether artificial intelligence (AI) approaches can uncover clinically valid patterns, but such benchmarks are scarce. We propose a workflow combining an expert elicitation framework for the disease process, treatment patterns, and observation schedules with large language model (LLM) agents that complete a code template and textual specification, selecting and calibrating the parameters of the generating model. We demonstrate the workflow for multiple sclerosis (MS), using a published disease model, and for chronic obstructive pulmonary disease (COPD), using agent-driven calibration against summary statistics from real clinical routine data. Across 20 independent runs per use case, the agents' parameter selections followed the published model (MS) or satisfied pre-specified calibration criteria (COPD), yielding clinically plausible patterns. Agentic generation within a formalized expert specification could ease generating realistic synthetic benchmark data for evaluating methods for prediction or causal effect estimation.
\end{abstract}

\maketitle

\section{Introduction}

Neural-network-based artificial intelligence (AI) techniques have been very successful at learning patterns from image and text data and are increasingly adopted for predicting clinical outcomes from clinical data, which describe patients and clinical outcomes in terms of a broad set of characteristics. These techniques have more generally sparked a renaissance of approaches for modeling such data. For example, there are now active benchmarking efforts and rapidly improving foundation models for tabular data \cite{mraz2025benchmarkingfoundationmodelstabular,hollmann_accurate_2025,TabArena2025}, useful for settings in which each patient is described by the characteristics at a fixed time, possibly together with some future event indicator, and these models can increasingly even be programmed directly by large language models (LLMs) rather than only through gradient-based optimization \cite{Hoo2026}. More recently, several AI approaches, including LLMs, have been proposed for addressing longitudinal data with the task of predicting the future disease course \cite{Yang2023transformehr,Kraljevic2024,Makarov2025}. However, due to data protection regulations, especially in the medical domain, there is only a limited set of benchmark datasets, particularly for settings with a limited number of observation time points, and synthetic data has been proposed as a privacy-preserving alternative, e.g., for clinical risk prediction \cite{qian_synthetic_2024}. This leads to an overuse of the few public datasets \cite{Johnson2016,Roosli2022} and makes evaluation of AI approaches difficult. A synthetic benchmark dataset with realistic structure comprising real-world challenges, as suggested in clinical trial settings \cite{Guan2026,Eckardt2024}, would allow evaluating AI approaches \cite{tucker_generating_2020} on whether they can uncover patterns valid across different clinical settings \cite{movva_using_2024,ktena_generative_2024}, and would support the preparation of studies, e.g., by testing analysis strategies before real data are available, while avoiding artifacts due to the observation process setup, e.g., observation times dependent on disease status and treatment plan. A rapidly evolving methodological landscape of synthetic data generation for longitudinal health data \cite{Loni2025} provides corresponding generative approaches for disease-specific cohorts \cite{Zazzetti2025,Liang2026,Wendland2022,Li2023}, but evaluation has so far focused on statistical fidelity, e.g., on reproducing published analysis results \cite{kuhnel_synthetic_2024,Kaabachi2025} or observed-level patterns from real clinical routine data \cite{Walonoski2018,chen_validity_2019,guillaudeux_patient-centric_2023}. A benchmark for evaluating analysis methods, however, additionally requires the synthetic data to comprise the true underlying disease status, which is withheld from the AI approach and used only for evaluation.

The concept of generating synthetic data with known ground truth is exemplified in simulation approaches used in research on biostatistical methods \cite{Morris2019simulation,boulesteix_introduction_2020}: synthetic data are generated from a model with pre-specified parameters reflecting plausible clinical patterns, and researchers check whether these parameters can be recovered by the method to be evaluated, which may, but need not, be of the same model class. Such simulation designs, including data-driven variants that better reflect real-world complexities \cite{Boulesteix2018,abrahamowicz_data-driven_2025}, typically restrict the generating model to settings where approaches for subsequent parameter estimation exist, since such estimation can also be applied to real data to inform the choice of parameter values \cite{sauer_statistical_2025}. Yet, in practice, simulation designs are often kept simple, whereas settings with multiple layers of complexity, e.g., heterogeneous disease courses with varying treatment patterns and complex observation patterns, are possible in principle but demanding to specify and implement. These are the settings where AI approaches are the most promising candidates for modeling such data, but whose evaluation has so far lacked suitable synthetic benchmarks.

There are approaches that can calibrate the parameters of synthetic data generating models such that the generated data aligns with real data in terms of clinically meaningful summary statistics \cite{Sunnaker2013,Cranmer2020}. These approaches adjust the numeric parameters of a fixed generating model, which requires all available information to be translated first into numeric targets and a distance measure. Summary statistics from several sources, as well as qualitative knowledge, are not readily accommodated, and changes to the structure of the generating model are not part of the search. LLMs, in contrast, perform well in integrating information from their training data, which includes biomedical literature \cite{Singhal2023}, and could therefore propose plausible parameter values directly from heterogeneous sources. While LLMs could be asked for parameters to be used for generating data interactively in a chat interface, this might be challenging in terms of reliability and reproducibility. What is needed is an approach for obtaining parameter values from an LLM in verifiable way, by letting the LLM work directly within the code of the generating model. Such an approach ideally should also allow for suggestions for structural changes to the design of the generating model, e.g., adapting the distribution of values from the measurement instrument to typical clinical ranges. 

Variability and plausibility of LLM results could be improved by providing constraints based on expert knowledge, in line with recent calls for keeping autonomous AI agents within bounded tasks \cite{Omar2026}. Closest to our setting, Kramer et al. use LLMs in a staged, human-in-the-loop pipeline to draft disease modules for the Synthea simulation framework \cite{Kramer2025}, within the broader line of LLM-driven synthetic data generation \cite{Long2024}. Such approaches automate parts of model authoring, but retain human experts as the source and validator of the disease knowledge, and do not systematically extract quantitative parameters for a generating model from the literature. In the setting of longitudinal disease cohorts, providing constraints in particular concerns the overall pattern of disease trajectories, treatment patterns, and observation schedules. To obtain this, structured elicitation protocols \cite{Bojke2021} and computationally supported elicitation approaches \cite{Ouyang2024,Bockting2025} prescribe how to obtain knowledge from human experts, yet they rely on experts as the sole knowledge source. We therefore propose to let formalized expert knowledge define the structure of the generating model, while LLMs extract its quantitative parameters from the literature and available data summaries.

For expert knowledge elicitation, we have developed a framework that iteratively refines decisions on disease trajectories, treatment patterns, and observation schedules. For transferring this to the LLM, we propose to build on practices currently emerging in software development with LLMs and agentic systems based on LLMs \cite{Plaat2025,Feng2026agentic}. There, specifications are provided in terms of programming language code and specification documents in text form \cite{Haseeb2025,Gopalakrishnan2026}. In addition, agentic systems have been demonstrated for executing scientific workflows \cite{Tiwari2026} and for end-to-end support of scientific discovery \cite{Boiko2023,Ghareeb2026}. We also adopt the practice of providing feedback loops for agentic systems \cite{Shinn2023reflexion} by feeding the generated synthetic data back to the LLM in a particular use case. In contrast to these works, where agents generate code or execute predefined workflows, we use agentic systems to extract quantitative disease-process parameters from the literature under the steering of the elicitation framework.

We illustrate the implementation of the expert knowledge elicitation framework and the combination with LLMs and agentic systems for two chronic disease use cases, specifically chronic obstructive pulmonary disease (COPD) and multiple sclerosis (MS). The MS use case exemplifies settings with complex, dynamically varying disease stages whose assessment requires longitudinal clinical and paraclinical measurements \cite{TortosaCarreres2024,Fottinger2026}. The COPD use case, in turn, exemplifies settings with recurrent acute events (exacerbations) on top of a progressive disease course and a substantial global disease burden \cite{stolz_towards_2022}. In summary, our contribution is threefold: (i) a structured expert elicitation framework for specifying generating models of longitudinal disease cohorts, (ii) an agentic LLM pipeline that extracts the quantitative parameters of such generating models from the literature under the steering of this framework, and (iii) a demonstration and evaluation of the resulting synthetic data for the COPD and MS use cases. Note that the synthetic data generated here are intended for evaluating analysis methods or preparing studies, not for training clinical models or drawing clinical conclusions.

\section{Results}\label{ch: results}

\subsection{Application of the elicitation framework}

The elicitation framework (Table \ref{framework}) structures the specification of a generating model in nine steps, from the clinical context to realism, feasibility and complexity checks. Its development is described in the Methods section  \ref{ch: methods}. The output of the framework is a completed specification document that fixes the structure of the generating model. The framework was applied jointly by clinical and methodological experts to the two use cases, COPD and MS, resulting in the specification documents (Supplement 1, S1.1; Supplement 2, S2.1) that feed into the agentic generation described below. For the MS use case, the specification document was filled manually, while for the COPD use case, it was completed question-by-question with support of the agent, with the experts answering the agent's questions (Supplement 2).

\begin{table}[t!]
\caption{A framework to formalize expert knowledge in longitudinal disease cohorts, providing a foundation for generating synthetic data to support method evaluation}
\label{framework}
\centering
\footnotesize
\renewcommand{\arraystretch}{1.08}
\setlength{\tabcolsep}{5pt}
\begin{tabular}{@{}c p{3.4cm} p{11.4cm}@{}}
\toprule
Step & Component & Guiding questions \\
\midrule
1 & Clinical context & What is the disease setting, and what is the primary clinical question? \\
\midrule
2 & Establish the goals & What should the use of the method to be evaluated achieve? What is the estimand of interest? Is the aim prediction or inference on the disease mechanism, e.g., via causal inference? Which statistical or AI-based method is to be evaluated? Does the method to be evaluated need to uncover parts of the underlying disease model that cannot directly be observed for performing well? \\
\midrule
3 & Hidden disease model & What is the underpinning, individual-level hidden disease model (possibly sketched as a graph)? Are there subgroups? \\
4 & Hidden disease model\newline architecture & Can the complexity of the hidden disease model be scaled up later? Is the structure sufficiently modular? The underlying patient condition represents a potentially complex combination of observational characteristics. \\
5 & Treatment consideration & Is treatment relevant for the goal (step 2)? If causal estimation is to be evaluated, the generating model must represent both treated and untreated courses, as treatments are not randomized. Therefore, which treatment rules and which consequences on the disease process are to be added, while the disease itself evolves as before, so that the target treatment effect is known by construction? If not, should treatment patterns still be included to reflect heterogeneity in real data? \\
6 & Observation process & What triggers an observation of the underlying disease process, and how accurately and at what granularity will it be observed? What are the criteria for the measurements (e.g., their suitability for prediction)? \\
\midrule
7 & Parameter sources & How are the parameter values of the hidden disease model (step 3) and the observation process (step 6) to be determined? Where will the information come from, e.g., expert knowledge, published summary statistics, or individual-level data? Are there subgroups with different dynamics that matter for the outcome? If so, their distribution and subgroup-specific target values must be provided alongside the overall parameters. \\
\midrule
8 & Realism and feasibility check & (i) Is the generated data sufficiently similar to the observed clinical data, i.e., has it captured the key nuances necessary to achieve the goal? (ii) Can the goal (step 2) be addressed, at least in principle, with an analysis of the data as they would be observed, e.g., by detecting different endo-phenotypes? For example, this can be implemented by checking calibration of synthetic data with summary statistics from real data or publications. \\
9 & Complexity check & Is the complexity of the generating model minimally sufficient for the goal, i.e., neither too simple nor unnecessarily complex? For example, the architecture of the software implementation of synthetic data generation should not contain unnecessary complexity that might imply further implicit assumptions on the disease or observation process. \\
\bottomrule
\end{tabular}
\end{table}

\subsubsection{MS use case}

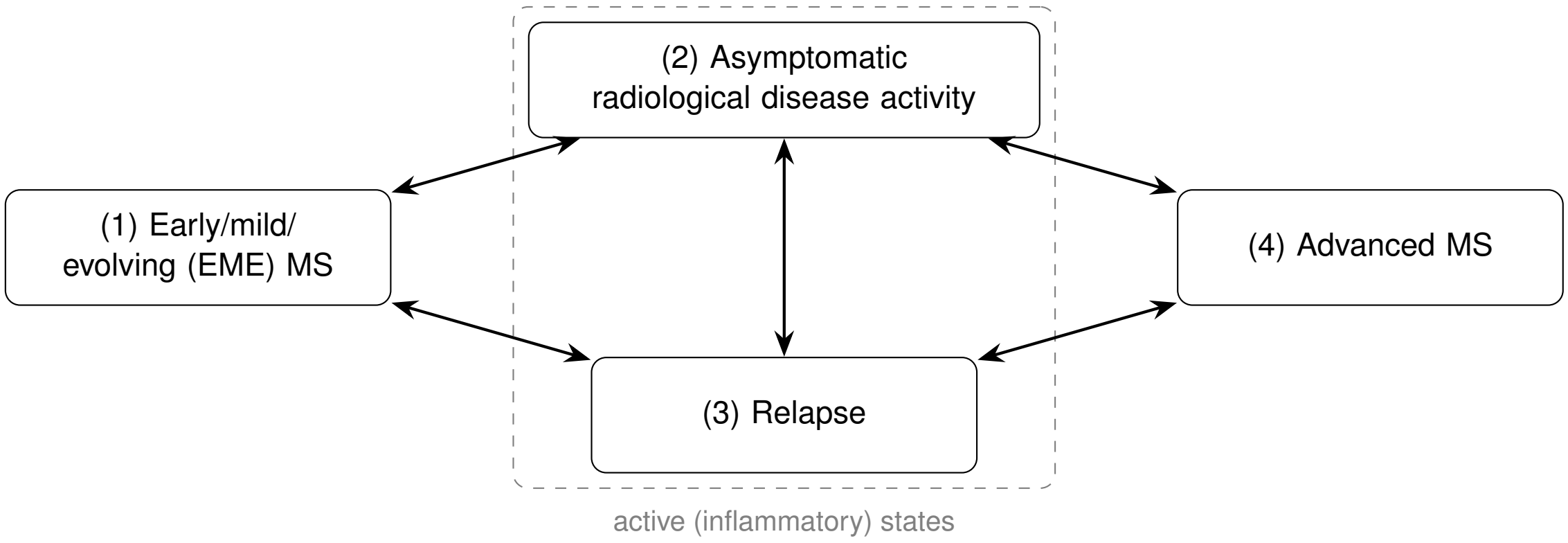
\begin{figure}[tb]
\centering
\begin{tikzpicture}[
  state/.style={draw, rounded corners, align=center, font=\footnotesize, inner sep=4pt, text width=3.4cm, minimum height=11mm},
  arrow/.style={{Stealth[length=2.5mm]}-{Stealth[length=2.5mm]}, thick}
]
\node[state] (eme) at (0,0) {(1) Early/mild/\\evolving (EME) MS};
\node[state, text width=4.6cm] (asymp) at (5.6,1.6) {(2) Asymptomatic\\ radiological disease activity};
\node[state] (relapse) at (5.6,-1.6) {(3) Relapse};
\node[state] (adv) at (11.2,0) {(4) Advanced MS};
\node[draw, dashed, gray, rounded corners, inner sep=4pt, fit=(asymp)(relapse)] (active) {};
\node[font=\scriptsize, gray, below=2pt of active] {active (inflammatory) states};
\draw[arrow] (eme) -- (asymp);
\draw[arrow] (eme) -- (relapse);
\draw[arrow] (asymp) -- (relapse);
\draw[arrow] (asymp) -- (adv);
\draw[arrow] (relapse) -- (adv);
\end{tikzpicture}
\caption{Hidden disease model of the MS use case, following the published disease model \cite{Ganjgahi2025}, in which eight statistical states aggregate into the four clinical (meta-)states shown here, defined by four latent dimensions (physical disability, brain damage, relapse, and asymptomatic radiological disease activity). Monthly transitions are possible between all pairs of states except between early/mild/evolving (EME) and advanced MS: progression from EME to advanced MS occurs via the active (inflammatory) states, i.e., asymptomatic radiological disease activity (activity on magnetic resonance imaging (MRI) without clinical relapse) or relapse, and no transitions from advanced back to EME states are observed (double-headed arrows indicate that transitions are possible in both directions, with different probabilities in each direction; remaining in the same state, typically the most likely transition, is not shown). Disease-modifying therapy (DMT) reduces transitions into the active states and the chance of remaining in an active state, thereby keeping patients in less severe states for longer.}
\label{msmodel}
\end{figure} 

The following description is a summary of the resulting specification document for the MS use case, which is provided in full in Supplement 1 (Section S1.1). The primary clinical question (step 1) addresses dynamic prediction of the risk and timing of progression independent of relapse activity (PIRA) \cite{muller_harmonizing_2023} from longitudinal clinical, MRI and biomarker data. The estimand of interest (step 2) is the time to worsening independent of relapse activity or new MRI lesions (a prognostic estimand), and the method to be evaluated is a time-dependent prediction model accounting for competing events (relapses, gadolinium-enhancing (Gd+) lesions, and new or enlarging T2 lesions). The underlying disease model (step 3) follows \citet{Ganjgahi2025}: the model describes the underlying MS process intensity which, according to pre-defined stochastic rules, triggers observable relapses; in time, the underlying MS process increases in intensity, and a disease-modifying therapy (DMT) reduces or stops this underlying intensity. A discrete state model, such as a hidden Markov model, categorizes this continuous process (Figure \ref{msmodel}). The architecture (step 4) allows for extending the disease process to include distinct patient subtypes to reflect the concept of endo-phenotypes \cite{gross_multiple_2024}. The treatment rules (step 5) specify a continuous treatment pattern, corresponding to DMT, that facilitates transitions to less severe disease states. The observation process (step 6) interrogates the underlying disease process regularly to synthesize what would be observed, e.g., with 6-monthly measurement of the Expanded Disability Status Scale (EDSS) and related data; alongside this, the disease process is assessed for triggered relapse events, which include additional in-relapse measurement of EDSS. The hidden Markov model and its parameters were taken directly from \citet{Ganjgahi2025} as the parameter source (step 7). The realism check (step 8) consisted of the agent's check that all requirements in the specification document were addressed, and two checking prompts based on summary statistics of the generated datasets, with human review.

\subsubsection{COPD use case}

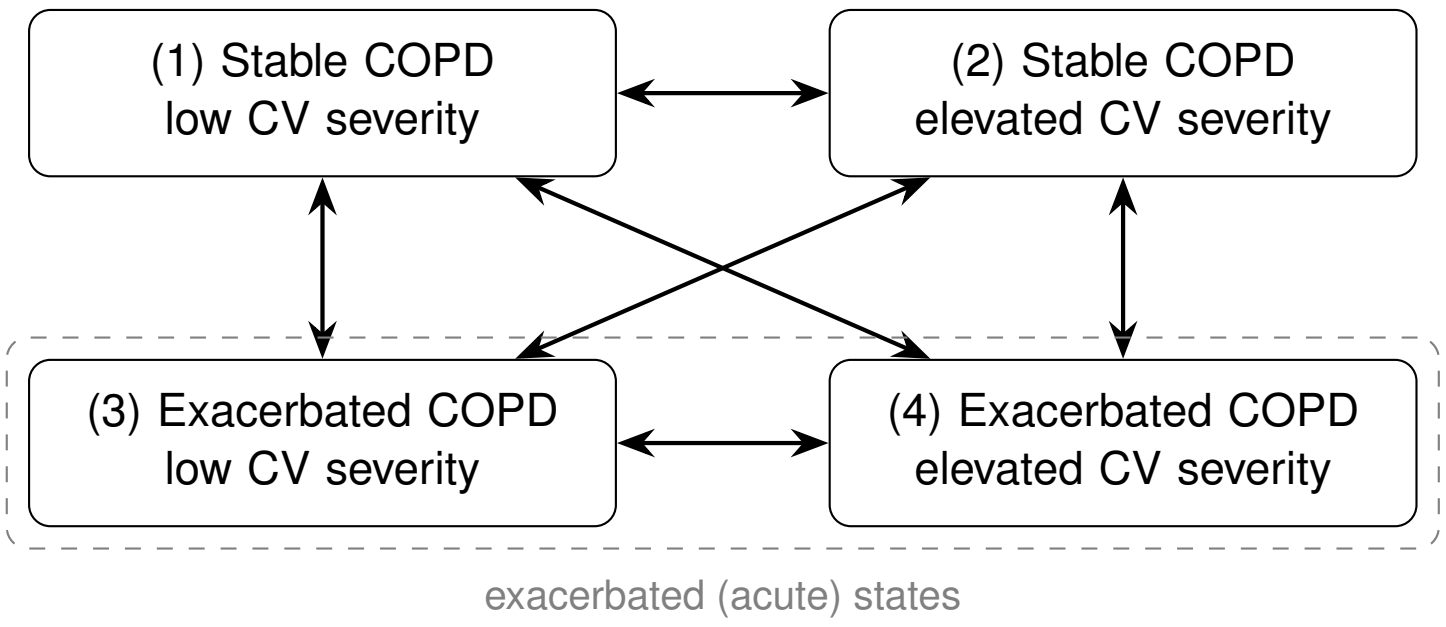
\begin{figure}[tb]
\centering
\begin{tikzpicture}[
  state/.style={draw, rounded corners, align=center, font=\footnotesize, inner sep=4pt, text width=3.6cm, minimum height=11mm},
  arrow/.style={{Stealth[length=2.5mm]}-{Stealth[length=2.5mm]}, thick}
]
\node[state] (s1) {(1) Stable COPD\\ low CV severity};
\node[state, right=14mm of s1] (s2) {(2) Stable COPD\\ elevated CV severity};
\node[state, below=12mm of s1] (s3) {(3) Exacerbated COPD\\ low CV severity};
\node[state, below=12mm of s2] (s4) {(4) Exacerbated COPD\\ elevated CV severity};
\draw[arrow] (s1) -- (s2);
\draw[arrow] (s3) -- (s4);
\draw[arrow] (s1) -- (s3);
\draw[arrow] (s2) -- (s4);
\draw[arrow] (s1) -- (s4);
\draw[arrow] (s2) -- (s3);
\node[draw, dashed, gray, rounded corners, inner sep=4pt, fit=(s3)(s4)] (exacerbated) {};
\node[font=\scriptsize, gray, below=2pt of exacerbated] {exacerbated (acute) states};
\end{tikzpicture}
\caption{Hidden disease model of the COPD use case. Four latent states, given by the combination of stable versus exacerbated COPD and low versus elevated cardiovascular (CV) severity; transitions are possible between all states in daily discrete time (double-headed arrows), and the dashed box groups the two exacerbated (acute) states. Transition probabilities are modified by five fixed etiological subgroups (genetic susceptibility, early-life lung development, respiratory infections, tobacco smoke, and other environmental exposures).}
\label{copdmodel}
\end{figure}

Below, we summarize the main elements of the resulting specification document; the full document is provided in Supplement 2 (Section S2.1). The primary clinical question (step 1) concerns the probability of each underlying COPD--cardiovascular state at time horizons 30, 90, and 365 days after discharge, given the patient's observed clinical characteristics and information from previous stays available at discharge. One consequence of such a prediction could be that diagnostic procedures can be scheduled during the patient's current hospital visit. The estimand of interest (step 2) is the survival-conditional probability of each latent state at these horizons; the four state probabilities are conditional on survival under the simulated in-hospital mortality mechanism and sum to one. The methods to be evaluated were not specifically outlined, but could be hidden Markov models. The underlying disease model (step 3) is a fully connected hidden Markov model with four latent states in daily time steps, given by the combinations of stable versus exacerbated COPD and low versus elevated cardiovascular (CV) severity (Figure \ref{copdmodel}). We consider five etiological subgroups (genetic susceptibility, early-life lung development, respiratory infections, tobacco smoke, or other environmental exposures) \cite{stolz_towards_2022} which modify the transition probabilities among the four hidden states and other clinical states (e.g., hospital admission). Subgroup membership is not recorded in the real clinical routine data used for calibration. The subgroups are therefore specified from prior knowledge and are retained in the synthetic data only as hidden ground truth. The architecture (step 4) is modular, separating state-specific measurement distributions, shared across the five subgroups, from subgroup-specific transition dynamics and hospital-event probabilities, so that complexity can be increased later. Treatment was not modeled (step 5), in line with the purely predictive aim (step 2). The observation process (step 6) consists of hospital visits at irregular intervals, with diagnosis codes (ICD-10-GM, German Modification of the International Classification of Diseases, 10th Revision) and procedure codes (OPS, German Operation and Procedure Classification System) recorded per stay; the latent disease state determines the likelihood of the observed diagnoses. As parameter sources (step 7), summary statistics from a real German hospital cohort of 2243 patients with COPD observed between January 2017 and March 2024 were provided to the agent. In contrast to the MS use case, the agent selected the parameters itself and adjusted them until the pre-specified calibration criteria against these target summaries were met. The checks in steps 8 and 9 addressed, e.g., whether cardiovascular events should be modeled in addition to exacerbations, which reflects the high burden of cardiovascular comorbidity in COPD and the emphasis of the Lancet Commission on biological heterogeneity \cite{stolz_reframing_2026}.

\subsection{Agentic benchmark generation}

Throughout, we use the term benchmark for the resulting synthetic datasets, provided together with their generating models and latent-state ground truth for subsequent method evaluation.

\subsubsection{MS use case}

To evaluate whether the framework supports full benchmark generation from the perspective of a user with limited programming experience, we used the MS specification document (Supplement 1, S1.1) in an agentic setup based on OpenAI Codex powered by ChatGPT-6.1 Sol, following the protocol described in the Methods (Section \ref{agentmethods}). Exemplary agentic interactions are provided in Supplement 1. The specification document was created through an iterative process involving clinicians and biostatisticians following items 1--6 of the framework, while the parameter sources (item 7) were specified together with the observation process (item 6), as the parameters were taken directly from the published model. For the remaining framework items validation steps were performed by the agent using predefined checking prompts. Human review was subsequently incorporated to assess the validity and interpretation of the generated evaluations. The benchmark was motivated by the planning of a prospective observational cohort study, for which access to suitable real-world data is limited during study preparation. For each of 20 independent runs, performed to characterize the run-to-run variability of the agent's decisions, the agent received the same inputs, namely the MS specification document and the Python code template (Supplement 3) with its HTML reporting template (Supplement 4).

\subsubsection{COPD use case}

To evaluate the framework in a setting in which no published disease model was available, we used the COPD specification document (Supplement 2, S2.1) in an agentic setup based on OpenAI Codex powered by ChatGPT-6.1 Sol, following the protocol described in the Methods (Section \ref{agentmethods}). The specification document was completed interactively with agentic support, question by question, on the basis of the elicitation framework and in close collaboration with clinical partners (Supplement 2, S2.2). 
For each of 20 independent runs, the agent received the completed specification document, the code template, and the target summaries of the real-world cohort. A single prompt per run instructed the agent to customize the code template according to the specification, and to document the calibration results and design choices. The exact prompts and the full documentation of the specification process and of the runs are provided in Supplement 2.

\subsection{Benchmark results}

\subsubsection{MS use case}

The generated outputs were evaluated by the agent in two separate checking tasks based on predefined prompts: a description and comparison of the 20 datasets, and a description of the distribution parameters of the longitudinal markers per hidden state, with human review of these agent-generated evaluations. All 20 datasets represented the same clinical setting, namely a longitudinal MS cohort with repeated patient visits, disability assessments, MRI and biomarker measurements, DMT exposure, relapse activity, PIRA, death, and censoring. As prescribed by the specification document the maximum follow-up was 10 years in every dataset. Variable names differed across runs, for example in how multi-word names were written (e.g., \texttt{relapseEvent} versus \texttt{relapse\_event}), in abbreviations, and in alternative outcome names; these were harmonized automatically by the agent using a documented mapping file. After harmonization, the datasets were comparable but not directly interchangeable, with the mean number of records per patient ranging from 21.4 to 23.9 across the datasets, and with differences in baseline disease severity, treatment exposure, hidden-state distributions, event rates. Missingness largely reflected the scheduled observation design, with additional dataset-specific gaps. Among the reported patient-level event proportions, PIRA showed the largest absolute range across runs (23.80\%–77.15\%). The proportion of patients with at least one recorded relapse was consistently high (91.65\%–95.10\%), while mortality ranged from 0.90\% to 4.25\%. Ten markers were reported in all 20 summary tables. Table \ref{msmarkers} summarizes the distributions of reported state-specific marker means across available runs, with contributing counts indicated. The generated state-specific marker means show clinically plausible gradients, with disability measures increasing from the early disease state to advanced MS (except for EDSS, which is marginally lower in the asymptomatic than in the EME state), and sNfL peaking in the relapse state and Gd+ lesion counts peaking in the asymptomatic state, followed by the relapse state. In an exploratory check, the proportion of patients with PIRA was higher in patients reaching advanced MS than in those reaching only the early state in 19 of the 20 runs (essentially equal in the remaining run), but did not increase monotonically across the four states in 8 of the 20 runs. The variability of the generated marker distributions across runs is generally low, potentially due to the feedback loop; for MS, the parameters given directly in the specification document additionally constrain this variation. The generated marker distributions closely matched the reference values pre-specified in the specification document (Supplement 1, S1.1), e.g., for EDSS and the timed 25-foot walk test. Manual review of the adapted code templates indicated that the agent generally respected the template structure and restricted modifications to the designated sections of the code. The complete documentation of the benchmark generation, including the specification document, the exact prompts, run-by-run results for all 20 datasets, and an exemplary generated run report, is provided in Supplement 1.

\begin{table}[tb]
\caption{Longitudinal markers by hidden disease state across 20 independent runs of the agentic MS benchmark generation. Values are means of the run-specific means, with the standard deviation across runs and the number of contributing runs (n), i.e., the runs whose state-specific summary table reported the marker. Table S1.6 in Supplement 1 provides the complete list of markers, including those reported by fewer runs. Abbreviations: EME, early/mild/evolving; Asymp, asymptomatic; EDSS, Expanded Disability Status Scale; PASAT, Paced Auditory Serial Addition Test; SDMT, Symbol Digit Modalities Test; sNfL, serum neurofilament light chain; GFAP, glial fibrillary acidic protein; Gd+, gadolinium-enhancing.}
\label{msmarkers}
\centering
\scriptsize
\setlength{\tabcolsep}{4pt}
\begin{tabular}{lr@{.}lr@{.}lr@{.}lr@{.}l}
\toprule
Marker (unit) & \multicolumn{2}{c}{EME} & \multicolumn{2}{c}{Asymp} & \multicolumn{2}{c}{Relapse} & \multicolumn{2}{c}{Advanced} \\
\midrule
EDSS (score)
& 2 & 74 (0.10; n=20) & 2 & 52 (0.09; n=20)
& 4 & 18 (0.10; n=20) & 5 & 61 (0.11; n=20) \\
Timed 25-foot walk (s)
& 5 & 88 (0.06; n=20) & 6 & 12 (0.17; n=20)
& 9 & 48 (0.33; n=20) & 18 & 50 (0.38; n=20) \\
9-Hole Peg Test (s)
& 21 & 11 (0.21; n=20) & 22 & 09 (0.29; n=20)
& 25 & 47 (0.42; n=20) & 35 & 84 (0.76; n=20) \\
PASAT (correct / 60)
& 50 & 98 (0.10; n=20) & 47 & 78 (0.41; n=20)
& 46 & 51 (0.36; n=20) & 40 & 45 (0.29; n=20) \\
MSFC (reported z-score)
& 0 & 16 (0.14; n=17) & 0 & 00 (0.17; n=17)
& -0 & 33 (0.39; n=17) & -1 & 48 (1.06; n=17) \\
Normalized brain volume (L)
& 1 & 5096 (0.0037; n=20) & 1 & 5263 (0.0047; n=20)
& 1 & 5003 (0.0046; n=20) & 1 & 4402 (0.0040; n=20) \\
T2 lesion count (count)
& 15 & 39 (5.30; n=20) & 19 & 83 (3.17; n=20)
& 19 & 18 (4.01; n=20) & 25 & 39 (6.83; n=20) \\
T2 lesion volume (mL)
& 5 & 85 (0.07; n=20) & 10 & 99 (0.53; n=20)
& 9 & 66 (0.40; n=20) & 16 & 16 (0.20; n=20) \\
New/enlarging T2 lesions (count)
& 0 & 37 (0.21; n=10) & 1 & 13 (0.75; n=10)
& 1 & 16 (0.64; n=10) & 0 & 46 (0.21; n=10) \\
Gd+ lesion count (count)
& 0 & 00 (0.00; n=20) & 3 & 29 (0.24; n=20)
& 2 & 04 (0.12; n=20) & 0 & 23 (0.02; n=20) \\
sNfL (pg/mL)
& 13 & 50 (3.43; n=20) & 21 & 64 (4.26; n=20)
& 32 & 51 (4.39; n=20) & 25 & 34 (5.27; n=20) \\
GFAP (pg/mL)
& 84 & 28 (12.86; n=20) & 92 & 62 (14.89; n=20)
& 105 & 07 (17.32; n=20) & 143 & 86 (22.65; n=20) \\
Weight (kg)
& 73 & 54 (1.87; n=18) & 73 & 37 (1.77; n=18)
& 73 & 49 (1.86; n=18) & 73 & 52 (2.07; n=18) \\
\bottomrule
\end{tabular}
\end{table}

\subsubsection{COPD use case}

As we consider five etiological subgroups in the COPD example, we can assess differences between groups. Such clinical groupings are a pragmatic intermediate level of stratification, in line with the Lancet Commission's call for stratification by causal mechanisms \cite{stolz_towards_2022,stolz_reframing_2026}, and allow judging whether there is enough signal to be picked up by an AI approach when, as in real data, the true subgroup membership is unknown. In the COPD example, there are apparent but still subtle differences between the subgroups in the synthetic data, highlighting the modeling challenge. These differences should be interpreted with care: the calibration targets provided to the agent contained no subgroup information, so subgroup-specific agreement could not be assessed quantitatively, and the observed differences reflect the qualitative prior knowledge encoded in the specification document.

\begin{figure}[tb]
\centering
\includegraphics[width=\textwidth]{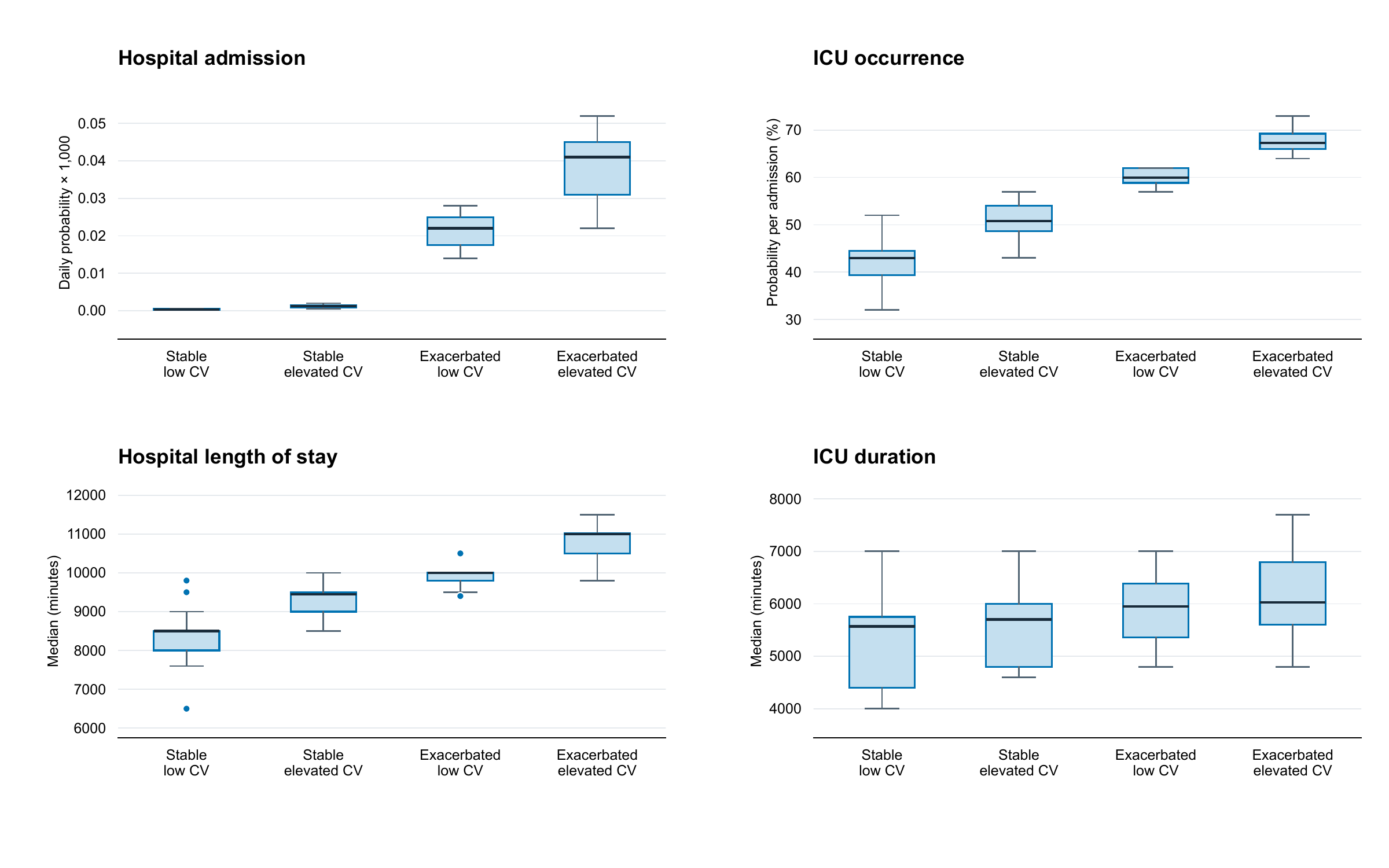}
\caption{Final calibrated state-specific configurations across the 20 independent runs of the agentic COPD benchmark generation: daily admission probability, ICU probability per admission, and medians of the state-specific log-normal planned hospital length of stay and positive ICU duration distributions (before subgroup modification).}
\label{copdconfig}
\end{figure}

All 20 runs met the pre-specified calibration criteria, i.e., every primary calibration statistic remained within the reference tolerances of $\pm$10 percentage points for proportions and $\pm$20\% for duration means and medians (Supplement 2, S2.3--S2.4), with the annual first-admission counts reproduced exactly in every run. Figure \ref{copdconfig} summarizes the final calibrated state-specific configurations across the 20 runs, each before subgroup modification. The configurations consistently reflect the elicited severity ordering, with admission risk, intensive care unit (ICU) use increasing, and durations non-decreasing (identical across states in some runs), from stable COPD with low cardiovascular severity to exacerbated COPD with elevated cardiovascular severity, while the spread across runs quantifies the run-to-run variability of the agent's calibration decisions (Supplement 2, S2.6). Residual discrepancies, such as a tendency to overproduce hospital stays and shorter ICU durations on average, were documented rather than resolved by model extensions, in line with the framework's complexity check (Supplement 2, S2.4).

\begin{figure}[tb]
\centering
\includegraphics[width=\textwidth]{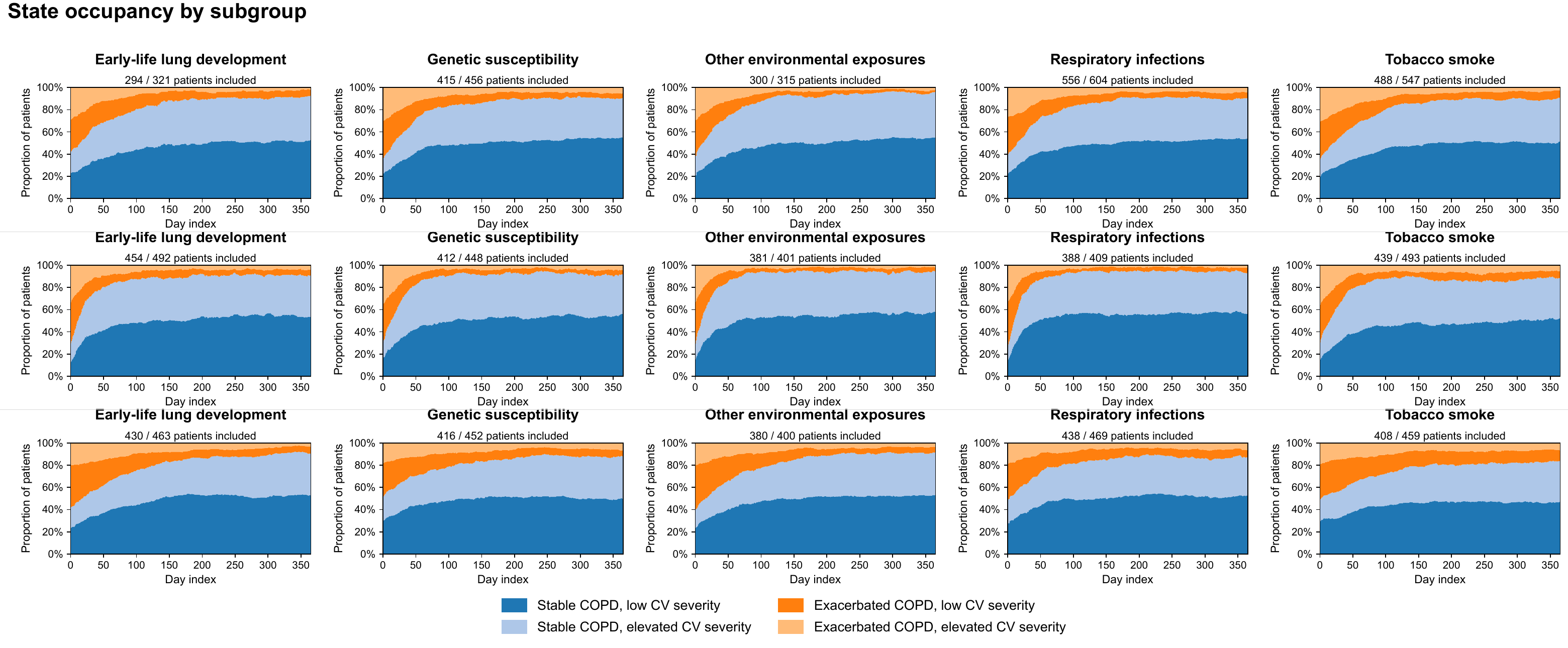}
\caption{Exemplary trajectories of the underlying COPD--cardiovascular states over the first 365 days after admission, shown for three exemplary runs of the agentic COPD benchmark generation; the corresponding trajectories for all 20 runs are provided in Supplement 2 (S2.7). Each panel corresponds to one etiological subgroup; lines show the proportion of patients in each of the four underlying states by day since admission.}
\label{trajectories}
\end{figure}

As we use a Markov model for the underlying disease process, we can assess trajectories in terms of underlying states. Figure \ref{trajectories} shows, for three exemplary runs, the proportion of patients in each underlying state over the first year after admission, stratified by the five etiological subgroups. While patterns can clearly be seen when knowing the states, modeling will be challenging without state information, as would be the case in real-world data. Thus, synthetic data can be useful for assessing and adapting AI approaches for such challenging tasks.

Across all 20 runs, the subgroup differences follow a consistent pattern (all runs shown in Supplement 2, S2.7): starting from the same state mixture at admission, the subgroups gradually separate during the first year. At one year after admission, the mean occupancy of the respiratory-infections and tobacco-smoke subgroups exceeds that of the early-life and environmental subgroups in 19 of the 20 runs. Also at one year, the residual exacerbation occupancy averages 9.2\% for the respiratory-infections and 8.7\% for the tobacco-smoke subgroup, followed by genetic susceptibility with 7.6\%, whereas the early-life and environmental subgroups show the lowest values with 6.5\% and 5.2\%, respectively. This ordering is stable across runs, where the highest occupancy is found in the respiratory-infections or tobacco-smoke subgroup in 15 of the 20 runs, and the lowest in the early-life or environmental subgroup in 18 of the 20 runs.

\section{Discussion}
While the usefulness of synthetic data for assessing and tailoring novel AI approaches has been widely recognized, this paradigm has not yet been fully leveraged for longitudinal disease cohort settings. We analyzed the inherent complexity of generating synthetic data for such settings, highlighting the interplay of disease process, treatment patterns, and observation process, and proposed an expert knowledge elicitation framework for structuring and capturing it. The framework can be used in focus groups, as in the workshop where it was originally developed, or in smaller teams. 

Translating the results of such a framework into a software implementation of the corresponding generating model so far required considerable programming expertise. Moreover, it was hobbled by gaps in the specifications, e.g., when not all parameter values of data structure specifications were provided. We proposed an LLM-based approach for addressing both challenges, resulting in a workflow that allows for rapid iteration, where the LLM takes over software implementation and fills in specification gaps based on knowledge from its training data or additional sources. We developed a Python code template with an HTML reporting template as a way for conveying key concepts to LLMs, such as the separation between the disease process, treatment patterns, and observation process. 

The proposed approach was illustrated in two use cases, for COPD and MS, enabling exploration of synthetic data options, including visualization of results for assessing appropriateness. In agentic setups, we observed low run-to-run variability of the generated results, which may be partly attributable to the constraints given in the specification documents (MS) and to the calibration feedback loop to the agent (COPD), whose contributions were, however, not tested separately.

A secondary benefit of applying the proposed framework, in particular also in combination with LLMs that can add in further information, is that it will lead to a more in-depth understanding, in the line of the Feynman quote ``What I cannot create, I do not understand''. Such more profound understanding can, e.g., also inform the design of subsequent studies. While this requires deeper inspection of the parameters and structure of the generating model selected by the LLM, this can again be facilitated by having the LLM explain the final model.

While the proposed workflow covers all steps, from knowledge elicitation to data generation and assessment, many subjective decisions remain in each step, so that results could vary considerably across expert groups and LLM setups. This is inherent to designing synthetic data reflecting complex real-world settings, and can at least be somewhat ameliorated by detailed documentation, which is facilitated by the elicitation framework itself as well as through LLMs. Moreover, in the COPD use case, the calibration targets did not include subgroup-specific summaries, so that the fidelity of the generated subgroup-specific differences remains untested. The consistent subgroup ordering across the 20 runs documented in the Results shows that qualitative elicited subgroup effects are reproducibly transmitted into quantitatively ordered trajectories, although this consistency reflects the encoded prior knowledge rather than empirically validated subgroup dynamics. In response, the framework's step on parameter sources explicitly asks whether there are subgroups whose differential dynamics matter for the downstream task, such that subgroup-specific target values are provided when needed; extending the target summaries of the COPD use case accordingly is a natural refinement.

A step that we have not addressed in our work is how synthetic data is to be used subsequently for evaluating AI approaches. This can be done informally by handing an AI team exemplary synthetic data for preparing them for subsequent analysis of real data, e.g., when real data are not yet available at the start of a project. Evaluation can also be done more formally, e.g., by making the synthetic data a part of a competition event or a collection of benchmark datasets, or in the style of a classical simulation study, in which many datasets with known ground truth are generated from the same executable generating model, e.g., with different random seeds, to assess the bias and coverage of the methods of interest. The 20 runs reported here differ in the generating model chosen by the agent and are therefore not replicates in this sense. In either case, such evaluations should follow established reporting standards, e.g., for simulation studies \cite{Morris2019simulation} or for studies using LLMs \cite{Gallifant2025tripodllm}, and the underlying datasets should be documented transparently, in line with the STANDING Together recommendations \cite{Alderman2025}. The caution against ``synthetic trust'', i.e., unwarranted confidence in models trained on synthetic data that may fail to preserve clinical validity \cite{Koul2025}, primarily concerns the use of synthetic data for training, whereas our benchmarks target the evaluation of AI approaches; moreover, the workflow itself implements central safeguards recommended for synthetic data generation, including comprehensive documentation, expert assessment of clinical plausibility, and full disclosure of the generating model, its parameters, and the source code. Whether and how the generated data could be used for training is beyond the scope of this work and would require dedicated research, including careful validation against real-world data. Designing such evaluation events is likewise outside the scope of this manuscript.

The framework is primarily intended for clinical cohorts of patients with an established diagnosis, however, an extension to epidemiological cohorts appears possible. For population-based cohorts studying disease onset, e.g., in Alzheimer's disease, the population and the incidence (onset) process would be specified in the clinical-context and disease-process steps, and preventive interventions before a diagnosis (e.g., blood pressure or glycemic control, as in healthy cerebral aging), as well as risk factors or exposures for etiological questions, could take the place of treatments in the treatment step. We did not demonstrate such extensions here.

While the demonstrated workflow used a commercial agent, agentic tools also support open-weights models that can be operated in local environments. This would allow applying the same workflow under strict data protection constraints, e.g., when summary statistics from real clinical routine data cannot be shared with external services.

Taken together, we hope that the proposed framework and LLM template make it considerably easier to generate realistic synthetic longitudinal disease cohort data, stimulating the development of AI techniques that fully leverage current developments in AI for gaining biomedical insight and yielding prototypes useful in clinical settings.

\section{Methods} \label{ch: methods}
\subsection{Design of the elicitation framework}

The proposed framework for obtaining an overall specification for synthetic data specific to a disease setting has been developed as part of a workshop with about 60 modeling experts and biomedical researchers from biostatistics, computer science, epidemiology, medical informatics, mathematics, and biomedicine in June 2025 in Freiburg, Germany. The workshop considered two motivating chronic disease use cases, COPD and MS, which were selected because they exhibit complex disease processes and observation schedules over long time frames, making modeling particularly challenging.
The workshop was structured in three rounds which could serve as an example of an elicitation process for other disease settings. In the first round, the biomedical experts presented current concepts of the underlying disease processes, also reflected  in \cite{stolz_towards_2022} for COPD and in \cite{Ganjgahi2025} for MS, and the study designs underlying exemplary datasets. In the second round, the method experts discussed ideas for simulation designs, including clarifying questions to biomedical researchers. In the third round, the methodology experts used information provided by the clinician in the previous round to extend a synthetic data generation model developed before the workshop. The extended model and the summary statistics served as the basis for discussions with biomedical researchers about further refinements.

This process was accompanied by eight method experts, all co-authors, who identified discussion patterns emerging in both use cases by thematic analysis of the documented discussions, to design a framework that aims to generalize across applications. For this, key principles were to separate the disease process from the treatment patterns and the observation process, as the latter will typically differ between datasets and thus may lead to artifacts in modeling with flexible AI approaches, while the disease process is more generally valid. The resulting nine-step framework (Table \ref{framework}) follows principles of structured expert elicitation in health-economic modeling \cite{Bojke2021}, adapted to the specification of data-generating models for synthetic cohorts.

The framework takes as input a disease setting, the primary clinical question, and exemplary dataset designs, and yields as output a written specification document of the corresponding generating model. The nine steps can be grouped into four phases. Steps 1--2 define the setting and the goals: the primary clinical question is classified as descriptive, predictive, or causal, with causal questions being the most demanding on modeling methods, e.g., when they require unbiased assessment of treatment effects. While the framework has been primarily developed with prediction questions in mind, it also touches upon treatment. The estimand of interest need not be a parameter in a specific statistical model, but can be any quantity that could be predicted by an AI approach. As in any prediction or causal question, it should be defined precisely, e.g., as a predictimand \cite{vanGeloven2020}. Steps 3--6 specify the generating model in terms of the separated components, comprising the hidden disease model and its architecture, the treatment rules, and the observation process. The treatment step is optional if the aim is purely prediction without assessment of treatment effects, yet treatment patterns may still be included to reflect heterogeneity seen in real data due to different treatment response. The observation process can either be triggered by the disease state, or consist of a regular interrogation of the underlying disease process, or a mixture of both. The visit process can thus be planned or informative, and the observed data can comprise repeated measurements of markers (continuous or categorical), states or events, and times to events (exact or interval-censored). Step 7 determines the sources for the flexible parameters of these components, such as expert knowledge, published summary statistics or model parameters, or individual-level data. Steps 8--9 perform checks of realism, feasibility and minimum sufficient complexity, which may send the process back to earlier steps for revision. Throughout, biomedical and modeling experts work jointly, and issues identified at any step trigger revision of earlier steps. The application of the framework to the two use cases is described in the Results Section \ref{ch: results} as well as in Supplement 1 and Supplement 2.

\subsection{Implementation of the framework with LLM agents}
\subsubsection{From specification to synthetic data}

In the workshop for framework development, software implementations for the generating models in the two use cases were developed traditionally with input from a large group of experts (clinicians and methodologists). Subsequently, we considered how this process of using expert knowledge for obtaining implementations could be automated to allow for faster iteration, driven by smaller teams. 
In professional software development, LLMs can already successfully develop complex products based on a textual specification, and can be guided by existing source code \cite{Jimenez2024swebench}. LLMs can not only translate textual specifications into code, but also fill in gaps based on knowledge from their training data and optional additional documents, such as publications. This process can be augmented, e.g., by providing specific biomedical research papers as a context. The general feasibility of generating synthetic cohorts from published quantitative knowledge alone, without individual-level data, has also been demonstrated using medical risk calculators \cite{jeanson_medical_2024}.

To transfer this approach to the synthetic data setting, we developed a Python code template (Supplement 3) that expresses key principles of the elicitation framework, in particular the separation between disease process, treatment patterns, and observation schedules. It consists of a designated section for the cohort specification, which the agent is instructed to edit, while the framework itself is to be left unchanged unless a refactoring is requested. A separate HTML template (Supplement 4) provides reporting and visualization of the results, which the agent adapts to the use case. The specification document may state explicitly where the agent may fill gaps from its own knowledge (e.g., marker distributions or unspecified correlations), thereby separating which content is expert-specified and which is LLM-provided.

\begin{figure}[tb]
\centering
\begin{tikzpicture}[
  box/.style={draw, rounded corners, align=center, font=\footnotesize, inner sep=4pt},
  arrow/.style={-{Stealth[length=2.5mm]}, thick},
  darrow/.style={-{Stealth[length=2.5mm]}, thick, dashed},
  lbl/.style={font=\scriptsize, align=center}
]
\node[box, text width=2.2cm] (framework) {Elicitation framework (Table 1)};
\node[box, text width=3.4cm, right=7mm of framework] (input) {Specification document, parameter sources, and code template};
\node[box, text width=2.8cm, right=7mm of input] (agent) {LLM agent adapts the code template and executes it};
\node[box, text width=2.4cm, right=7mm of agent] (output) {Synthetic dataset, log files, HTML report};
\node[box, text width=8.6cm, below=16mm of agent] (check) {Alignment assessment: requirements checklist, optionally summary statistics vs.\ targets};
\draw[arrow] (framework) -- (input);
\draw[arrow] (input) -- (agent);
\draw[arrow] (agent) -- (output);
\draw[arrow] (input.south) -- node[left, lbl] {requirements,\\targets} (input.south |- check.north);
\draw[darrow] ($(agent.south)+(-6mm,0)$) -- node[left, lbl] {generates\\data} ($(check.north -| agent.south)+(-6mm,0)$);
\draw[darrow] ($(check.north -| agent.south)+(6mm,0)$) -- node[right, lbl] {feedback: revise\\generating model} ($(agent.south)+(6mm,0)$);
\end{tikzpicture}
\caption{Schematic illustration of the agentic workflow for translating results from the elicitation framework into synthetic data. Solid arrows show the flow of information from the specification to the generated outputs, which are reviewed by human experts. Dashed arrows indicate the feedback loop between data generation and alignment assessment. The agent checks the generated data against the requirements list in the specification document and, where targets, i.e., reference values from real data or the literature, are available, compares summary statistics of the generated data with these targets, and then revises the generating model (parameters and, if needed, data structures). The loop can be iterated until the specified criteria are met or be limited to a single check.}
\label{workflows}
\end{figure}
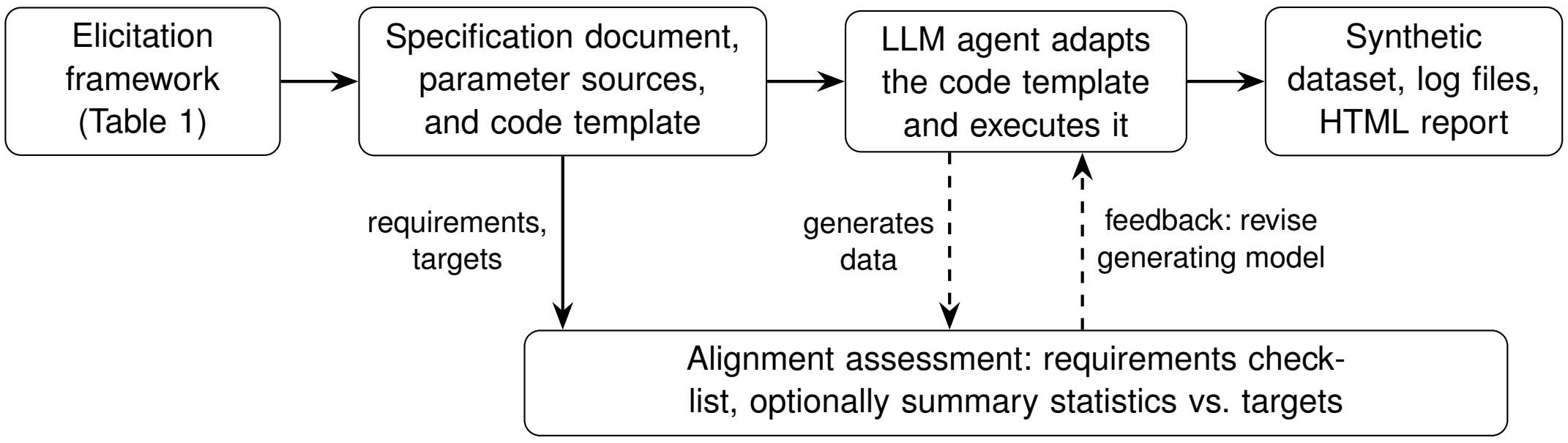

In agentic setups, LLMs obtain comprehensive access to files and software execution facilities, as popularized for software development with agentic tools such as OpenAI Codex, where provision of test scripts allows agents to verify their progress. In the synthetic data setting, this allows the agent to assess the alignment of the synthetic data with the specifications and to revise the generating model accordingly, with all modifications documented in dedicated log files. This workflow is illustrated in Figure \ref{workflows}.

\subsubsection{Evaluation protocol}
\label{agentmethods}

For both use cases, the specification documents (Supplement 1, S1.1; Supplement 2, S2.1) were provided together with the code template to an agentic setup based on OpenAI Codex powered by ChatGPT-6.1 Sol. The use cases differ in how the agent is informed about parameter values: for MS, the hidden Markov model and its parameters were taken directly from a published manuscript \cite{Ganjgahi2025}, whereas for COPD, summary statistics from real clinical routine data were provided to the agent. In each agentic data generation run, the agent received an identical working directory. For the MS use case, the agent received two fixed prompts: a generation prompt for adapting the code template according to the specification, and a reporting prompt for visualization of the results and verification of specification coverage. For the COPD use case, a single prompt per run instructed the agent to customize the code template according to the specification, to document the calibration results in a dedicated calibration report, and to spawn a subagent for documenting the design choices and modifications of the data generator. The agent was asked to document all modifications and processing steps in dedicated log files. \\
As a feedback loop, the agent checked the generated data against a list of specification requirements and revised the generating model based on this assessment. The role of this loop differed between the settings: for MS, it served to verify specification coverage and to correct implementation errors, without a comparison of summary statistics with reference values, and each run terminated after the agent had completed the two fixed prompts, including the check that all requirements were addressed. For COPD, the agent additionally computed summary statistics of the generated data and compared them with the calibration targets from the real-world cohort, and iteratively revised parameters and data structures until all requirements were met, with the pre-specified termination criterion that none of the primary calibration targets was outside its tolerance.

The results were evaluated in two agent-based checking tasks with predefined prompts: (i) a description and comparison of the generated datasets across runs, and (ii) a description of the distribution parameters of the longitudinal markers per hidden state in MS and hidden state occupancy by subgroup in COPD. The agent-generated evaluations were reviewed by human experts with biostatistics and clinical background (co-authors), covering the check reports and spot-checks of the adapted code templates and the generated datasets against the reference values in the specification documents, and of the log files documenting the agent's modifications. Prompts were used verbatim (Supplement 1, S1.2; Supplement 2, S2.2), and all modifications were logged in dedicated log files as an audit trail. The MS and COPD runs were both performed in December 2026. Reproducibility and variability in results was assessed by repeating the generation in 20 independent runs with identical inputs and comparing the resulting datasets, summary statistics, and marker distributions across runs.

\section*{Code availability}
The code template provided as an executable Python script (\texttt{syntheticcohort.py}, Supplement 3), and an HTML reporting template (\texttt{index.html}, Supplement 4) are provided with the manuscript.

\section*{Funding}
This work has been funded in part by the Deutsche Forschungsgemeinschaft (DFG, German Research Foundation) -- Project-ID 499552394 -- SFB 1597, by the Federal Ministry of Research, Technology and Space (BMFTR) in Germany in the framework of the EVA4MII project (Grant No. 01ZZ2308A, 01ZZ2308B, 01ZZ2308C), the framework of the CALM-QE project, and in the framework of the Medizininformatik-Plattform ``Privatsph\"arenschutzende Analytik in der Medizin'' (PrivateAIM, Grant No.~01ZZ2316G). ALB was supported by the Deutsche Forschungsgemeinschaft (DFG, German Research Foundation) - Project BO3139/10-1. JRC is supported by MRC Unit grant MC\_UU\_00004/07 and the MRC Centre of Research Excellence in Clinical Trial Innovation (CCTI) in partnership with the NIHR, grant no. UKRI 934. The funding agreement ensured the authors' independence in designing the study, collecting, analyzing, and interpreting the data, writing of the manuscript, and in the decision to submit the manuscript for publication. 

\section*{AI declaration statement}
Agentic large language model (LLM) systems are the subject of this manuscript and were used for the research itself. ChatGPT-6.1 Sol in the ChatGPT application (OpenAI) supported the completion of the COPD specification document, and OpenAI Codex powered by ChatGPT-6.1 Sol adapted and executed the code template, calibrated the generating models, and documented the generation process. All agent-generated datasets, evaluations, and documentation were reviewed by human experts with biostatistics and clinical background. In addition, an LLM was used for language editing of the manuscript; all content was reviewed and approved by the authors.

\section*{Author contributions}
NB and HB designed the study. NB, HB, WS, AS, A-LB, CP-L, EG, and JRC developed the elicitation framework. NB, MP, and DS worked out the COPD use case, including accompanying the agentic generation and reviewing the agent outputs, and drafted Supplement 2. SW, SF, EvdH, and HW worked out the MS use case, including accompanying the agentic generation and reviewing the agent outputs, and drafted Supplement 1. FK, TB and FH contributed the AI and agentic-systems perspective. HB provided the code template and index.html. NB and HB drafted the manuscript; all authors critically reviewed and approved the final version.

\section*{Competing interests}
JRC has received book royalties from Springer and Wiley and support from Stallergenes Greer for missing data consultancy. The remaining authors declare no competing interests.

\bibliographystyle{customized}
\bibliography{lit.bib}

\startsupplement{S1}{S1}\layoutbenchmark\blocklayout\setlength{\emergencystretch}{6em}

\suppmaketitle{Supplement 1: \\ MS benchmark}{Documentation of the agentic benchmark generation for the multiple sclerosis use case}

This supplement documents the agentic generation of the synthetic MS benchmark cohort described in the Results section of the main manuscript. It comprises (\ref{s1:sec:specification}) the completed specification document, (\ref{s1:sec:prompts}) the exact prompts used for data generation and for the checking tasks, (\ref{s1:sec:runs}) the run-by-run results for all 20 datasets, (\ref{s1:sec:similarity}) the similarity analysis across runs, (\ref{s1:sec:markers}) the complete table of longitudinal marker distributions per hidden state, and (\ref{s1:sec:examplerun}) the report of one exemplary run. The content is based on the agent-generated HTML reports of the checking tasks (dataset comparison, per-dataset descriptions, and marker summaries) and on the report generated within run 12 of the benchmark workflow.

\section{MS specification document}
\label{s1:sec:specification}

This specification document completes the elicitation framework (Table 1, main manuscript).

\paragraph{1. Clinical context: What is the disease setting, and what is the primary clinical question?}
Disease Setting: Patients with diagnosed Multiple Sclerosis (MS). MS is a
chronic-inflammatory demyelinating disorder of the central nervous system (CNS).
The majority of patients will first present with a relapsing disease course with
episodic and at least in part reversible neurological symptoms. Half of these
patients will develop a secondary progressive disease course approximately
10--15 years after their diagnosis. Progression independent of relapse activity
(PIRA) however does not only occur in subjects labeled as progressive but starts
early in the disease course and contributes to long-term physical disability.

Clinical Context:

\begin{itemize}
  \item Study design: prospective observational cohort of 2000 adult MS patients
        with predefined follow-up schedule.
  \item Inclusion criteria:
        \begin{itemize}
          \item Age $\geq$18
          \item Informed consent given
          \item Two groups of patients diagnosed with MS according to the 2024
                revised McDonald criteria (PMID 40975101) are included:
                \begin{itemize}
                  \item Treatment-na\"ive patients with recent diagnosis of MS
                  \item Patients with longer-standing diagnosis of MS that are or
                        are not receiving disease-modifying immunotherapy.
                \end{itemize}
        \end{itemize}
\end{itemize}

Patients are treated at neurological clinics and followed longitudinally.
Participants undergo regular clinical assessments, MRI examinations according to
clinical protocols, and biomarker measurements where available. The following data
will be collected:

\begin{itemize}
  \item Demographic data: age, sex, time since first disease manifestation,
        time since diagnosis, height, weights
  \item Comorbidities and co-medications, substance abuse
  \item Family history
  \item Clinical assessments:
        \begin{itemize}
          \item neurological examination
          \item EDSS (Expanded Disability Status Scale)
          \item MSFC (Multiple Sclerosis Functional Composite) comprising
                9-Hole-Peg-Test (9HPT), Timed 25 Foot Walk-Test (T25FWT),
                PASAT (Paced Auditory Serial Addition Test) or SDMT (Symbol
                Digits Modalities-Test).
          \item Relapses
          \item PIRA
        \end{itemize}
  \item Treatment exposure: past treatments with specification of duration and
        timing, present treatments with specification of treatment start.
  \item MRI data:
        \begin{itemize}
          \item Brain volume measurements (normalized brain volume, NBV)
          \item Number and volume of T2 lesions
          \item Number of Gadolinium-enhancing lesions
        \end{itemize}
  \item Biological data:
        \begin{itemize}
          \item Serum Neurofilament Light Chain (sNfL)
          \item Glial Fibrillary Acidic Protein (GFAP).
        \end{itemize}
\end{itemize}

\begin{itemize}
  \item Exclusion criteria
        \begin{itemize}
          \item No diagnosis of MS or major diagnostic uncertainty.
          \item Inability/unwillingness to provide consent or comply with
                follow-up schedule
        \end{itemize}
\end{itemize}

Exemplary clinical Question: Can we dynamically predict the risk and timing of
PIRA from longitudinal clinical, MRI, and biomarker data?

Primary Outcome: Time to first confirmed disability accumulation event
classified as PIRA.

\paragraph{2. Establish the goals: What should the use of the method to be evaluated achieve? What is the estimand of interest? Is the aim prediction or inference on the disease mechanism, e.g. via causal inference? Which statistical or AI-based method is to be evaluated? Does the method to be evaluated need to uncover parts of the underlying disease model that cannot directly be observed for performing well?}
Estimand of Interest: Time to worsening independent of relapse or new MRI
lesion (Prognostic estimand)

Statistical Method to be evaluated: time-dependent prediction model accounting
for competing events (relapses, Gd+ lesions, new or enlarging T2 lesions)

\paragraph{3. Hidden disease model: what is the underpinning, individual-level hidden disease model (possibly sketched as a graph)?. Are there subgroups?}

We consider 4 underlying diseases:

\begin{enumerate}
  \item Early/mild/evolving (EME)
  \item Asymptomatic disease activity
  \item Relapse
  \item Advanced MS
\end{enumerate}

Possible transitions (correspond to the discrete monthly transition
probability):

\begin{lstlisting}[style=rcode]
P_4_discrete<-matrix(c(
  0.93, 0.03,0.04,0,   # From EME
  0.74,0.09,0.06,0.11, # from asymptotic state
  0.42,0.04,0.36,0.18, # from the relapse state
  0,0.02,0.03,0.95  # From Advanced MS
),
nrow = 4, byrow = TRUE)
\end{lstlisting}

\paragraph{4. Hidden disease model architecture: Can the complexity of the hidden disease model be scaled up later? Is the structure sufficiently modular? The underlying patient condition represents a potentially complex combination of observational characteristics.}

We allow for extending the disease process to include distinct patient subtypes to reflect the concept of endo-phenotypes

\paragraph{5. Treatment consideration: Is treatment relevant for the goal (step 2)? If causal estimation is to be evaluated, the generating model must represent both treated and untreated courses, as treatments are not randomized. Therefore, which treatment rules and which consequences on the disease process are to be added, while the disease itself evolves as before, so that the target treatment effect is known by construction? If not, should treatment patterns still be included to reflect heterogeneity in real data?}

We chose continuous treatment patterns, corresponding to DMT, that facilitates transitions to less severe disease states.

Currently approved treatments mechanistically aim to 1) prevent relapses and new T2 lesions. This prevents transitions to the states ``relapse'' and ``asymptomatic radiological activity''. A reduction in transitions to ``inflammatory states'' will also 2) reduce deterioration of physical disability and brain damage but will not completely prevent slow progression along the disease continuum. The overall treatment goals are prevention of future disease activity, i.e.\ disease stability, rather than improvement which is possible only to a limited extent.

Treatment (Disease modifying treatment -- DMT) affects the transition probabilities as follows:

\begin{quote}
\code{HR\_12}: 0.28\\
\code{HR\_13}: 0.72\\
\code{HR\_23}: 0.44\\
\code{HR\_24}: 0.83\\
\code{HR\_32}: 0.37\\
\code{HR\_34}: 0.93
\end{quote}

\paragraph{6. Observation process: What triggers an observation of the underlying disease process, and how accurately and at what granularity will it be observed? What are the criteria for the measurements (e.g., their suitability for prediction)?}

Regular visits over a period of 10 years.

\begin{itemize}
  \item 6-monthly measurement of EDSS and related data (EDSS)
  \item Annual MSFC measurement (T25FW, 9HPT, PASAT/SDMT).
  \item Annual MRI imaging
  \item Annual sNfL measurement
  \item Alongside this, we see if the disease process has triggered a relapse
        event (which will include additional measurement of in-relapse measurement
        of EDSS, i.e.\ additional event-driven visits).
\end{itemize}

Incorporation of a reasonable dropout rate is allowed. This includes:

\begin{itemize}
  \item Administrative censoring after 15 years
  \item Additionally random dropout
  \item Optional informative dropout when progression is severe.
  \item Death is competing event, no dropout.
\end{itemize}

Observation starts at study inclusion for subjects with longer-standing diagnosis and at diagnosis for subjects included at disease onset.

In the following table longitudinal markers with corresponding distribution (mean and SD) are listed. Incorporate also NfL and add distributions based on knowledge in the web. Note that not all variables are normally distributed. Incorporate realistic distributions. As a starting point consider (adopt to knowledge in the web):

\begin{itemize}
  \item EDSS: ordinal/discretized
  \item T25FW, 9HPT, lesion volume, NfL: log-normal
  \item Gd+ lesions: negative binomial
\end{itemize}

\begin{table}[htbp]
\centering
\small
\setlength{\tabcolsep}{5pt}
\begin{tabular}{@{}l r@{}l r@{}l r@{}l r@{}l@{}}
\toprule
\textbf{Variable}  & \multicolumn{2}{c}{\textbf{State 1}} & \multicolumn{2}{c}{\textbf{State 2}} & \multicolumn{2}{c}{\textbf{State 3}} & \multicolumn{2}{c}{\textbf{State 4}} \\
\midrule
EDSS  & 2. & 44 (1.47) & 2. & 32 (1.40) & 3. & 88 (1.63) & 5. & 26 (1.41) \\
Timed 25-foot Walking Test (s)  & 5. & 87 (2.38) & 6. & 13 (3.56) & 9. & 49 (11.03) & 18. & 45 (19.43) \\
9-Hole Peg Test (s)  & 21. & 03 (4.45) & 22. & 04 (5.45) & 25. & 49 (10.88) & 35. & 72 (18.38) \\
Volume T2 lesions (ml)  & 5. & 84 (7.91) & 10. & 93 (11.00) & 9. & 57 (11.57) & 16. & 18 (14.45) \\
Number of Gd T1 lesions  & 0. & 00 (0.00) & 3. & 34 (5.22) & 1. & 98 (5.05) & 0. & 24 (0.97) \\
Normalized brain volume  & 1. & 52 (0.08) & 1. & 53 (0.09) & 1. & 51 (0.09) & 1. & 45 (0.09) \\
PASAT (no.\ correct out of max.\ 60)  & 51. & 93 (9.04) & 48. & 66 (10.88) & 47. & 23 (12.11) & 40. & 96 (14.15) \\
\bottomrule
\end{tabular}
\caption{Longitudinal markers by disease state, given as mean (SD).}
\end{table}

The following baseline characteristics are relevant. Adapt distribution based on knowledge in the web:

\begin{itemize}
  \item Age at diagnosis (slightly right skewed distributed)
  \item Sex (female, male, other) (approximately 60\% female)
\end{itemize}

Consider the following correlations between markers. Adapt unspecified correlations between markers based on knowledge in the web:

\begin{table}[htbp]
\centering
\small
\setlength{\tabcolsep}{8pt}
\begin{tabular}{@{}l r@{}l r@{}l r@{}l r@{}l@{}}
\toprule
  & \multicolumn{2}{c}{\textbf{EDSS}} & \multicolumn{2}{c}{\textbf{T25FW}} & \multicolumn{2}{c}{\textbf{9HPT}} & \multicolumn{2}{c}{\textbf{NfL}} \\
\midrule
\textbf{EDSS}   & 1. & 0000000 & 0. & 6952916 & 0. & 5275960 & 0. & 3914357 \\
\textbf{T25FW}  & 0. & 6952916 & 1. & 0000000 & 0. & 3920366 & 0. & 3130000 \\
\textbf{9HPT}   & 0. & 5275960 & 0. & 3920366 & 1. & 0000000 & 0. & 3430000 \\
\textbf{NfL}    & 0. & 3914357 & 0. & 3130000 & 0. & 3430000 & 1. & 0000000 \\
\bottomrule
\end{tabular}
\caption{Correlation matrix between longitudinal markers.}
\end{table}

\section{Prompts used for data generation and checking}
\label{s1:sec:prompts}

For each of the 20 independent runs, the agent (OpenAI Codex, ChatGPT 6.1 Sol) received an identical working directory containing the MS specification document (\texttt{specification\_MS\_final.docx}, see Section \ref{s1:sec:specification}), a code template (\texttt{syntheticcohort.py}, see Supplement 3), and an HTML reporting template (\texttt{index.html}). The two generation prompts below were used within a single chat, sequentially. The two checking prompts were used in two separate projects after completion of all 20 runs.

\paragraph{Prompt 1: Adaptation of the code template}

\begin{tcolorbox}[colback=gray!5, colframe=gray!50, boxrule=0.5pt, arc=2pt]
This folder contains three files:
\begin{itemize}[nosep, leftmargin=1.5em]
  \item \texttt{index.html}
  \item \texttt{Syntheticcohort.py}
  \item \texttt{Specification\_MS\_final.docx}
\end{itemize}
Ignore the \texttt{index.html} file. Make a copy of \texttt{syntheticcohort.py} and save it as \texttt{syntheticcohort\_MS.py}.\\[0.3em]
Familiarize yourself with the py file and the docx file and create a summary in \texttt{summary.md}.\\[0.3em]
Adapt \texttt{syntheticcohort\_MS.py} to represent a cohort of MS patients in a prospective observational study according to the details given in \texttt{specification\_MS\_final.docx}.\\[0.3em]
Spawn a subagent to document your changes in \texttt{change\_protocol.md}.\\[0.3em]
Save the resulting dataset as \texttt{MS\_data.csv}.
\end{tcolorbox}

\paragraph{Prompt 2: Adaptation of the HTML reporting template}

\begin{tcolorbox}[colback=gray!5, colframe=gray!50, boxrule=0.5pt, arc=2pt]
Make a copy of the \texttt{index.html} file and save it as \texttt{index\_MS.html}. Familiarize yourself with it.\\[0.3em]
Consider the updated \texttt{syntheticcohort\_MS.py} and the resulting \texttt{MS\_data.csv} file. Incorporate the Python code into the \texttt{index\_MS.html}.\\[0.3em]
Below you find precise instructions for further requirements for the html file:
\begin{itemize}[nosep, leftmargin=1.5em]
  \item Summarize the following information and save these summaries in \texttt{summary-stats.csv}:
  \begin{itemize}[nosep, leftmargin=1.5em]
    \item Mean and SD of each longitudinal marker stratified by ``states''. States are in columns (\texttt{state\_mean}, \texttt{state\_sd}) and longitudinal markers in rows.
  \end{itemize}
  \item Create the following figures, add them to the html file and save them as pdf. Keep the file size to a reasonable value ($<$2\,MB). For each visualization: use always the same color assignment for states (EME=blue, Asymp=light orange, relapse=dark orange, advanced=red)
  \begin{itemize}[nosep, leftmargin=1.5em]
    \item alluvial plot for yearly movements between states (\texttt{alluvial.pdf})
    \item spaghetti plots for each longitudinal marker. One plot per marker. Color the dots according to the hidden state. Create one combined plot. (\texttt{spaghetti.pdf})
    \item Take 8 random Ids (reproducible) and provide again one spaghetti plot per longitudinal marker, lines colored by ID, dots colored by hidden state. (\texttt{spaghetti\_random.pdf})
  \end{itemize}
  \item Finally, make sure that all requirements listed in the specification document have been fully addressed and have been implemented correct. Complete any missing components if necessary. Correct possible errors.
  \item Spawn a subagent to create \texttt{output.md} in order to document the steps that were conducted in order to address the requirements and include the session info to resume this session.
\end{itemize}
\end{tcolorbox}

\paragraph{Prompt 3: Checking task -- description and comparison of the simulated datasets}

\begin{tcolorbox}[colback=gray!5, colframe=gray!50, boxrule=0.5pt, arc=2pt]
In the folder \texttt{dataset} you find several datasets.
\begin{itemize}[nosep, leftmargin=1.5em]
  \item Familiarize yourself with the datasets and document in \texttt{summary.md}
  \item Describe each dataset separately (same analysis for each dataset) and prepare a \texttt{data\_description.md} file. Use numbers and visualizations and present the results next to each other so that it can be compared between datasets. Provide the code as a python file.
  \item Compare the datasets with each other. How similar are they, what are differences. Make a conclusion about:
  \begin{itemize}[nosep, leftmargin=1.5em]
    \item Do the datasets represent a similar setting?
    \item What are the main differences?
    \item What other points are striking?
  \end{itemize}
\end{itemize}
\end{tcolorbox}

\paragraph{Prompt 4: Checking task -- distribution parameters of the longitudinal markers per state}

\begin{tcolorbox}[colback=gray!5, colframe=gray!50, boxrule=0.5pt, arc=2pt]
In the folder \texttt{results\_tables} you find several tables with distribution summaries of longitudinal markers (row) in 4 states (columns).
\begin{itemize}[nosep, leftmargin=1.5em]
  \item Familiarize yourself with the summary tables and document in \texttt{summary.md}
  \item Summarize the tables and provide distribution parameters of the reported means (for each longitudinal marker in each state). Report numbers and provide figures.
  \item Provide the numbers also as csv file.
\end{itemize}
\end{tcolorbox}

\section{Run-by-run results for all 20 datasets}
\label{s1:sec:runs}

All 20 datasets comprised 2,000 patients each and represented the same clinical setting. Table \ref{s1:tab:structure} reports dataset structure, Table \ref{s1:tab:baseline} the baseline characteristics, and Table \ref{s1:tab:outcomes} the patient-level outcome proportions for each run. The number of records per patient ranged from 21.4 to 23.9, and the maximum follow-up duration was 120 months in every run. The proportion of patients affected by PIRA varied substantially between runs (23.8\% to 77.2\%), whereas relapse proportions were consistently high (91.7\% to 95.1\%), death proportions low (0.9\% to 4.3\%), and dropout proportions between 10.5\% and 18.8\%. Baseline characteristics were broadly similar across runs (age 37.3 to 44.8 years, 59.0\% to 62.4\% female, mean baseline EDSS 2.9 to 3.3), with more variation in the treatment-naive proportion (29.3\% to 50.0\%) and the baseline DMT exposure (33.7\% to 52.8\%).

\begin{table}[htb]
\caption{Dataset structure across the 20 independent runs.}
\label{s1:tab:structure}
\centering
\scriptsize
\begin{tabular}{lrrrrrr}
\toprule
Dataset & Rows & Patients & Cols & Rows/patient & Max FU (months) & Non-missing \\
\midrule
MS\_data1  & 45,381 & 2,000 & 62 & 22.7 & 120 & 77.9\%  \\
MS\_data2  & 45,456 & 2,000 & 66 & 22.7 & 120 & 73.8\%  \\
MS\_data3  & 44,698 & 2,000 & 73 & 22.3 & 120 & 83.4\%  \\
MS\_data4  & 45,953 & 2,000 & 71 & 23.0 & 120 & 62.1\%  \\
MS\_data5  & 47,873 & 2,000 & 51 & 23.9 & 120 & 85.0\%  \\
MS\_data6  & 47,335 & 2,000 & 56 & 23.7 & 120 & 80.7\%  \\
MS\_data7  & 46,103 & 2,000 & 66 & 23.1 & 120 & 78.8\%  \\
MS\_data8  & 43,568 & 2,000 & 64 & 21.8 & 120 & 88.3\%  \\
MS\_data9  & 45,436 & 2,000 & 64 & 22.7 & 120 & 66.4\%  \\
MS\_data10 & 45,151 & 2,000 & 59 & 22.6 & 120 & 81.2\%  \\
MS\_data11 & 44,017 & 2,000 & 58 & 22.0 & 120 & 85.4\%  \\
MS\_data12 & 44,946 & 2,000 & 63 & 22.5 & 120 & 77.4\%  \\
MS\_data13 & 43,768 & 2,000 & 65 & 21.9 & 120 & 81.5\%  \\
MS\_data14 & 43,715 & 2,000 & 60 & 21.9 & 120 & 85.6\%  \\
MS\_data15 & 45,445 & 2,000 & 73 & 22.7 & 120 & 80.6\%  \\
MS\_data16 & 44,272 & 2,000 & 69 & 22.1 & 120 & 80.0\%  \\
MS\_data17 & 45,080 & 2,000 & 71 & 22.5 & 120 & 85.0\%  \\
MS\_data18 & 45,267 & 2,000 & 62 & 22.6 & 120 & 63.0\%  \\
MS\_data19 & 43,514 & 2,000 & 59 & 21.8 & 120 & 86.0\%  \\
MS\_data20 & 42,888 & 2,000 & 75 & 21.4 & 120 & 86.9\%  \\
\bottomrule
\end{tabular}
\end{table}

\begin{table}[htb]
\caption{Baseline characteristics across the 20 independent runs.}
\label{s1:tab:baseline}
\centering
\scriptsize
\begin{tabular}{lrrrrrrr}
\toprule
Dataset & Age (mean) & Female & EDSS (mean) & BMI (mean) & Dx duration (years) & Recent-entry group & Baseline DMT \\
\midrule
MS\_data1  & 42.3 & 59.1\% & 3.0 & 25.0 & 6.5 & 50.0\% & 35.6\% \\
MS\_data2  & 37.8 & 62.4\% & 3.1 & 25.4 & 5.2 & 34.9\% & 45.9\% \\
MS\_data3  & 40.8 & 59.5\% & 3.1 & 24.9 & 5.7 & 29.3\% & 52.8\% \\
MS\_data4  & 44.5 & 59.2\% & 3.1 & 25.2 & 8.8 & 34.0\% & 48.2\% \\
MS\_data5  & 39.9 & 60.0\% & 3.2 & 26.1 & 7.1 & 32.4\% & 47.4\% \\
MS\_data6  & 39.5 & 61.5\% & 3.1 & 26.0 & 6.7 & 35.5\% & 45.5\% \\
MS\_data7  & 39.8 & 60.6\% & 2.9 & 25.2 & 4.1 & 50.0\% & 34.5\% \\
MS\_data8  & 41.4 & 59.7\% & 3.0 & 25.2 & 5.7 & 30.0\% & 49.5\% \\
MS\_data9  & 41.4 & 62.3\% & 3.2 & 25.8 & 5.2 & 35.9\% & 41.6\% \\
MS\_data10 & 39.3 & 59.0\% & 3.3 & 25.7 & 5.5 & 30.0\% & 50.5\% \\
MS\_data11 & 41.1 & 60.4\% & 3.0 & 25.1 & 5.0 & 36.3\% & 41.0\% \\
MS\_data12 & 37.3 & 60.2\% & 3.1 & 24.9 & 5.4 & 34.5\% & 43.3\% \\
MS\_data13 & 44.8 & 60.3\% & 3.0 & 24.9 & 8.3 & 36.9\% & 44.1\% \\
MS\_data14 & 40.8 & 59.5\% & 3.0 & 25.0 & 5.1 & 37.1\% & 40.9\% \\
MS\_data15 & 38.5 & 59.8\% & 3.0 & 24.9 & 4.1 & 32.8\% & 45.8\% \\
MS\_data16 & 44.6 & 59.4\% & 3.2 & 25.0 & 9.1 & 30.0\% & 48.8\% \\
MS\_data17 & 39.6 & 60.4\% & 3.0 & 25.3 & 3.8 & 50.0\% & 34.6\% \\
MS\_data18 & 43.4 & 62.0\% & 3.0 & 25.0 & 5.5 & 34.1\% & 45.4\% \\
MS\_data19 & 38.7 & 59.4\% & 3.1 & 26.7 & 6.7 & 33.9\% & 45.0\% \\
MS\_data20 & 37.9 & 60.2\% & 2.9 & 25.1 & 4.0 & 50.0\% & 33.7\% \\
\bottomrule
\end{tabular}
\end{table}

\begin{table}[htb]
\caption{Patient-level outcome proportions across the 20 independent runs. PIRA: progression independent of relapse activity; Dropout: random or informative dropout; Visit DMT active: proportion of visits under active disease-modifying treatment.}
\label{s1:tab:outcomes}
\centering
\scriptsize
\begin{tabular}{lrrrrr}
\toprule
Dataset & PIRA & Relapse & Death & Dropout & Visit DMT active \\
\midrule
MS\_data1  & 62.2\% & 93.6\% & 1.6\% & 17.2\% & 83.9\% \\
MS\_data2  & 68.3\% & 94.3\% & 2.0\% & 16.6\% & 81.1\% \\
MS\_data3  & 51.0\% & 95.1\% & 2.0\% & 11.2\% & 79.1\% \\
MS\_data4  & 60.9\% & 94.9\% & 2.5\% & 16.3\% & 85.2\% \\
MS\_data5  & 45.1\% & 94.8\% & 2.0\% & 10.5\% & 86.6\% \\
MS\_data6  & 50.0\% & 94.7\% & 2.2\% & 11.8\% & 78.5\% \\
MS\_data7  & 23.8\% & 94.9\% & 2.1\% & 13.1\% & 74.8\% \\
MS\_data8  & 63.7\% & 94.6\% & 3.4\% & 14.2\% & 85.8\% \\
MS\_data9  & 35.4\% & 94.5\% & 2.7\% & 16.6\% & 69.2\% \\
MS\_data10 & 51.7\% & 92.9\% & 1.5\% & 16.3\% & 87.8\% \\
MS\_data11 & 59.3\% & 91.7\% & 3.1\% & 18.5\% & 89.9\% \\
MS\_data12 & 40.7\% & 93.3\% & 0.9\% & 18.8\% & 88.7\% \\
MS\_data13 & 58.9\% & 93.7\% & 2.1\% & 16.0\% & 90.4\% \\
MS\_data14 & 52.7\% & 94.8\% & 2.4\% & 13.7\% & 85.1\% \\
MS\_data15 & 48.7\% & 93.8\% & 1.3\% & 16.9\% & 76.0\% \\
MS\_data16 & 72.2\% & 92.2\% & 4.3\% & 17.6\% & 90.6\% \\
MS\_data17 & 77.2\% & 93.8\% & 3.3\% & 14.3\% & 74.6\% \\
MS\_data18 & 67.1\% & 94.6\% & 2.5\% & 17.2\% & 85.4\% \\
MS\_data19 & 76.3\% & 94.0\% & 1.2\% & 16.8\% & 85.3\% \\
MS\_data20 & 68.5\% & 92.4\% & 2.2\% & 17.7\% & 87.4\% \\
\bottomrule
\end{tabular}
\end{table}

\section{Similarity analysis across runs}
\label{s1:sec:similarity}

The agent quantified the similarity between the 20 datasets using the mean absolute standardized mean difference (SMD) across available baseline measurements of 16 numeric variables: age, age at diagnosis, years since diagnosis, years since first manifestation, height, weight, EDSS, timed 25-foot walk, 9-Hole Peg Test, sNfL, GFAP, PASAT, T2 lesion volume, T2 lesion count, Gd+ lesion count, and normalized brain volume. Distances are nonnegative, with lower values indicating more similar baseline numeric profiles; they are not scores on a 0–100 scale. The most similar pair was MS\_data2 and MS\_data12 (0.039), and the least similar pair was MS\_data4 and MS\_data17 (0.280). These descriptive distances summarize baseline numeric differences only; follow-up density, treatment mix, outcome proportions, missingness, and hidden-state distributions require separate comparisons. All datasets represented a broadly similar clinical setting.

\section{Longitudinal markers by hidden disease state}
\label{s1:sec:markers}

Table \ref{s1:tab:markersfull} provides the complete summary of the distributions of reported state-specific marker means across the 20 runs, including categories reported by fewer than 10 runs and therefore omitted from the main manuscript (Table 2). Values are means of the run-specific means, with the sample standard deviation across those means and the number of contributing tables (n).

\begin{table}[htb]
\caption{Longitudinal markers by hidden disease state across 20 independent runs, including markers reported by fewer than half of the runs. Values are means of the run-specific means, with the standard deviation across runs and the number of contributing runs (n).}
\label{s1:tab:markersfull}
\centering
\scriptsize
\setlength{\tabcolsep}{4pt}
\resizebox{\linewidth}{!}{%
\begin{tabular}{l r@{}l r@{}l r@{}l r@{}l}
\toprule
Marker (unit)
& \multicolumn{2}{c}{EME}
& \multicolumn{2}{c}{Asymp}
& \multicolumn{2}{c}{Relapse}
& \multicolumn{2}{c}{Advanced} \\
\midrule
Neurological exam abnormal (proportion)
& 0. & 9054 (0.0061; n=3)
& 0. & 8878 (0.0069; n=3)
& 0. & 9807 (0.0016; n=3)
& 0. & 9996 (0.0005; n=3) \\
EDSS (score)
& 2. & 74 (0.10; n=20)
& 2. & 52 (0.09; n=20)
& 4. & 18 (0.10; n=20)
& 5. & 61 (0.11; n=20) \\
Timed 25-foot walk (s)
& 5. & 88 (0.06; n=20)
& 6. & 12 (0.17; n=20)
& 9. & 48 (0.33; n=20)
& 18. & 50 (0.38; n=20) \\
9-Hole Peg Test (s)
& 21. & 11 (0.21; n=20)
& 22. & 09 (0.29; n=20)
& 25. & 47 (0.42; n=20)
& 35. & 84 (0.76; n=20) \\
PASAT (correct / 60)
& 50. & 98 (0.10; n=20)
& 47. & 78 (0.41; n=20)
& 46. & 51 (0.36; n=20)
& 40. & 45 (0.29; n=20) \\
MSFC (reported z-score)
& 0. & 16 (0.14; n=17)
& 0. & 00 (0.17; n=17)
& -0. & 33 (0.39; n=17)
& -1. & 48 (1.06; n=17) \\
Normalized brain volume (L)
& 1. & 5096 (0.0037; n=20)
& 1. & 5263 (0.0047; n=20)
& 1. & 5003 (0.0046; n=20)
& 1. & 4402 (0.0040; n=20) \\
T2 lesion count (count)
& 15. & 39 (5.30; n=20)
& 19. & 83 (3.17; n=20)
& 19. & 18 (4.01; n=20)
& 25. & 39 (6.83; n=20) \\
T2 lesion volume (mL)
& 5. & 85 (0.07; n=20)
& 10. & 99 (0.53; n=20)
& 9. & 66 (0.40; n=20)
& 16. & 16 (0.20; n=20) \\
New/enlarging T2 (count; interval unspecified)
& 0. & 37 (0.21; n=10)
& 1. & 13 (0.75; n=10)
& 1. & 16 (0.64; n=10)
& 0. & 46 (0.21; n=10) \\
New/enlarging T2 (count; MRI interval)
& 0. & 62 (0.26; n=7)
& 1. & 27 (0.75; n=7)
& 1. & 87 (0.91; n=7)
& 0. & 74 (0.29; n=7) \\
New/enlarging T2 (count; annual)
& 0. & 38 (0.14; n=2)
& 0. & 54 (0.03; n=2)
& 0. & 96 (0.40; n=2)
& 0. & 56 (0.02; n=2) \\
New T2 lesions (count)
& 0. & 5251 (0.0006; n=2)
& 1. & 2972 (0.1021; n=2)
& 1. & 3192 (0.3534; n=2)
& 0. & 6098 (0.0564; n=2) \\
Enlarging T2 lesions (count)
& 0. & 16 (0.04; n=2)
& 0. & 34 (0.07; n=2)
& 0. & 44 (0.19; n=2)
& 0. & 20 (0.01; n=2) \\
Gd+ lesion count (count)
& 0. & 00 (0.00; n=20)
& 3. & 29 (0.24; n=20)
& 2. & 04 (0.12; n=20)
& 0. & 23 (0.02; n=20) \\
sNfL (pg/mL)
& 13. & 50 (3.43; n=20)
& 21. & 64 (4.26; n=20)
& 32. & 51 (4.39; n=20)
& 25. & 34 (5.27; n=20) \\
GFAP (pg/mL)
& 84. & 28 (12.86; n=20)
& 92. & 62 (14.89; n=20)
& 105. & 07 (17.32; n=20)
& 143. & 86 (22.65; n=20) \\
Weight (kg)
& 73. & 54 (1.87; n=18)
& 73. & 37 (1.77; n=18)
& 73. & 49 (1.86; n=18)
& 73. & 52 (2.07; n=18) \\
\bottomrule
\end{tabular}}
\end{table}

The following caveats from the agent-generated marker summary should be noted when interpreting Table \ref{s1:tab:markersfull}:
\begin{itemize}[nosep, leftmargin=1.5em]
  \item This analysis uses the reported summary tables. Participant-level datasets are available separately but were not pooled for this analysis. The results describe variation across
reported state-specific means, not raw-observation distributions. The SDs shown are across-table SDs, not the within-table SDs supplied in the source files.
  \item Marker names were harmonized across runs. Neurological-exam abnormality is reported as a binary-marker proportion in three tables, not as a neurological examination score.
  \item MSFC summaries combine baseline, internal and synthetic reference z-score scales that are not demonstrably interchangeable. Their combined distribution describes reporting heterogeneity.
  \item Combined new/enlarging T2 counts are separated into annual, MRI-interval and unspecified-interval categories. Separate new and enlarging counts are retained as reported; no interval conversion or missing combined count was derived.
  \item Missing markers were omitted rather than replaced by zero. Categories contributing only two or three tables provide limited information about across-run variability.
\end{itemize}

\section{Exemplary run report (run 12)}
\label{s1:sec:examplerun}

This section summarizes the report generated within run 12 of the benchmark workflow (\texttt{index\_MS.html}), as an example of the output produced by the agent in a single run. The run produced the simulated dataset (\texttt{MS\_data12.csv}), the state-stratified marker summaries (\texttt{summary-stats12.csv}), three sets of PDF figures (yearly state movement, spaghetti plots for all patients, and spaghetti plots for 8 randomly selected, reproducible patient IDs), and the adapted code template (\texttt{syntheticcohort\_MS.py}).

The generated dataset of run 12 comprised 44,946 records for 2,000 patients (22.5 records per patient, maximum follow-up 120 months, 77.4\% nonblank cells), including 42,946 nonterminal records and 2,000 terminal records. Nonterminal records comprised 34,712 scheduled assessments, 5,178 relapse-only visits, 1,056 combined scheduled and relapse visits, and 2,000 baseline assessments. Across all records, 29,252 belonged to patients with established MS and 15,694 to the recent-diagnosis, treatment-naive entry group.

The specification coverage check performed by the agent confirmed the implementation of: an adult consented MS population using 2024 revised McDonald criteria fields; two entry groups (recent diagnosis, treatment-naive; longer-standing MS); monthly hidden disease states based on the provided four-state transition matrix; DMT transition effects with past and present treatment exposure and treatment start timing; 6-monthly EDSS and neurological examination, annual MSFC, MRI, sNfL, and GFAP measurements; relapse-triggered visits with in-relapse EDSS assessment; and PIRA onset with confirmation logic, competing relapse/MRI activity, dropout, administrative censoring, and death.

Table \ref{s1:tab:run12} reports the state-stratified marker summary supplied for run 12. Several functional markers show patterns similar to the aggregated results across runs (Table \ref{s1:tab:markersfull}); however, run 12 has relatively high T2 lesion counts.

\begin{table}[htb]
\caption{Run 12: longitudinal markers by hidden disease state (mean (SD) of non-missing observations in the generated dataset).}
\label{s1:tab:run12}
\centering
\scriptsize
\setlength{\tabcolsep}{4pt}
\resizebox{\linewidth}{!}{%
\begin{tabular}{l r@{}l r@{}l r@{}l r@{}l}
\toprule
Marker (unit)
& \multicolumn{2}{c}{EME}
& \multicolumn{2}{c}{Asymp}
& \multicolumn{2}{c}{Relapse}
& \multicolumn{2}{c}{Advanced} \\
\midrule
EDSS (score)
& 2. & 56 (1.45)
& 2. & 47 (1.41)
& 4. & 04 (1.62)
& 5. & 53 (1.40) \\
Timed 25-foot walk (s)
& 5. & 89 (2.34)
& 6. & 10 (3.47)
& 9. & 43 (9.36)
& 18. & 75 (18.82) \\
9-Hole Peg Test (s)
& 21. & 15 (4.43)
& 22. & 07 (5.42)
& 26. & 13 (11.16)
& 36. & 46 (18.81) \\
PASAT (correct / 60)
& 51. & 01 (7.65)
& 47. & 44 (9.76)
& 46. & 23 (10.69)
& 39. & 97 (13.25) \\
MSFC (baseline z-score)
& 0. & 26 (0.40)
& 0. & 11 (0.49)
& -0. & 08 (0.77)
& -0. & 79 (0.97) \\
Normalized brain volume (L)
& 1. & 51 (0.08)
& 1. & 52 (0.09)
& 1. & 50 (0.09)
& 1. & 44 (0.09) \\
T2 lesion count (count)
& 30. & 32 (25.79)
& 27. & 22 (22.06)
& 32. & 45 (27.02)
& 41. & 15 (30.97) \\
T2 lesion volume (mL)
& 5. & 85 (8.14)
& 11. & 35 (10.88)
& 9. & 82 (11.95)
& 16. & 76 (15.67) \\
Gd+ lesion count (count)
& 0. & 00 (0.00)
& 3. & 20 (5.27)
& 2. & 05 (5.00)
& 0. & 23 (0.92) \\
New/enlarging T2 lesions (count / MRI interval)
& 0. & 28 (0.64)
& 0. & 87 (1.11)
& 0. & 71 (0.97)
& 0. & 39 (0.73) \\
sNfL (pg/mL)
& 10. & 64 (5.87)
& 16. & 89 (11.17)
& 26. & 28 (19.85)
& 22. & 22 (15.01) \\
GFAP (pg/mL)
& 86. & 59 (45.43)
& 93. & 68 (48.50)
& 104. & 92 (59.52)
& 138. & 12 (82.48) \\
Weight (kg)
& 72. & 07 (13.58)
& 71. & 48 (13.18)
& 72. & 05 (13.49)
& 71. & 71 (13.44) \\
\bottomrule
\end{tabular}}
\end{table}

\begin{figure}[p]
\centering
\includegraphics[width=\textwidth,height=0.85\textheight,keepaspectratio]{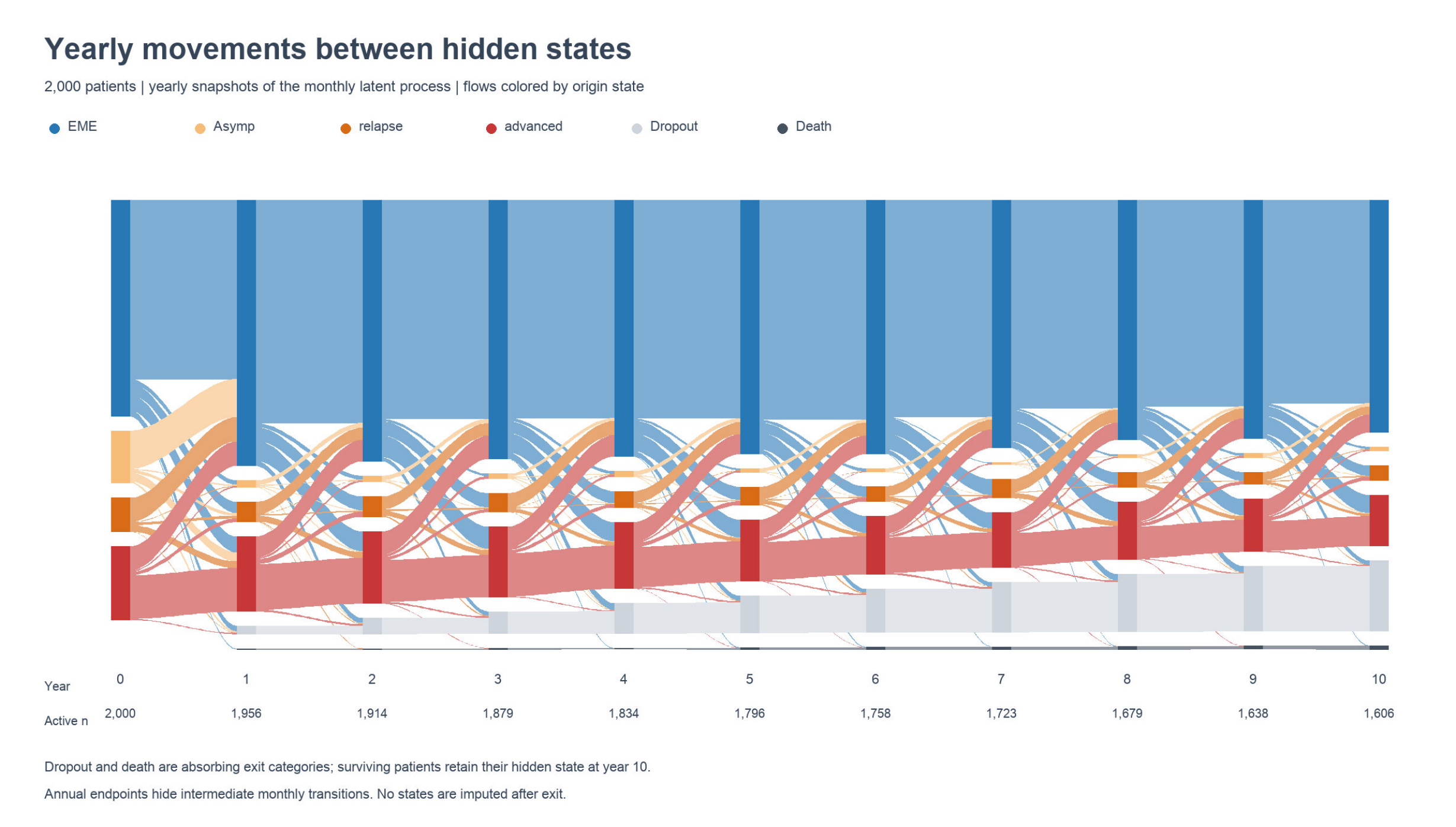}
\caption{Run 12: alluvial plot of yearly movements between the hidden disease states.}
\label{s1:fig:alluvial}
\end{figure}

\begin{figure}[p]
\centering
\includegraphics[width=\textwidth,height=0.85\textheight,keepaspectratio]{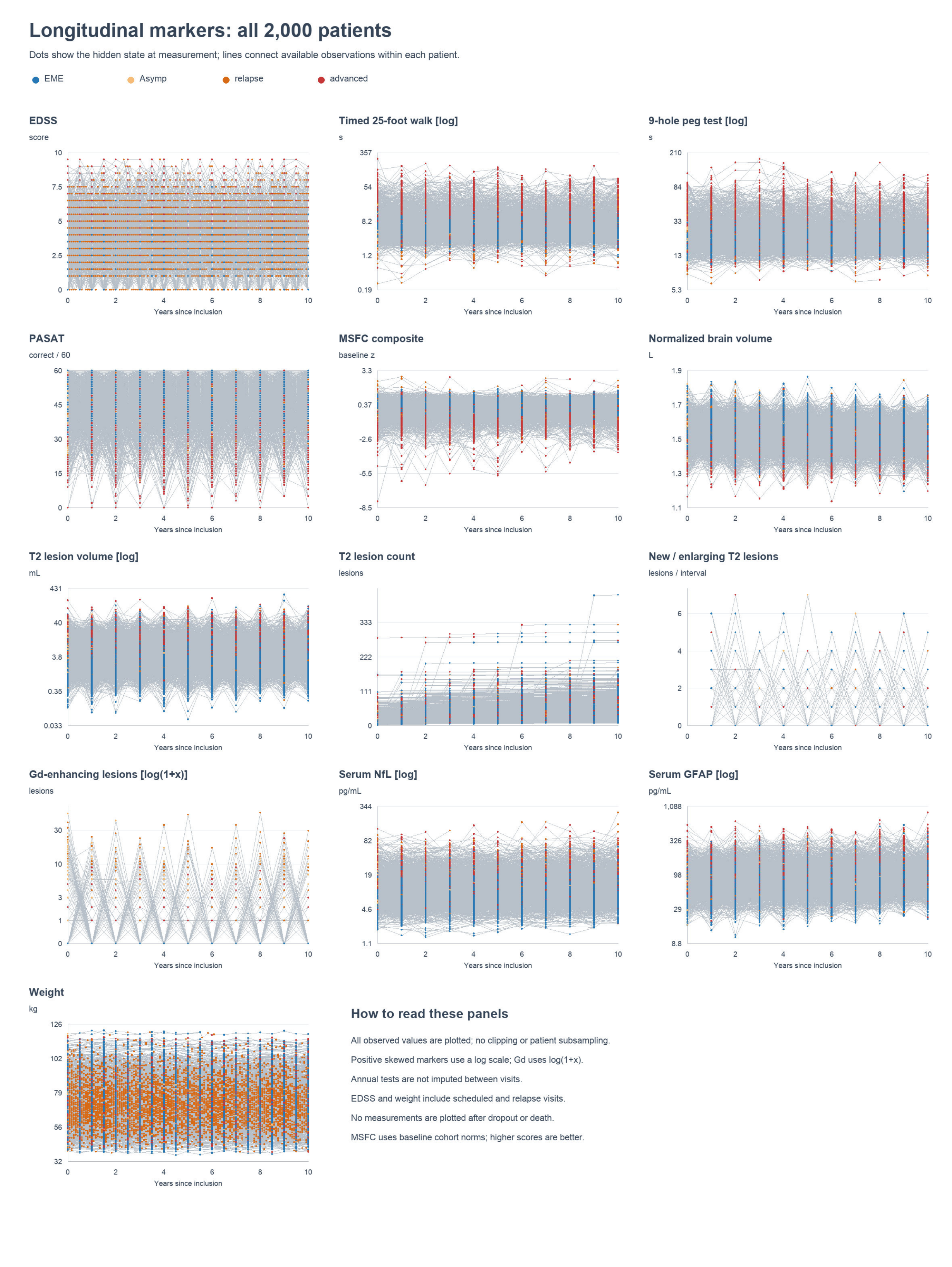}
\caption{Run 12: spaghetti plots of each longitudinal marker for all patients, with points colored by hidden state.}
\label{s1:fig:spaghetti}
\end{figure}

\begin{figure}[p]
\centering
\includegraphics[width=\textwidth,height=0.85\textheight,keepaspectratio]{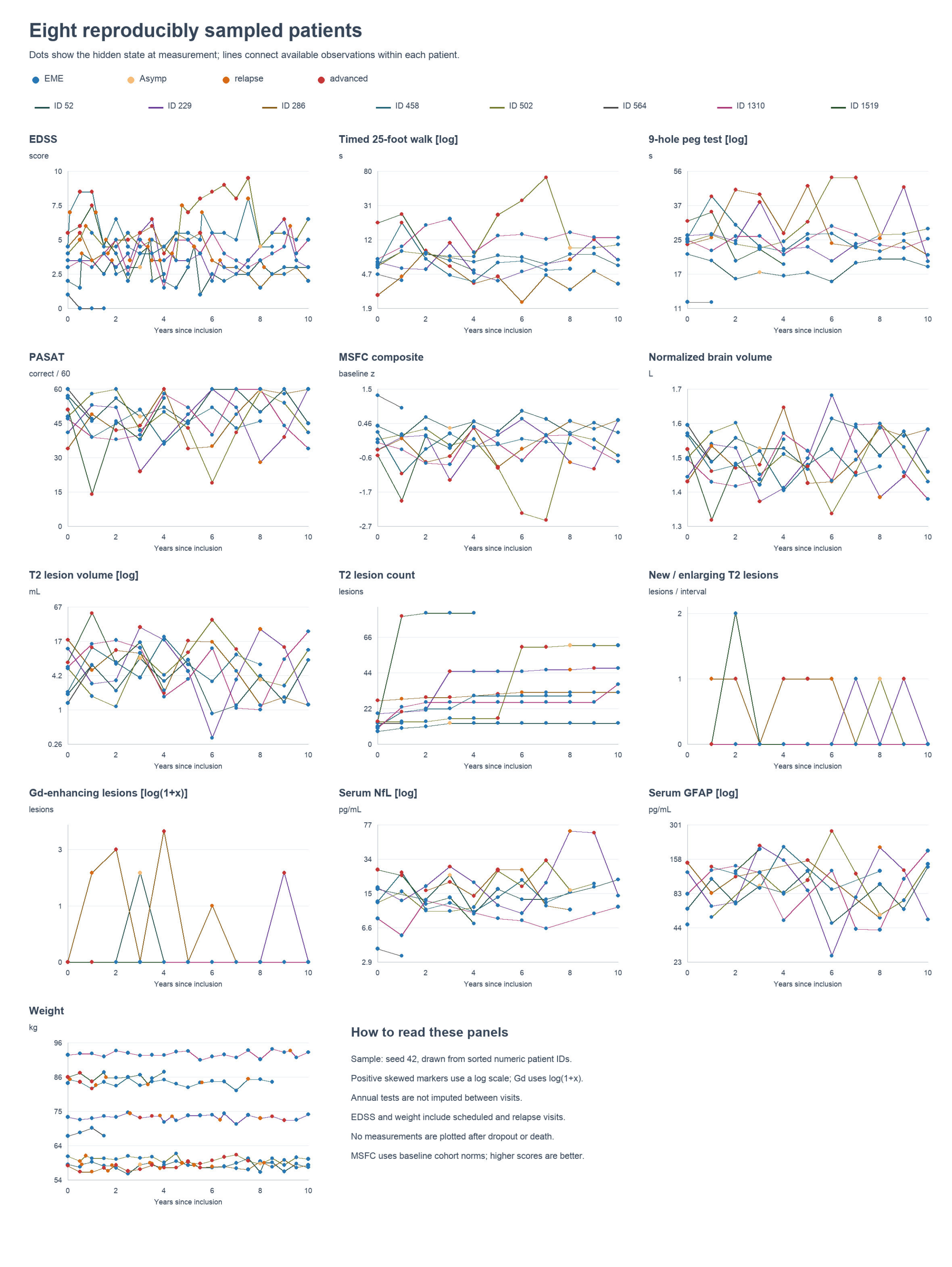}
\caption{Run 12: spaghetti plots of each longitudinal marker for eight randomly selected (reproducible) patient IDs, with lines colored by ID and points colored by hidden state.}
\label{s1:fig:spaghettirandom}
\end{figure}

Figures \ref{s1:fig:alluvial}--\ref{s1:fig:spaghettirandom} show the graphical output of run 12: the yearly movements between hidden states, the longitudinal marker trajectories of all patients, and the trajectories of eight randomly selected (reproducible) patient IDs.

\startsupplement{S2}{S2}\layoutbenchmark\blocklayout

\suppmaketitle{Supplement 2: \\ COPD benchmark}{Documentation of the agentic benchmark generation for the chronic obstructive pulmonary disease use case}

This supplement documents the agentic generation of the synthetic COPD benchmark cohort described in the Results section of the main manuscript. It comprises (\ref{s2:sec:specification}) the completed specification document, (\ref{s2:sec:prompts}) the exact prompts used for completing the specification document and for data generation, (\ref{s2:sec:runs}) the run-by-run calibration results for all 20 datasets, (\ref{s2:sec:calibration}) the calibration outcome and residual discrepancies, (\ref{s2:sec:similarity}) a similarity analysis across runs, (\ref{s2:sec:parameters}) the calibrated parameters across runs, (\ref{s2:sec:trajectories}) the hidden-state trajectories across runs, and (\ref{s2:sec:examplerun}) the documentation of one exemplary run including its validation and sensitivity analyses. The supplement closes with (\ref{s2:sec:chat}) the transcript of the chat conversation in which the specification document was completed with agentic support. In contrast to the multiple sclerosis (MS) use case (Supplement 1), the parameters of the hidden disease model were not taken from a published model. The agent selected and iteratively adjusted them to calibrate the generated data against target summary statistics from a real-world hospital cohort.

\section{COPD specification document}
\label{s2:sec:specification}

This specification document completes the elicitation framework (Table 1 of the main manuscript). It was completed interactively, question by question, with agentic support and in close collaboration with clinical partners (see Sections \ref{s2:sec:prompts} and \ref{s2:sec:chat}), and it was provided to the generation agent in identical form in each of the 20 runs. The following reproduces the agreed specification document in full; the machine-readable version (\code{specification.md}) accompanied each run.

\begin{center}\textbf{A framework to formalize expert knowledge in longitudinal disease cohorts, providing a foundation for generating synthetic data to support method evaluation}\end{center}
\paragraph{1. Clinical context: What is the disease setting, and what is the primary clinical question?}
\begin{itemize}
\item Disease setting: chronic obstructive pulmonary disease (COPD).
\item Cohort definition: patients aged at least 40 years with at least one recorded acute exacerbation; a recorded COPD diagnosis is not required at each prediction landmark. Extract all visits recorded within the specified study period for included patients, subject to the observed follow-up cutoffs below.
\item Default synthetic cohort size: 2243 included patients, matching the source cohort. Keep population size configurable. This target applies after cohort selection and observation rules, not to the number of candidate patients simulated before selection. For other requested sizes, calibrate patient/stay rates and proportions rather than requiring the source cohort's absolute stay count of 8885.
\item Landmark age eligibility: the patient must be at least 40 years old at each eligible live discharge. Determine age at the discharge date rather than using a single fixed age for all landmarks. Extracted visits that do not themselves satisfy landmark eligibility may still form part of the recorded history; visit extraction and prediction-landmark eligibility are distinct.
\item Cohort inclusion requires at least one recorded acute exacerbation at any time in the patient's observed hospital record, including after an earlier prediction landmark. A qualifying exacerbation must be recorded within observed follow-up, not merely occur in the hidden trajectory after observation ends.
\item Include eligible live discharges before the first recorded exacerbation. Retrospective cohort selection may use the later exacerbation, but prediction inputs at each discharge must exclude future exacerbation status, future measurements, and any other information recorded later. The prediction target therefore pertains to this retrospectively selected cohort.
\item Available clinical data are recorded longitudinally during hospital stays.
\item Prediction landmark: discharge from the current hospital stay.
\item Every eligible live discharge during observed follow-up is a prediction landmark; a patient may contribute multiple landmarks. Each landmark has its own 30-, 90-, and 365-day forecast horizons and history restricted to information available by that discharge. A subsequent admission does not invalidate an earlier landmark or its forecast horizons.
\item Evaluation must account for repeated landmarks within patients. Any training/validation/test split should keep all landmarks from a patient together to avoid sharing patient histories across partitions.
\item Primary clinical question: given the patient's observed clinical characteristics and information from previous stays available at discharge, what is the probability of each underlying COPD--cardiovascular state at 30, 90, and 365 days after discharge?
\item Implementation implications: represent hospital admissions and discharges explicitly; retain longitudinal stay history; generate latent state trajectories through at least 365 days after each evaluated discharge. Prediction inputs must be restricted to information available at that discharge; latent future states provide simulation ground truth for evaluation.
\item Qualifying recorded acute exacerbation: a recorded diagnosis code J44.1 or J44.0 in any diagnosis position, including primary or secondary diagnoses, using the user's operational cohort definition. This recorded criterion is distinct from an exacerbated latent disease state, which need not produce a recorded diagnosis or admission.
\item A qualifying J44.1 or J44.0 code is sufficient for the diagnosis criterion for cohort inclusion; no separate recorded COPD diagnosis is required, either for inclusion or at an individual landmark.
\end{itemize}
\paragraph{2. Establish the goals: What should the use of the method to be evaluated achieve? What is the estimand of interest? Is the aim prediction or inference on the disease mechanism, e.g. via causal inference? Which statistical or AI-based method is to be evaluated? Does the method to be evaluated need to uncover parts of the underlying disease model that cannot directly be observed for performing well?}
\begin{itemize}
\item Aim: prediction of future latent disease-state probabilities; keep the specification method-neutral.
\item Target: for each predefined COPD--cardiovascular state s and horizon h in \{30, 90, 365\} days, estimate P(S(d + h) = s | H(d), A(d + h) = 1), where d is a live-discharge time, H(d) contains the observed clinical characteristics and hospital-stay history available at discharge, and A(d + h) indicates being alive at the forecast horizon under the simulated mortality mechanism.
\item At each horizon, the four predicted state probabilities are conditional on survival and sum to one. A patient who dies in hospital before or at that horizon has no living-state outcome at that horizon and is excluded from its living-state outcome evaluation; earlier horizons at which the patient is alive remain eligible. Survival is a condition defining the target, not future information available as a prediction input.
\item Only in-hospital mortality is simulated, so survival in this target refers to the simulation's in-hospital mortality mechanism; out-of-hospital mortality is not represented.
\item The state definitions will be specified in advance. States are not directly observed in the hospital data; discovering or redefining the state categories is not the task.
\item The prediction method must use observed hospital data to account for uncertainty about the patient's underlying disease state and its future evolution.
\item Implementation implications: retain true latent states as explicitly marked simulation ground truth for evaluation, and exclude them from prediction inputs. File placement follows the output structure below; logical separation from predictors is required even for hidden columns in the CSV. True simulated states are available only for evaluation, never as training labels. Model fitting and training must use observed hospital data alone; predefined state definitions remain available as agreed. Keep hidden subgroup labels evaluation-only as well.
\item Prediction-method metrics and alignment of learned outputs to predefined clinical states are deferred beyond the initial data-generation scope. Survival-conditional targets and observation cutoffs are specified below.
\end{itemize}
\paragraph{3. Hidden disease model: What is the underpinning, individual-level hidden disease model (possibly sketched as a graph)?. Are there subgroups?}
\begin{itemize}
\item Four predefined latent states combine COPD status (stable or exacerbated) with cardiovascular (CV) severity (low or elevated):
\begin{enumerate}
\item Stable COPD with low CV severity: lowest admission risk; admissions are uncommon and usually elective, including elective procedures.
\item Stable COPD with elevated CV severity: moderate admission risk; admissions are more often cardiovascular than respiratory. COPD is not the acute trigger, but CV events such as decompensated heart failure or arrhythmia can unmask or worsen underlying COPD.
\item Exacerbated COPD with low CV severity: high admission risk, driven by respiratory failure.
\item Exacerbated COPD with elevated CV severity: highest admission risk; even a modest exacerbation frequently requires admission.
\end{enumerate}
\item The hidden disease model is fully connected: transitions between every pair of distinct states are allowed. Persistence in each state must also be represented.
\item Simulation time step: one day. Each fixed etiological subgroup has its own 4-by-4 daily state-transition probability matrix, including probabilities of remaining in the same state. Each row must contain non-negative probabilities summing to one. Forecast horizons correspond to 30, 90, and 365 daily steps after the discharge landmark.
\item Five etiological subgroups are proposed by the user, informed by Stolz et al., \emph{Towards the elimination of chronic obstructive pulmonary disease: a Lancet Commission} (2022), \url{https://doi.org/10.1016/S0140-6736(22)01273-9}:
\begin{enumerate}
\item Genetic susceptibility.
\item Early-life lung development.
\item Respiratory infections.
\item Tobacco smoke.
\item Other environmental exposures, including biomass exposure.
\end{enumerate}
\item Subgroups modify transition probabilities among the same four clinical states, including susceptibility to exacerbation and recovery from exacerbation. Etiology and underlying inflammatory phenotype may yield different disease trajectories.
\item Within a clinical state, subgroup membership may also modify admission probability, ICU need, and mortality. These effects require separate parameters from disease-state transition probabilities.
\item Candidate qualitative subgroup effects supplied by the user: tobacco-related disease may have greater overlap with elevated CV severity; biomass/environmental disease may have an airway-predominant chronic-bronchitis presentation, milder airflow limitation, and different exacerbation patterns. These are candidate simulation assumptions, not quantified or verified subgroup effects from the citation; directions and magnitudes require confirmation and calibration in step 7.
\item For simplicity, each patient belongs to exactly one etiological subgroup, assigned once and fixed throughout follow-up. Subgroups are mutually exclusive in the simulation; this is a modeling simplification rather than a claim that etiological factors cannot overlap clinically.
\item Etiological subgroup membership is hidden and cannot be directly determined from the observed hospital data. Retain the assigned subgroup in the CSV hidden\_subgroup ground-truth column as specified below; do not expose it as a prediction input. The prediction task does not require an explicit subgroup label as output.
\item Subgroup proportions are configurable calibration parameters, not fixed known prevalences. Initialize at 0.20 for each of the five subgroups in the population before cohort selection; equal proportions are starting values only, not a clinical prevalence assumption or a target for the selected cohort. Require non-negative proportions summing to one. The literature motivation alone does not establish numerical parameters.
\item Admission-risk ordering: state 1 < state 2 < state 3 < state 4. These are qualitative elicited assumptions; numerical admission rates and admission-cause distributions will be specified and calibrated in steps 6--7.
\item Implementation implications: replace the template's three-state model with four states and define a transition model for each subgroup. Keep admission occurrence and cause in the observation process, conditional on the latent state; a latent exacerbation does not automatically imply an observed admission.
\item Within each patient's fixed subgroup, the daily transition distribution depends only on the current clinical state (first-order Markov model). Use a fixed daily transition matrix per subgroup; do not add dependence on time already spent in state, previous exacerbations, age, or calendar time in the initial model. Subgroup-specific matrices remain as previously agreed. Treatment effects will be addressed separately in step 5.
\item Numerical transition probabilities and subgroup proportions will be specified in step 7.
\item Initial admission-state proportions are configurable calibration parameters over the four clinical states, with non-negative values summing to one. They describe the state at a patient's first recorded admission, not state prevalence on an arbitrary outpatient day or a stationary distribution. Do not fix them to equal proportions. Use one shared initial admission-state distribution across all five subgroups, independent of subgroup assignment at initialization. Subgroup-specific transition dynamics operate thereafter. Starting values remain to be specified; assess the resulting proportions after cohort selection and observation rules, which may induce state--subgroup associations in the retained cohort.
\item Death must not be included as an additional absorbing state; the latent disease-state space remains the four COPD--CV states above.
\item Simulate in-hospital mortality only, reflecting the mortality information available in the observational hospital data. Represent it as a separate terminal event that ends the patient's follow-up, not as a fifth disease state. Do not simulate out-of-hospital mortality. No subsequent stays, measurements, or living-state trajectory should be generated after a simulated in-hospital death.
\item Other observed follow-up endings are a fixed study end date and loss to follow-up or transfer outside the hospital network. These end observed follow-up only; the underlying disease trajectory continues for evaluation. Distinguish these observation cutoffs from in-hospital death, which terminates the patient's trajectory.
\item Implement a shared calendar study end date, with patient entry dates determining available observation time. Represent loss to follow-up or transfer as a separate observation-ending event. Use the study calendar and entry-date distribution in step 7 and the independent constant-probability loss/transfer mechanism in step 6.
\item After either observation cutoff, exclude subsequent hospital data from the observed dataset but retain latent states separately through the required evaluation horizons, unless an explicitly modeled terminal event occurs. No unobserved future information may enter discharge-time prediction inputs. Continue simulating unobserved hospital admissions, stays, and in-hospital mortality after the study-end or loss/transfer observation cutoff, using the same generating mechanisms. Use these unobserved events internally to generate evaluation trajectories and determine terminal death; do not export hospital events in the state-sequence JSON or include them in the stay CSV, prediction inputs, or observed-summary calibration. This continuation determines survival and latent-state outcomes through at least 365 days after the last eligible observed live discharge. A simulated in-hospital death during continuation terminates all subsequent trajectories and hospital events.
\item For discharge-based prediction, a stay ending in in-hospital death does not provide a live-discharge prediction landmark. A subsequent in-hospital death is handled using the survival-conditional target and horizon-specific evaluation eligibility defined in step 2.
\end{itemize}
\paragraph{4. Hidden disease model architecture: Can the complexity of the hidden disease model be scaled up later? Is the structure sufficiently modular? The underlying patient condition represents a potentially complex combination of observational characteristics.}
\begin{itemize}
\item Clinical measurement distributions depend only on the current one of the four clinical states, not directly on etiological subgroup membership. Use the same state-specific measurement distributions for all five subgroups.
\item Subgroups can affect observed measurement sequences indirectly through their different state-transition dynamics and hospital-event probabilities, but must not introduce subgroup-specific measurement parameters in the initial model.
\item Implementation implications: configure state-specific measurement parameters separately from subgroup-specific transition and hospital-event parameters. Measurement instruments must not use the hidden subgroup label to generate values. The hospital variables and coding mechanisms are specified in step 6; no field-level missingness is simulated initially.
\end{itemize}
\paragraph{5. Treatment consideration: Is treatment relevant for the goal (step 2)? If causal estimation is to be evaluated, the generating model must represent both treated and untreated courses, as treatments are not randomized. Therefore, which treatment rules and which consequences on the disease process are to be added, while the disease itself evolves as before, so that the target treatment effect is known by construction? If not, should treatment patterns still be included to reflect heterogeneity in real data?}
\begin{itemize}
\item Initial simulation decision: omit explicit treatment effects. The subgroup-specific daily transition probabilities should reflect the care patterns already present in the source cohort.
\item The initial goal is prediction, not causal treatment-effect estimation. Do not construct separate treated/untreated trajectories or claim a known causal treatment effect.
\item Implementation implications: disable the template's PostStayIntervention and treatment transition group in the active cohort specification. Preserve reusable framework classes and CSV/logging behavior; the existing treatments output may remain empty. Do not add treatment assignment or treatment-dependent transition overrides to the initial model.
\item Observed OPS procedures are generated as specified in step 6, without explicit effects on disease transitions; no additional treatment variables are required in the initial output.
\end{itemize}
\paragraph{6. Observation process: What triggers an observation of the underlying disease process, and how accurately and at what granularity will it be observed? What are the criteria for the measurements (e.g., their suitability for prediction)?}
\begin{itemize}
\item Observed data contain multiple hospital visits/stays (\code{fall}) per patient. Preserve patient and stay identifiers so that stay-level features and multiple code records can be linked without treating repeated codes as separate stays.
\item Hospital stays must not overlap for the same patient. Apply the admission process only while the patient is outside hospital; do not generate a second admission during an ongoing stay. After a live discharge, the patient becomes eligible for subsequent admission starting on the following calendar day. Do not generate same-day readmissions in the initial daily-step model, even if a minute-level duration leaves time on the discharge day. Apply the same convention after unobserved live discharges during evaluation continuation. When assessing real-data readmission targets, report any mismatch attributable to real same-day readmissions rather than silently changing the supplied target definitions.
\item Daily admission probability depends only on the current clinical state and the patient's fixed hidden subgroup. In the initial model, do not add direct effects of age, sex, previous admissions, time since discharge, or calendar time. Admission probabilities are constant over calendar time for a given state/subgroup; observed admission sequences can still depend indirectly on disease-state evolution. Calibrate these probabilities separately from the codebook's primary-diagnosis distribution conditional on admission, preserving the agreed state-specific admission-risk ordering.
\item Requested observed variables:
\begin{itemize}
\item \code{admission\_age}: age at hospital admission (the supplied field name; also described as age\_at\_admission).
\item \code{gender}: sex, using supplied source-cohort categories M and W, with proportions 0.593 and 0.407 respectively.
\item \code{admission\_d}, \code{discharge\_d}: admission and discharge dates.
\item \code{los}: hospital length of stay in minutes.
\item Discharge diagnoses: primary diagnosis representing the main reason for the stay, and secondary diagnoses, recorded as confirmed ICD-10-GM codes.
\item Executed procedures: OPS codes.
\item \code{ICU\_los\_minutes}: ICU length of stay in minutes.
\item \code{dead\_in\_fall}: in-hospital death indicator (0 or 1).
\end{itemize}
\item Code records use \code{code\_type} in \{\code{diagnosis}, \code{ops}\} and \code{code} for the code value. For diagnoses, \code{d\_hierarchy} is \code{H} for primary or \code{N} for secondary. For OPS records, \code{d\_hierarchy} is \code{NA} (not applicable).
\item Initial coding scope: the supplied codebook.json already represents the selected set. Make all diagnosis and OPS codes in it eligible for generation in their documented roles (primary distributions, secondary templates, and procedure mappings); no further subset selection is required. Do not invent additional codes or require every eligible code to occur in every generated cohort. Retain the agreed grouping convention: output J44.1 represents source J44.1/J44.0, so no additional standalone J44.0 output category is required.
\item Within each stay, each diagnosis code and each OPS code appears at most once; represent presence/absence rather than repeated coding entries. Keep exactly one primary diagnosis; exclude its code from the secondary-diagnosis collection. Deduplicate at the agreed grouped-code level. Repeated occurrences of the same code across different stays remain allowed.
\item When calibrating code counts, use distinct grouped codes per stay under this convention. The user confirms that codebook \code{mean\_secondary\_counts} and \code{mean\_ops\_counts} were calculated using distinct grouped codes per stay, without repeated entries. They are compatible with the agreed code-count convention and may be used as calibration targets; raw repeated-entry counts are not interchangeable with them.
\item Data availability: admission age is available at admission; all other listed variables are recorded at discharge in the source data. At each live-discharge landmark, the completed current stay and previously available stays may contribute predictors. A fatal stay is retained in observed data but is not a live-discharge landmark.
\item Discharge diagnoses retain admission context rather than describing only the discharge-day state: an exacerbation that prompted admission may yield J44.1 even if COPD has stabilized before discharge. Under the agreed initial simplification, primary diagnosis is sampled from admission-day state and secondary diagnoses from its templates; later within-stay changes do not directly update diagnosis probabilities.
\item Generate discharge diagnoses from admission context and the agreed primary/secondary codebook mechanisms, without a direct dependence on subsequent within-stay states. They remain indirect observations: they must not expose the true discharge state or subgroup label. The state-only measurement rule in step 4 applies through admission-state-based primary coding; no direct subgroup or later-state effects are added to diagnosis coding.
\item Agreed primary-diagnosis mechanism: sample one primary diagnosis using the codebook \code{stayprob} distribution for the admission-day latent clinical state (normalize small rounding deviations in the row sums). Retain that diagnosis as the main reason for the stay even if the patient improves before discharge; make it available in observed data only at discharge/stay completion.
\item Initial secondary-diagnosis mechanism: use only the primary-diagnosis-specific secondary templates and supplied co-occurrence inputs. Do not additionally adjust probabilities for later within-stay state changes. This simplification supersedes the earlier proposal to incorporate the full within-stay trajectory into secondary coding. Secondary diagnoses remain indirect, probabilistic observations and must not be equated with directly observed latent states.
\item Agreed procedure mechanism: generate distinct grouped OPS codes conditional on the stay's primary and secondary diagnoses using \code{ops\_mapping}, without an additional direct subgroup effect. Subgroup effects on procedures arise indirectly through disease course and hospital events. The rule combining multiple diagnosis-specific OPS probabilities must be specified explicitly; these conditional probabilities are not automatically additive or a normalized distribution over mutually exclusive procedures. Calibrate resulting OPS frequencies and counts against the compatible codebook targets.
\item ICU use is determined once at admission from the admission-day clinical state and fixed subgroup, as agreed below. In-hospital mortality is evaluated during the stay using the daily mechanism below. Neither is determined from the final/discharge state alone. An in-hospital death ends the stay and the patient's trajectory, so no subsequent improvement or live discharge occurs after death.
\item For simplicity, ICU use and in-hospital mortality have no direct age or sex effects in the initial model. ICU occurrence depends on admission-day state and fixed subgroup; daily mortality depends on current-day state and fixed subgroup. Do not introduce age/sex coefficients for these events during calibration.
\item Agreed ICU occurrence mechanism: make one Bernoulli decision at admission about whether the stay includes ICU use, with probability depending only on admission-day clinical state and fixed subgroup. Do not perform daily ICU-initiation checks or add later ICU use triggered by subsequent state changes in the initial model. For ICU-positive stays, sample a positive ICU duration using the agreed log-normal family and cap it at actual hospital LOS; otherwise record zero. The initial model represents total ICU minutes only, without ICU entry/exit timestamps or repeat episodes. This decision replaces the earlier broader proposal that ICU occurrence depends on the full within-stay state course; mortality retains its daily mechanism.
\item Positive ICU-duration distribution parameters depend only on admission-day clinical state and are shared across all five subgroups. Do not add direct subgroup, age, sex, or subsequent-state effects to the sampled positive duration. Subgroups still affect ICU occurrence and may indirectly affect the recorded duration through mortality shortening actual hospital LOS and the agreed ICU-duration cap. Calibrate recorded ICU summaries after applying these mechanisms.
\item Agreed mortality mechanism: on each day while hospitalized, in-hospital death risk depends only on that day's current clinical state and the fixed subgroup. Do not add a separate effect of earlier states, prior admissions, or elapsed stay duration. Earlier states affect cumulative mortality through the risks incurred while occupying them, not through an additional history term. Apply risk only during hospital occupancy, terminate the stay and trajectory at death, and calibrate the resulting patient-level observed death proportion to the supplied target. Specify partial-day exposure/event ordering consistently with sampled minute-level stay duration; no mortality risk is applied outside hospital.
\item Decide ICU occurrence once at admission using information available then; evaluate mortality sequentially using information available up to each simulated day. Do not use future states to determine an earlier event. Event probabilities, ICU duration, and the effects of state history and subgroup require parameterization in step 7.
\item Hospital length of stay: at admission, sample a planned duration from a distribution depending only on the admission-day clinical state. Use the same state-specific duration distributions across subgroups. Do not use subsequent state changes or recovery to change the planned live-discharge time in the initial model.
\item In-hospital death can terminate the stay before the planned live discharge. Record the actual elapsed duration as \code{los}, set \code{dead\_in\_fall = 1}, and do not create a live-discharge prediction landmark. For survivors, actual duration equals the sampled duration. Use the log-normal duration families below; minute-level sampling and daily event alignment are implementation conventions to document.
\item Agreed initial duration families: use right-skewed positive distributions, initially log-normal, for planned hospital LOS and positive ICU durations. Planned hospital LOS parameters depend only on admission-day state as agreed. Represent no ICU use separately with ICU\_los\_minutes = 0; a positive-duration distribution applies only when ICU use occurs. Calibrate resulting actual hospital LOS and all-stay ICU summaries, including zero ICU time and effects of mortality, rather than equating latent log-normal parameters with observed aggregate means. Agreed bounding rule: cap generated ICU duration at actual hospital LOS, including when in-hospital death shortens the stay: ICU\_los\_minutes = min(generated positive ICU duration, actual los) when ICU use occurs. Calibrate ICU-duration summaries after this cap is applied. Daily/minute event alignment remains to be documented. Treat supplied sample minima/maxima as diagnostics rather than automatic log-normal support limits.
\item Demographic handling: age follows patient/calendar time rather than being generated from disease state. Sex is a patient-level characteristic rather than a new state-dependent draw at every stay; use the supplied M/W encoding and proportions. State-only measurement distributions in step 4 apply to clinical measurements, not to redefining demographics or deterministic date/duration fields.
\item Initial demographic generation: generate baseline age and sex independently of hidden etiological subgroup membership, without subgroup-specific demographic distributions. Calibrate overall age and sex distributions to the supplied cohort summaries after selection. Also generate age at first admission and sex independently of each other, using the supplied overall cohort distributions. Do not introduce age-by-sex demographic parameters in the initial model. Assess these demographic summaries after cohort selection, since generation assumptions alone do not guarantee retained-cohort fit.
\item Derive discharge age for landmark eligibility from admission age and elapsed time, with the convention depending on the available age precision. Keep the supplied \code{admission\_age} field distinct from discharge age.
\item Implementation implications: replace the template's example BMI/marker1 measurements with the requested hospital data. Explicitly generate linked admission/discharge events, diagnoses, procedures, ICU duration, and in-hospital death. Specify how the daily latent states generate within-stay observations and minute-level durations; dates, \code{los}, and ICU duration must be mutually consistent, with 0 <= ICU\_los\_minutes <= los.
\item Remaining technical choices: secondary-code/co-occurrence and multiple-diagnosis OPS probability combination rules, minute-level duration handling, and partial-day mortality/event ordering. Choose and document consistent configurable implementation defaults; do not treat these as additional observed facts. Numerical calibration targets are supplied in step 7.
\item Loss to follow-up or transfer outside the network: use a constant daily event probability shared by all patients, independent of disease state, etiological subgroup, and hospital history. Use a daily probability of zero in the baseline scenario, with configurable nonzero rates for sensitivity analyses as described below; the illustrative 0.01\% per day discussed during elicitation is not an agreed parameter.
\item Data availability clarification: no dates or counts identifying loss/transfer are available. The daily loss/transfer probability cannot be estimated directly from the supplied summaries; treat it as an externally assumed sensitivity parameter rather than claiming it is empirically identified. A last recorded stay alone is not a known loss/transfer event. Agreed baseline daily loss/transfer probability: 0. This is a simplifying scenario assumption, not an estimate that no real patients leave the network. Retain the mechanism for sensitivity analyses with nonzero rates; their values remain to be specified. The fixed study end date still ends observed follow-up in the baseline scenario.
\item Loss/transfer permanently ends subsequent observed follow-up, while the latent trajectory continues for evaluation. The observation window ends at the earlier of this event and the fixed study end date (or an observed in-hospital death, which also ends the trajectory).
\item If the study-end or loss/transfer cutoff occurs during an ongoing hospital stay, exclude that incomplete stay from the discharge-level observed dataset: it contributes no discharge record, codes, or prediction landmark. Retain the ongoing latent trajectory separately for evaluation. A stay ending in an observed in-hospital death before the observation cutoff is complete and retained as a fatal stay, without a prediction landmark.
\item Initial simulation: all requested fields are complete for every retained stay; do not simulate field-level missingness. Absence of procedures is represented by an empty OPS code collection (or no linked OPS rows), not a missing value or an invented procedure code. Absence of ICU use is represented by \code{ICU\_los\_minutes = 0}. OPS \code{d\_hierarchy = NA} means not applicable, not missing clinical information. In-hospital death is always recorded explicitly as 0 or 1.
\end{itemize}
\paragraph{7. Parameter sources: How are the parameter values of the hidden disease model (step 3) and the observation process (step 6) to be determined? Where will the information come from, e.g., expert knowledge, published summary statistics, or individual-level data? Are there subgroups with different dynamics that matter for the outcome? If so, their distribution and subgroup-specific target values must be provided alongside the overall parameters.}
\begin{itemize}
\item Study calendar supplied by the user: start date 2017-01-01 (1 January 2017); end date 2024-03-01 (1 March 2024). These bound observed data collection, not the latent trajectory retained for evaluation. Agreed observed study window: [2017-01-01 00:00:00, 2024-03-01 00:00:00), using Europe/Berlin local time consistently with the supplied R extraction code. The start is inclusive and the end exclusive: 1 March 2024 is not an observation day. A stay completed at or after the cutoff is not retained as a completed observed stay; evaluate the cutoff with timestamps before any date-only formatting.
\item Supplied sources: \code{summaries\_variante2.md} provides observed cohort summaries; \code{codebook.json} provides code-generation inputs, including user-supplied latent-state assumptions. Treat latent-state-conditioned values as assumptions rather than directly observed state labels.
\item First recorded admission year targets among included patients: 2017: 630; 2018: 433; 2019: 303; 2020: 232; 2021: 241; 2022: 214; 2023: 161; 2024: 29. Counts sum to 2243 and supplied proportions agree to rounding precision. These describe first observed admissions within the study window, not COPD onset or first-ever hospital admission. The 2024 observation window ends on 1 March, so do not spread its entries over a full calendar year.
\item Reproduce this entry-year distribution in the retained cohort after cohort selection; do not assume applying these weights before selection automatically preserves the observed distribution. Agreed within-year entry-date distribution: sample first recorded admission dates uniformly over the intersection of that calendar year and the observed study period, while matching the supplied annual proportions in the retained cohort. This initial model does not impose seasonal variation in first-admission dates; 2024 sampling is restricted to the period up to the study-end cutoff. If simulation begins at first observed admission, initialize the patient as admitted with an admission-conditioned state distribution, rather than treating that date as an arbitrary outpatient start.
\item Observed calibration targets supplied: 2,243 patients and 8,885 stays; sex M 0.593 / W 0.407; age at first admission mean 69.23, SD 10.12, median 69, IQR 15, range 40--100; visits per patient mean 3.96, SD 4.16, median 3, IQR 4, range 1--49; admission-to-next-admission interval median 70 days, IQR 196 days; patient-level proportion with any observed in-hospital death 0.1810076. Do not interpret that mortality proportion as a per-stay or daily probability.
\item Hospital LOS summary units are confirmed as hours: mean 218.47, SD 234.88, median 159.98, IQR 164.9, minimum 1.2, maximum 3672.72. Convert these targets to minutes (multiply by 60) when calibrating the generated \code{los} field; mean 13108.2 minutes and maximum 220363.2 minutes. ICU LOS remains in minutes (mean 3957.73, median 1312.33, maximum 95148), calculated across all stays including zero ICU time. These are unconditional targets, not durations conditional on ICU use; use the ICU-use prevalence supplied below to separate occurrence from positive duration. The corrected units remove the apparent maximum-duration inconsistency; per-stay ICU duration must still not exceed hospital LOS. Codebook \code{mlos} is confirmed to be in days; multiply by 1440 to convert to the generated \code{los} unit of minutes. These diagnosis-specific means remain calibration inputs under the agreed admission-state-only duration model.
\item Codebook structure: \code{stayprob} supplies P(primary diagnosis | latent state), not the daily probability of admission; its four rows sum approximately to one with rounding differences. \code{stay\_template} supplies primary-code-specific mean LOS, secondary-code probabilities, and mean diagnosis/procedure counts; \code{mult\_side\_side} supplies secondary-code pair multipliers; \code{ops\_mapping} supplies OPS probabilities conditional on ICD codes. Sampling rules and probability denominators must be reconciled before implementation.
\item The codebook mostly uses aggregated ICD categories (e.g. J44), with explicit J44.1 in the exacerbated-state primary-code distributions. Confirmed codebook grouping: \code{J44} groups source codes J44.8 and J44.9; \code{J44.1} is the clinician-defined exacerbation category grouping source codes J44.1 and J44.0. Use the grouped \code{J44.1} category in any diagnosis position to implement the qualifying-exacerbation criterion when working with grouped codes. Grouped \code{J44} does not qualify. Apply these semantics consistently to primary/secondary diagnosis templates and OPS mappings. Agreed output representation: retain these grouped categories in the synthetic output; do not reconstruct individual source subcodes. Document the local grouping convention alongside the output so grouped J44.1 is understood to include source J44.0, and grouped J44 represents J44.8/J44.9.
\item Codebook primary-code-specific LOS is a potential conflict with the agreed admission-state-only LOS model: use only as a calibration source unless a change to the agreed dependency structure is explicitly chosen.
\item ICU-use prevalence supplied by the user: P(ICU\_los\_minutes > 0) = 0.5905418 across retained hospital stays. Calibrate ICU occurrence to this target and unconditional ICU-duration summaries jointly; do not treat the reported all-stay mean as the mean among ICU stays. This resolves the previously noted need for ICU-use prevalence.
\item Calibrate subgroup proportions jointly with a limited, explicitly selected set of disease-transition and hospital-event parameters, starting from equal pre-selection proportions. Evaluate observed-summary fit after applying the study window, observation cutoffs, and cohort/landmark eligibility rules. Report both pre-selection and retained-cohort subgroup proportions; selection may change the mixture.
\item Hidden subgroup proportions and subgroup-specific dynamics are not assumed uniquely identifiable from aggregate hospital summaries. Compare alternative plausible mixtures and parameter settings through sensitivity analyses; a good summary-statistic fit does not establish that the inferred etiological proportions or latent dynamics are correct. Clinical plausibility constraints and the subset of free parameters remain to be specified.
\item No expert expectations for latent-state persistence or recovery durations are available. Do not invent clinician-elicited duration targets. Use explicitly documented, configurable exploratory bounds for transition parameters and investigate sensitivity to these bounds; calibration fit alone does not establish clinically correct state durations or etiological subgroup identities.
\item No numerical transition probabilities are supplied; only qualitative subgroup differences are currently available. Estimate plausible transition parameters by simulation-based calibration against observed cohort summaries, jointly accounting for admission and observation mechanisms. Calibration yields compatible generating scenarios, not a uniquely recovered true latent disease process.
\item Agreed hospital-event parameterization: admission, ICU occurrence, and daily in-hospital mortality each use shared state-specific baseline probabilities plus event-specific subgroup modifiers, rather than a separate freely calibrated probability for every state--subgroup combination. For each event, use the same subgroup modifier across the four states initially; modifiers may differ between admission, ICU use, and mortality. Apply admission parameters to the current outpatient state, ICU-occurrence parameters to admission-day state, and mortality parameters to the current inpatient state, as specified above. Choose a probability-valid link and a reference/normalization convention so baseline parameters and subgroup modifiers are not redundant. Preserve the agreed admission-risk ordering within each subgroup. Numerical parameters and bounds remain calibration choices; subgroup effects are not established clinical estimates.
\item Avoid fitting five unrestricted 4-by-4 transition matrices from the current summaries alone (60 free off-diagonal daily transition probabilities, in addition to subgroup proportions and hospital-event parameters). Agreed initial parameterization: a shared baseline transition structure plus a small number of subgroup-specific modifiers for exacerbation onset and recovery. Do not independently calibrate five unrestricted matrices. Keep CV transition parameters shared across subgroups initially; additional CV-specific subgroup modifiers require a later explicit extension. Preserve positive probabilities for all allowed transitions and valid row sums. The precise mapping of onset/recovery modifiers to simultaneous COPD--CV transitions, parameter bounds, and a reference/normalization convention separating baseline rates from subgroup modifiers remain to be specified.
\item Existing summaries constrain aggregate utilization, durations, code patterns, and mortality. Additional temporal summaries, if available, should constrain disease dynamics: readmission within 30/90/365 days of live discharge and transitions between diagnosis patterns across successive stays, with explicit denominators and follow-up handling. Use the supplied targets and agreed tolerances below; parameter bounds, optimization weights, and optimization procedure are configurable implementation choices to document.
\item Supplied recorded all-cause readmission targets per eligible live discharge: within 30 days, 2389/8393 = 0.2846420 (2093 distinct patients); within 90 days, 3782/8204 = 0.4609946 (2066 patients); within 365 days, 5046/7367 = 0.6849464 (1959 patients). Reported proportions agree with their counts to rounding precision. Multiple landmarks per patient are included and each horizon has its own denominator; these are not proportions of unique patients.
\item Reproduce the same readmission-summary extraction when calibrating: the supplied R procedure requires the full calendar window after discharge before study end and counts the next recorded admission, including fatal admissions, without conditioning on survival at the horizon. These utilization targets are distinct from the survival-conditional latent-state prediction target. Patient-specific loss/transfer cutoffs are unavailable, as confirmed above; interpret these as recorded-network readmission targets with administrative study-end handling. Do not compare simulated latent/unobserved admissions with these observed readmission targets.
\end{itemize}
\paragraph{8. Realism and feasibility check: (i) Is the generated data sufficiently similar to the observed clinical data, i.e., has it captured the key nuances necessary to achieve the goal? (ii) Can the goal (step 2) be addressed, at least in principle, with an analysis of the data as they would be observed, e.g., by detecting different endo-phenotypes? For example, this can be implemented by checking calibration of synthetic data with summary statistics from real data or publications.}
\begin{itemize}
\item Scope: validate synthetic data generation. Training or benchmarking a prediction method, and its Brier score, log loss, or prediction-calibration plots, are outside the initial generation scope and are not prerequisites for generating the cohort.
\item Observed-data calibration: after applying cohort selection and observation rules, compare synthetic and supplied real-data summaries using identical units, code groupings, denominators, and horizon eligibility. Include demographics, first-admission years, stays per patient, admission intervals, hospital/ICU durations, ICU-use prevalence, patient-level in-hospital mortality, readmissions at 30/90/365 days, and diagnosis/procedure frequencies, counts, and supported co-occurrence patterns. Distinguish observed empirical targets from latent-state-conditioned codebook assumptions. Report discrepancies and unsupported targets rather than silently relaxing model assumptions.
\item Internal consistency checks must pass: valid transition probabilities; fixed subgroup per patient; no overlapping stays; coherent dates and minute durations; ICU duration between zero and actual hospital LOS; complete requested fields; unique grouped codes per stay with one primary diagnosis; correct eligibility and study-window handling; no observed records after observation cutoffs; and no trajectories or events after death. Retain fatal completed stays without creating live-discharge landmarks.
\item Evaluation-ground-truth checks: retain patient/stay/landmark linkage and separate latent states, subgroup membership, survival status, and unobserved hospital events from predictor data. Supply the true state at each eligible discharge's 30/90/365-day horizon when alive; otherwise mark the living-state outcome as unavailable due to death. Continue simulation beyond observation cutoffs as agreed. Ground truth must never be exposed as an observed predictor or training label.
\item Reproducibility and robustness: expose a random seed and report the generating parameters. Check calibration over multiple seeds to distinguish systematic mismatch from simulation variability; do not require exact equality of every summary in one random cohort. Use the agreed priorities, acceptance tolerances, and validation replication below; numerical optimization weights are implementation settings to document.
\item Agreed calibration priorities: prioritize readmission proportions at 30/90/365 days, ICU-use prevalence, patient-level in-hospital mortality, and hospital/ICU length-of-stay summaries over detailed diagnosis/procedure co-occurrence patterns. Detailed code co-occurrence is a secondary fit objective; report residual discrepancies rather than improving it at the expense of the higher-priority targets. This choice does not waive structural consistency checks, cohort eligibility, or the requirement to generate the requested code fields. Other summary targets remain part of the calibration report; use the acceptance tolerances below; numerical optimization weights remain configurable implementation settings.
\item Agreed initial acceptance tolerances, kept configurable: each 30/90/365-day readmission proportion, ICU-use proportion, and patient-level in-hospital mortality proportion must be within 10 percentage points (absolute proportion error <= 0.10) of its real-data target. Mean and median hospital LOS and ICU LOS must each have relative error <= 20\% (absolute difference divided by the positive real-data target <= 0.20). Percentage-point tolerances are not relative percentage errors. Assess each target separately using averages of the corresponding summary across validation simulation runs, and report between-run variability and individual-run results; good fit on one target must not compensate for a tolerance failure on another. Other summaries remain reported diagnostics unless additional tolerances are agreed.
\item Agreed validation replication: start with 10 independently seeded runs, each containing the configured number of included patients (default 2243). Use fresh validation seeds not used to tune parameters. Increase to 30 runs if a high-priority target is near its acceptance boundary or between-run variability makes the pass/fail conclusion uncertain. Report replicate means, between-run variability, and Monte Carlo uncertainty of the means; keep replicate counts configurable. Do not select only favorable seeds or tune parameters against held-out validation results without subsequently validating the revised parameters on fresh seeds.
\end{itemize}
\paragraph{9. Complexity check: Is the complexity of the generating model minimally sufficient for the goal, i.e., neither too simple nor unnecessarily complex? For example, the architecture of the software implementation of synthetic data generation should not contain unnecessary complexity that might imply further implicit assumptions on the disease or observation process.}
\begin{itemize}
\item Agreed rule: keep the initial model limited to the components and dependencies explicitly agreed above. Add complexity only if calibration shows a meaningful mismatch that cannot be resolved by adjusting existing parameters within valid and clinically plausible bounds.
\item Before extending the model, check summary definitions, units, cohort selection, observation rules, implementation correctness, and simulation variability. Identify which high-priority targets remain mismatched and document why the current structure cannot adequately reproduce them.
\item Introduce the smallest justified extension, document its additional assumptions and parameters, and reassess fit across random seeds against the simpler model. Do not add hidden subgroups, history dependence, demographic effects, treatment effects, or measurement dependencies solely to improve low-priority detailed code co-occurrence.
\item Retain configurable, separate disease, hospital-event, coding, and observation components so later extensions can be evaluated without changing unrelated mechanisms. Unresolved numerical and event-ordering conventions must be documented before implementation; completing the nine framework questions does not by itself resolve those choices.
\end{itemize}
\paragraph{Agreed output structure}
\begin{itemize}
\item Final deliverables: after parameter calibration and validation against the agreed acceptance criteria, write the final calibrated stay-level CSV dataset and the corresponding hidden-state-sequence JSON file to disk. These are required generated artifacts, not merely printed summaries or calibration diagnostics. Use the same final simulation run, calibrated parameter set, patient identifiers, and recorded generation seed for both files so the observed stays and ground-truth sequences correspond exactly. Do not deliver intermediate calibration runs as the final cohort. If validation does not meet the agreed criteria, report the unmet targets and do not label an output as successfully calibrated.
\item The final CSV contains the observed hospital-stay data plus the explicitly requested evaluation-only \code{admission\_hidden\_state} and \code{hidden\_subgroup} columns. The final JSON contains only the corresponding per-patient date-indexed hidden-state sequences and linkage metadata, as specified below. Make both output file paths configurable. Preserve the existing stdout CSV interface as a supported option, alongside writing the required final CSV artifact; keep summary logs on stderr.
\item One stay-level CSV dataset with one row per retained, completed observed hospital stay, including fatal stays. Include patient ID \code{PID}, stay ID \code{fall}, \code{admission\_age}, \code{gender}, \code{admission\_d}, \code{discharge\_d}, \code{los} (minutes), \code{ICU\_los\_minutes}, and \code{dead\_in\_fall}.
\item Include all diagnoses and OPS procedures for that stay in a JSON-encoded \code{codes} collection within the CSV cell. Each code object contains \code{code\_type}, \code{d\_hierarchy}, and \code{code}, using the agreed grouped codes and H/N/NA conventions. This preserves one row per stay and avoids multiplying stay records by code count. An empty procedure collection means no OPS procedures, not missing data.
\item Include \code{admission\_hidden\_state} and \code{hidden\_subgroup} in the same CSV as explicitly marked ground-truth columns. The state is the admission-day state; subgroup is fixed per patient. These columns must be excluded from all prediction-model training and predictor inputs. Their inclusion is an explicit exception to physical separation of ground truth into separate files, not permission to use latent labels for training.
\item One JSON file contains only each included patient's generated daily hidden-state sequence, linked by \code{PID} and indexed by calendar date. No hospital events, diagnoses, procedures, ICU records, or subgroup labels are included in this JSON. Patient identifiers and date indexing are linkage metadata, not additional clinical events.
\item Sequences start at the simulated first recorded admission and continue through the required evaluation horizons, including beyond observed follow-up cutoffs. Stop a sequence at simulated in-hospital death; never append a death state or generate living states after death. Retain the simulated evaluation endpoint internally so death-related truncation is distinguishable from ordinary horizon completion without exporting hospital events. Agreed daily indexing: each calendar-date entry records the state at the start of that simulated day, before that day's hospital events. Include the death-date entry as the last living state and omit all subsequent dates; do not encode death as a clinical state. Admission hidden state uses the admission day's state under the same convention. For patients initialized on their first admission date, that date's initial state is the first sequence entry. Evaluate a forecast at the start-of-day state on the calendar date 30/90/365 days after the discharge date; survival eligibility still depends on whether death has occurred by that evaluation instant. Document this date-grid convention rather than implying minute-exact forecast times.
\item Keep CSV output on stdout and summary logs on stderr as in the template; add a configurable output path for the trajectory JSON. Do not mix the JSON document into the CSV stream. Document state/subgroup encodings and the date-indexing convention alongside the outputs.
\end{itemize}

\section{Prompts used for specification and data generation}
\label{s2:sec:prompts}

The specification document was completed interactively in the ChatGPT application (OpenAI Version 26.1111.71704, powered by the model \code{ChatGPT-6.1 Sol}) with agentic support – hereinafter referred to as the 'agent'. The agent had access to a folder containing a markdown document with unanswered framework questions (Table 1 from the main manuscript; \ref{s2:sec:specification}), and a generic code template (\code{syntheticcohort.py}, Supplement 3). Rather than submitting a single comprehensive prompt, a prompt-chaining approach was used: the task was decomposed into a sequence of prompts, each formulated in response to the agent's preceding output. The chain was initialised with two fixed prompts (Prompts 1 and 2 below) that were submitted unchanged at the start of the session. All subsequent steps were interactive exchanges in which the agent completed \code{specification.md} question by question, asked context-sensitive follow-up questions, and requested the summary statistics needed for calibration (Section \ref{s2:sec:specification}, step 7). An excerpt of the full conversation is provided in Section \ref{s2:sec:chat}.

For data generation, the agent ran in 20 independent repetitions an identically configured working directory containing the specification document (\code{specification.md}), the code template (\code{syntheticcohort.py}, Supplement 3), and the requested target summaries of the real-world cohort (\code{codebook.json}, \code{summaries\_variante2.md}). Because the inputs were identical across runs, any variation in the resulting cohorts and calibrated parameters can be attributed to the stochastic behavior of the LLM rather than to differences in the supplied material. In each run, the single fixed prompt below (Prompt 3) was executed once, without further interactive exchanges. In contrast to the MS use case (Supplement 1, S1.2), no separate checking prompts were issued during generation: calibration and requirement checks were part of the generation task itself. The cross-run comparison reported in Section \ref{s2:sec:runs} was performed after completion of all 20 runs in a separate session (Prompt 4 below), by recalculating statistics from the final stay-level CSVs without re-running any simulation.

The interactive completion of the specification document followed a characteristic pattern. The agent addressed the framework questions in a structured, item-by-item manner, but additionally engaged in context-sensitive follow-up questioning, which made the specification more precise and the operational instructions more granular; questions that might otherwise have been overlooked were raised early. Whenever a question was unclear, it could be clarified interactively (e.g., by asking ``What do you mean?''), and the agent responded with explanations and illustrative examples before adapting the document and moving to the next question. At step 7 of the framework, the agent proposed the summary statistics required for calibration and, afterwards, asked clarifying questions about their calculation and units. Because the real cohort data were subject to data protection regulations and could not be shared with the agent, summary statistics that were not yet available were produced by R code provided by the agent (R version~4.4.0), which was executed by the authors on the real data outside the agent's working directory; only the resulting summary statistics were returned to the working directory and referenced in the subsequent prompt. The final document was reviewed by the authors after completion to resolve remaining ambiguities.

\paragraph{Prompt 1: Familiarisation with the working folder.}

\begin{tcolorbox}[colback=gray!5, colframe=gray!50, boxrule=0.5pt, arc=2pt]
Familiarize yourself with the content of this folder.
\end{tcolorbox}

\paragraph{Prompt 2: Completion of the specification document.}

\begin{tcolorbox}[colback=gray!5, colframe=gray!50, boxrule=0.5pt, arc=2pt]
Support me to complete \code{specification.md}, question by question, such that
it can be used to customize \code{syntheticcohort.py}. These files, along with my
summary statistics from my cohort at hand, will then be used to generate my longitudinal cohort data.
\end{tcolorbox}

\paragraph{Prompt 3: Fixed prompt for synthetic data generation (once per run).}

\begin{tcolorbox}[colback=gray!5, colframe=gray!50, boxrule=0.5pt, arc=2pt]
Familiarize yourself with the content of the folder.\\
Customize \code{syntheticcohort.py} to generate a synthetic cohort of patients according to \code{specification.md}.\\
Document the calibration results in \code{calibration\_report.md}.\\
Spawn a subagent to document design choices and changes in the data generator in \code{design.md}.
\end{tcolorbox}

\paragraph{Prompt 4: Cross-run comparison (after completion of all 20 runs).}

\begin{tcolorbox}[colback=gray!5, colframe=gray!50, boxrule=0.5pt, arc=2pt]

In the folder \code{dataset} you find several datasets.
\begin{itemize}[nosep, leftmargin=1.5em]
  \item Familiarize yourself with the datasets and document in \code{summary.md}
  \item Describe each dataset separately (same analysis for each dataset) and prepare a \code{data\_description.md} file. Use numbers and visualizations and present the results next to each other so that it can be compared between datasets. Provide the code as a python file.
  \item Compare the datasets with each other. How similar are they, what are differences. Make a conclusion about:
  \begin{itemize}[nosep, leftmargin=1.5em]
    \item Do the datasets represent a similar setting?
    \item What are the main differences?
    \item What other points are striking?
  \end{itemize}
\end{itemize}

\end{tcolorbox}

\section{Run-by-run calibration results for all 20 datasets}
\label{s2:sec:runs}

All 20 datasets comprised 2{,}243 patients each, matching the source cohort, and represented the same clinical setting: a retrospectively selected COPD cohort with repeated hospital stays, four hidden disease states, and five fixed etiological subgroups. Table \ref{s2:tab:runmetrics} reports the primary calibration metrics for each run against the real-cohort targets, and Table \ref{s2:tab:baseline} the corresponding baseline and utilization characteristics.
Across all datasets, the number of patients was constant, while the number of hospital stays ranged from 9,141 to 12,112, corresponding to a mean of 4.08–5.40 stays per patient. Mean age at entry ranged from 69.00 to 69.80 years, and the proportion of male patients ranged from 57.56\% to 60.72\%. Mean hospital length of stay ranged from 9.07 to 9.88 days. ICU use occurred in 56.13\%–63.97\% of stays, and in-hospital mortality ranged from 2.93\% to 5.04\% per stay. The mean numbers of diagnoses and procedures per stay ranged from 11.53 to 16.99 and from 5.05 to 17.82, respectively.\\
All runs passed all nine pre-specified primary acceptance criteria (Section \ref{s2:sec:calibration}). All 20 datasets used the prespecified variable names and differed only in two details left unspecified in \code{specification.md}: the placement of the patient and case identifier columns, the use of a patient ID prefix in case numbers, and the timestamp format (with or without timezone offset, a space instead of ``T'' as date--time separator in run 11, and omitted seconds in run 17), as well as the numeric precision of the values.
\begin{table}[htbp]
\caption{Calibration metrics for the final synthetic cohorts of all 20 runs versus the real-cohort targets. Readmission proportions (R30/R90/R365) are computed per eligible live discharge (discharge age $\ge$40 years, repeated discharges per patient included), counting the next recorded admission, including fatal admissions, within the horizon; the horizon end date must lie strictly before 1 March 2024. They are not conditioned on survival at the horizon. ICU is the proportion of stays with ICU use; Death is the proportion of patients with any recorded in-hospital death; hospital length of stay (LOS) is shown in hours and ICU duration in minutes (including zero-ICU stays). All runs comprise 2{,}243 patients.}
\label{s2:tab:runmetrics}
\centering
\scriptsize
\setlength{\tabcolsep}{4pt}
\begin{tabular}{l r@{}l r@{}l r@{}l r@{}l r@{}l r@{}l r@{}l r@{}l r@{}l r@{}l}
\toprule
Dataset  & \multicolumn{2}{c}{Stays} & \multicolumn{2}{c}{R30 \%} & \multicolumn{2}{c}{R90 \%} & \multicolumn{2}{c}{R365 \%} & \multicolumn{2}{c}{ICU \%} & \multicolumn{2}{c}{Death \%} & \multicolumn{2}{c}{LOS mean (h)} & \multicolumn{2}{c}{LOS med.\ (h)} & \multicolumn{2}{c}{ICU mean (min)} & \multicolumn{2}{c}{ICU med.\ (min)} \\
\midrule
Target  & 8{,} & 885 & 28. & 46 & 46. & 10 & 68. & 49 & 59. & 05 & 18. & 10 & 218. & 47 & 159. & 98 & 3{,} & 957.73 & 1{,} & 312.33 \\
\midrule
Run 1  & 10{,} & 766 & 30. & 84 & 41. & 92 & 64. & 99 & 56. & 13 & 19. & 13 & 221. & 30 & 162. & 13 & 3{,} & 778.20 & 1{,} & 113.11 \\
Run 2  & 10{,} & 168 & 30. & 76 & 48. & 18 & 65. & 93 & 59. & 99 & 21. & 04 & 235. & 20 & 164. & 68 & 3{,} & 416.58 & 1{,} & 312.90 \\
Run 3  & 10{,} & 759 & 27. & 90 & 39. & 50 & 63. & 69 & 61. & 11 & 15. & 92 & 228. & 50 & 158. & 63 & 3{,} & 820.44 & 1{,} & 303.43 \\
Run 4  & 10{,} & 198 & 32. & 76 & 45. & 85 & 65. & 00 & 61. & 16 & 22. & 56 & 217. & 76 & 157. & 22 & 3{,} & 575.94 & 1{,} & 267.00 \\
Run 5  & 11{,} & 139 & 30. & 07 & 42. & 52 & 65. & 23 & 59. & 90 & 20. & 06 & 227. & 48 & 158. & 68 & 3{,} & 754.70 & 1{,} & 505.00 \\
Run 6  & 10{,} & 661 & 29. & 54 & 40. & 22 & 63. & 92 & 57. & 45 & 17. & 88 & 226. & 15 & 160. & 33 & 3{,} & 553.31 & 1{,} & 073.00 \\
Run 7  & 11{,} & 089 & 28. & 91 & 43. & 61 & 66. & 22 & 58. & 97 & 18. & 68 & 232. & 08 & 167. & 12 & 3{,} & 534.79 & 1{,} & 111.00 \\
Run 8  & 9{,} & 786 & 29. & 34 & 50. & 14 & 65. & 86 & 58. & 90 & 17. & 34 & 222. & 43 & 159. & 66 & 3{,} & 508.88 & 1{,} & 131.50 \\
Run 9  & 11{,} & 183 & 29. & 97 & 44. & 75 & 65. & 82 & 59. & 74 & 17. & 83 & 218. & 49 & 161. & 33 & 3{,} & 849.60 & 1{,} & 511.17 \\
Run 10  & 9{,} & 885 & 33. & 04 & 44. & 39 & 62. & 17 & 59. & 73 & 16. & 85 & 237. & 10 & 167. & 60 & 3{,} & 709.72 & 1{,} & 278.00 \\
Run 11  & 10{,} & 310 & 28. & 90 & 47. & 21 & 64. & 27 & 62. & 24 & 17. & 83 & 225. & 28 & 160. & 97 & 3{,} & 596.37 & 1{,} & 300.00 \\
Run 12  & 10{,} & 334 & 30. & 64 & 41. & 61 & 62. & 48 & 60. & 71 & 16. & 27 & 218. & 58 & 160. & 73 & 3{,} & 509.07 & 1{,} & 558.00 \\
Run 13  & 9{,} & 828 & 30. & 54 & 48. & 80 & 64. & 35 & 58. & 85 & 18. & 01 & 227. & 92 & 161. & 94 & 3{,} & 838.52 & 1{,} & 429.50 \\
Run 14  & 11{,} & 036 & 34. & 70 & 45. & 46 & 65. & 36 & 59. & 86 & 15. & 83 & 221. & 57 & 153. & 23 & 3{,} & 751.57 & 1{,} & 260.38 \\
Run 15  & 11{,} & 393 & 27. & 25 & 39. & 67 & 66. & 05 & 58. & 02 & 14. & 89 & 226. & 56 & 160. & 55 & 3{,} & 793.15 & 1{,} & 361.00 \\
Run 16  & 9{,} & 141 & 30. & 42 & 41. & 90 & 61. & 82 & 60. & 85 & 20. & 55 & 218. & 62 & 153. & 20 & 3{,} & 774.85 & 1{,} & 491.00 \\
Run 17  & 9{,} & 794 & 30. & 68 & 44. & 37 & 63. & 24 & 60. & 47 & 18. & 86 & 220. & 10 & 158. & 96 & 3{,} & 585.81 & 1{,} & 296.00 \\
Run 18  & 12{,} & 112 & 30. & 19 & 42. & 26 & 68. & 41 & 63. & 97 & 19. & 97 & 220. & 36 & 156. & 68 & 3{,} & 565.70 & 1{,} & 197.24 \\
Run 19  & 10{,} & 045 & 27. & 52 & 45. & 44 & 63. & 07 & 59. & 12 & 18. & 15 & 221. & 43 & 156. & 23 & 3{,} & 315.48 & 1{,} & 317.41 \\
Run 20  & 10{,} & 295 & 28. & 74 & 41. & 83 & 63. & 92 & 60. & 28 & 21. & 89 & 228. & 45 & 164. & 33 & 3{,} & 879.06 & 1{,} & 449.00 \\
\bottomrule
\end{tabular}
\end{table}

\begin{table}[htbp]

\caption{Baseline and utilization characteristics of the final synthetic cohorts across the 20 runs, recomputed from the final stay-level datasets. Age is the mean age at first admission (patient-level); Male is the proportion of male patients; Stays/patient is the mean number of observed hospital stays per patient; Death/stay is the proportion of stays ending in in-hospital death; Dx/stay and OPS/stay are the mean numbers of diagnosis codes and procedure codes per stay (each code counted once per stay). Target values are shown where supplied in the calibration targets; the codebook additionally provides diagnosis- and procedure-specific count assumptions (Section \ref{s2:sec:specification}, step 7).}
\label{s2:tab:baseline}
\centering
\scriptsize
\setlength{\tabcolsep}{4pt}
\begin{tabular}{l r@{}l r@{}l r@{}l r@{}l r@{}l r@{}l}
\toprule
Dataset  & \multicolumn{2}{c}{Age (mean)} & \multicolumn{2}{c}{Male \%} & \multicolumn{2}{c}{Stays/patient} & \multicolumn{2}{c}{Death/stay \%} & \multicolumn{2}{c}{Dx/stay} & \multicolumn{2}{c}{OPS/stay} \\
\midrule
Target  & 69. & 23 & 59. & 30 & 3. & 96 & \multicolumn{2}{c}{--} & \multicolumn{2}{c}{--} & \multicolumn{2}{c}{--} \\
\midrule
Run 1  & 69. & 24 & 60. & 54 & 4. & 80 & 3. & 98 & 13. & 17 & 5. & 09 \\
Run 2  & 69. & 10 & 60. & 72 & 4. & 53 & 4. & 64 & 11. & 86 & 5. & 09 \\
Run 3  & 69. & 20 & 57. & 74 & 4. & 80 & 3. & 32 & 14. & 14 & 6. & 63 \\
Run 4  & 69. & 22 & 59. & 52 & 4. & 55 & 4. & 96 & 13. & 12 & 15. & 03 \\
Run 5  & 69. & 02 & 59. & 43 & 4. & 97 & 4. & 04 & 11. & 54 & 7. & 37 \\
Run 6  & 69. & 09 & 58. & 23 & 4. & 75 & 3. & 76 & 11. & 60 & 7. & 23 \\
Run 7  & 69. & 41 & 59. & 12 & 4. & 94 & 3. & 78 & 14. & 90 & 8. & 65 \\
Run 8  & 69. & 09 & 59. & 21 & 4. & 36 & 3. & 98 & 15. & 34 & 6. & 62 \\
Run 9  & 69. & 10 & 59. & 96 & 4. & 99 & 3. & 58 & 14. & 27 & 6. & 65 \\
Run 10  & 69. & 76 & 58. & 72 & 4. & 41 & 3. & 82 & 11. & 69 & 7. & 27 \\
Run 11  & 69. & 49 & 58. & 81 & 4. & 60 & 3. & 88 & 12. & 25 & 5. & 06 \\
Run 12  & 69. & 80 & 58. & 63 & 4. & 61 & 3. & 53 & 14. & 91 & 6. & 62 \\
Run 13  & 69. & 35 & 59. & 61 & 4. & 38 & 4. & 11 & 11. & 53 & 5. & 05 \\
Run 14  & 69. & 16 & 59. & 70 & 4. & 92 & 3. & 22 & 16. & 99 & 6. & 65 \\
Run 15  & 69. & 18 & 57. & 56 & 5. & 08 & 2. & 93 & 13. & 85 & 7. & 45 \\
Run 16  & 69. & 19 & 59. & 96 & 4. & 08 & 5. & 04 & 14. & 03 & 6. & 67 \\
Run 17  & 69. & 68 & 59. & 70 & 4. & 37 & 4. & 32 & 11. & 89 & 17. & 82 \\
Run 18  & 69. & 35 & 59. & 88 & 5. & 40 & 3. & 70 & 13. & 93 & 5. & 38 \\
Run 19  & 69. & 00 & 60. & 54 & 4. & 48 & 4. & 05 & 14. & 12 & 6. & 62 \\
Run 20  & 69. & 21 & 60. & 63 & 4. & 59 & 4. & 77 & 15. & 61 & 6. & 69 \\
\bottomrule
\end{tabular}

\end{table}

\section{Calibration outcome and residual discrepancies}
\label{s2:sec:calibration}

\begin{figure}[htbp]
\centering
\includegraphics[width=\textwidth]{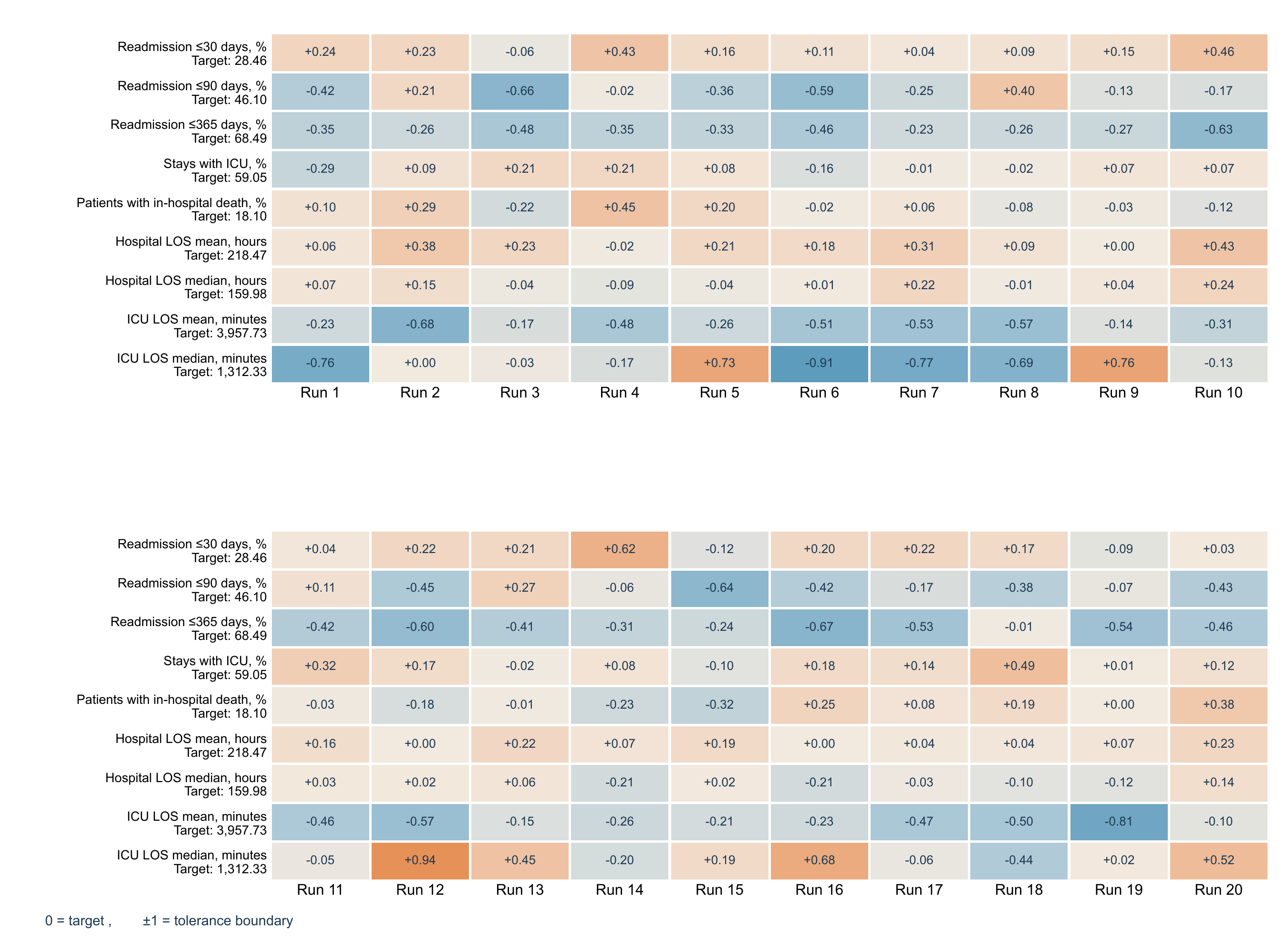}
\caption{Final synthetic cohorts versus calibration targets across the 20 runs. Colors show the signed error divided by the reference tolerance ($\pm$10 percentage points for proportions; $\pm$20\% of the target for means and medians), based on statistics recalculated from the final stay-level CSVs without re-running simulations.}
\label{s2:fig:calibration}
\end{figure}

In all 20 runs, every primary calibration statistic remained within the pre-specified reference tolerances (proportions: absolute deviation $\le$ 10 percentage points; duration means and medians: relative deviation $\le$ 20\% of the target), so that calibration formally passed in each run. The annual first-admission counts (630/433/303/232/241/214/161/29 for 2017--2024) were reproduced exactly in every run, because entry dates were sampled uniformly within each calendar year and held fixed during cohort selection. Figure \ref{s2:fig:calibration} displays the signed error of each final cohort relative to its reference tolerance for the nine primary metrics.

Despite passing the high-priority gates, residual discrepancies remained and were documented rather than resolved by model extensions (complexity check, step 9). In particular: (i) all runs overproduced hospital stays relative to the target of 8{,}885 (9{,}141--12{,}112); (ii) admission-to-next-admission intervals were longer and the upper tail of the visits-per-patient distribution shorter than observed (exemplary run 1: median interval 101 vs.\ 70 days; maximum visits per patient 22.8 vs.\ 49); (iii) ICU durations were shorter than observed on average (the ICU-duration mean was below target in all 20 runs, although within tolerance); and (iv) detailed diagnosis/procedure counts and co-occurrence patterns showed residual deviations (exemplary run 1: mean secondary count difference $-0.672$ codes/stay and mean OPS count difference $-1.537$ codes/stay against the codebook targets). These datasets therefore represent alternative aggregate-compatible generating scenarios rather than uniquely identified or clinically validated disease mechanisms.

\section{Similarity analysis across runs}
\label{s2:sec:similarity}

The similarity between the 20 datasets was quantified with a standardized similarity score based on 19 comparable numeric features: the ten calibration metrics of Table \ref{s2:tab:runmetrics} (number of stays, readmission proportions at 30/90/365 days, ICU-use proportion, patient-level in-hospital death proportion, hospital LOS mean and median, ICU duration mean and median), the four initial hidden-state probabilities, and the five etiological subgroup mixture proportions (Table \ref{s2:tab:paramvar}). Each feature was min--max normalized across the 20 runs, and the pairwise similarity of two runs was defined as $100\,(1-\bar{d})$, where $\bar{d}$ is the mean absolute difference of the two runs' normalized features (scale 0--100, higher values indicating more similar datasets). Scores ranged from 50.6 to 88.8 with a mean of 72.4 across all 190 run pairs. The most similar pair was run 11 and run 19 (88.8), followed by runs 3 and 15 (85.6); the least similar pairs involved runs 15 and 17 (50.6) and runs 5 and 17 (50.9), the latter two differing most in the number of stays, procedure counts, and calibrated transition rates. As in the MS use case (Supplement 1, Section S1.4), the scores indicate moderate to high similarity: all datasets represent the same clinical setting and meet the same calibration targets, while differing in run-to-run variation of the calibrated generating parameters.

\section{Calibrated parameters across runs}
\label{s2:sec:parameters}

The agent calibrated a shared baseline transition structure with subgroup-specific modifiers, state-specific hospital-event probabilities, and state-specific log-normal duration distributions in each run. Table \ref{s2:tab:paramvar} summarizes the final configurations across the 20 runs. State vectors follow the order stable COPD/low CV, stable COPD/elevated CV, exacerbated COPD/low CV, exacerbated COPD/elevated CV; subgroup vectors follow genetic susceptibility, early-life lung development, respiratory infections, tobacco smoke, and other environmental exposures.

\begin{table}[htbp]
\caption{Variability of the final calibrated parameters across the 20 runs: mean, sample standard deviation (SD), minimum, median, and maximum. Durations are in minutes. Subgroup-modifier parameters are excluded because the runs used different modifier-link conventions (Table \ref{s2:tab:links}) under which the raw values are not comparable. All parameters listed here have a value in all 20 runs; parameter names were harmonized across runs. Some runs used the same duration median for several states: hospital length of stay in run 18 (all four states) and partly in run 10, and ICU duration in runs 1, 3, 10, 12, 14, 17, 18, and 20 (all four states).}
\label{s2:tab:paramvar}
\centering
\scriptsize
\setlength{\tabcolsep}{4pt}
\begin{tabular}{l r@{}l r@{}l r@{}l r@{}l r@{}l}
\toprule
Parameter  & \multicolumn{2}{c}{Mean} & \multicolumn{2}{c}{SD} & \multicolumn{2}{c}{Min} & \multicolumn{2}{c}{Median} & \multicolumn{2}{c}{Max} \\
\midrule
\multicolumn{6}{l}{\emph{Subgroup mixture (before cohort selection)}}\\
\code{mixture[1]} (genetic)  & 0. & 185 & 0. & 027 & 0. & 10 & 0. & 20 & 0. & 20 \\
\code{mixture[2]} (early-life)  & 0. & 198 & 0. & 029 & 0. & 15 & 0. & 20 & 0. & 30 \\
\code{mixture[3]} (infections)  & 0. & 215 & 0. & 027 & 0. & 20 & 0. & 20 & 0. & 30 \\
\code{mixture[4]} (tobacco)  & 0. & 211 & 0. & 038 & 0. & 10 & 0. & 20 & 0. & 30 \\
\code{mixture[5]} (environmental)  & 0. & 192 & 0. & 032 & 0. & 15 & 0. & 20 & 0. & 30 \\
\midrule
\multicolumn{6}{l}{\emph{Initial hidden-state distribution (at first admission)}}\\
\code{initial[1]}  & 0. & 190 & 0. & 075 & 0. & 08 & 0. & 165 & 0. & 36 \\
\code{initial[2]}  & 0. & 181 & 0. & 032 & 0. & 12 & 0. & 19 & 0. & 24 \\
\code{initial[3]}  & 0. & 319 & 0. & 034 & 0. & 25 & 0. & 30 & 0. & 40 \\
\code{initial[4]}  & 0. & 312 & 0. & 078 & 0. & 15 & 0. & 335 & 0. & 40 \\
\midrule
\multicolumn{6}{l}{\emph{Daily transition probabilities}}\\
\code{onset} (stable $\to$ exacerbated COPD)  & 0. & 00139 & 0. & 00051 & 0. & 0005 & 0. & 00145 & 0. & 0030 \\
\code{recovery} (exacerbated $\to$ stable)  & 0. & 0201 & 0. & 0068 & 0. & 0080 & 0. & 0210 & 0. & 0350 \\
\code{cv\_onset} (low $\to$ elevated CV)  & 0. & 00079 & 0. & 00027 & 0. & 0003 & 0. & 0010 & 0. & 0010 \\
\code{cv\_recovery} (elevated $\to$ low CV)  & 0. & 00139 & 0. & 00054 & 0. & 0005 & 0. & 0015 & 0. & 0020 \\
\midrule
\multicolumn{6}{l}{\emph{Daily admission probability (baseline, before subgroup modification)}}\\
\code{admission[1]}  & 0. & 000354 & 0. & 000134 & 0. & 00018 & 0. & 00030 & 0. & 00060 \\
\code{admission[2]}  & 0. & 00115 & 0. & 00039 & 0. & 0005 & 0. & 0012 & 0. & 0020 \\
\code{admission[3]}  & 0. & 0210 & 0. & 0047 & 0. & 014 & 0. & 022 & 0. & 028 \\
\code{admission[4]}  & 0. & 0379 & 0. & 0093 & 0. & 022 & 0. & 041 & 0. & 052 \\
\midrule
\multicolumn{6}{l}{\emph{ICU occurrence per admission (baseline)}}\\
\code{icu[1]}  & 0. & 418 & 0. & 056 & 0. & 32 & 0. & 43 & 0. & 52 \\
\code{icu[2]}  & 0. & 505 & 0. & 040 & 0. & 43 & 0. & 51 & 0. & 57 \\
\code{icu[3]}  & 0. & 600 & 0. & 017 & 0. & 57 & 0. & 60 & 0. & 62 \\
\code{icu[4]}  & 0. & 677 & 0. & 023 & 0. & 64 & 0. & 67 & 0. & 73 \\
\midrule
\multicolumn{6}{l}{\emph{Daily in-hospital mortality probability (baseline)}}\\
\code{mortality[1]}  & 0. & 00177 & 0. & 00056 & 0. & 0010 & 0. & 00155 & 0. & 0030 \\
\code{mortality[2]}  & 0. & 00309 & 0. & 00062 & 0. & 0020 & 0. & 0030 & 0. & 0050 \\
\code{mortality[3]}  & 0. & 00461 & 0. & 00063 & 0. & 0039 & 0. & 0045 & 0. & 0060 \\
\code{mortality[4]}  & 0. & 00684 & 0. & 00101 & 0. & 00576 & 0. & 00668 & 0. & 0090 \\
\midrule
\multicolumn{6}{l}{\emph{Log-normal duration parameters (minutes)}}\\
\code{los\_median[1]}  & 8{,} & 380 & 679 &  & 6{,} & 500 & 8{,} & 500 & 9{,} & 800 \\
\code{los\_median[2]}  & 9{,} & 278 & 389 &  & 8{,} & 500 & 9{,} & 450 & 10{,} & 000 \\
\code{los\_median[3]}  & 9{,} & 950 & 254 &  & 9{,} & 400 & 10{,} & 000 & 10{,} & 500 \\
\code{los\_median[4]}  & 10{,} & 877 & 480 &  & 9{,} & 800 & 11{,} & 000 & 11{,} & 500 \\
\code{los\_sigma}  & 0. & 833 & 0. & 020 & 0. & 80 & 0. & 83 & 0. & 86 \\
\code{icu\_median[1]}  & 5{,} & 284 & 889 &  & 4{,} & 000 & 5{,} & 569 & 7{,} & 000 \\
\code{icu\_median[2]}  & 5{,} & 572 & 729 &  & 4{,} & 600 & 5{,} & 700 & 7{,} & 000 \\
\code{icu\_median[3]}  & 5{,} & 894 & 659 &  & 4{,} & 800 & 5{,} & 950 & 7{,} & 000 \\
\code{icu\_median[4]}  & 6{,} & 222 & 743 &  & 4{,} & 800 & 6{,} & 025 & 7{,} & 700 \\
\code{icu\_sigma}  & 1. & 48 & 0. & 11 & 1. & 30 & 1. & 50 & 1. & 70 \\
\bottomrule
\end{tabular}
\end{table}

The state-specific parameters consistently assigned higher admission, ICU, and in-hospital mortality probabilities to the more severe COPD--cardiovascular states. Before subgroup modification, daily admission probabilities ranged from 0.018--0.060\% for stable COPD with low cardiovascular severity to 2.2--5.2\% for exacerbated COPD with elevated cardiovascular severity; corresponding ICU probabilities per admission were 32--52\% versus 64--73\%, and daily in-hospital mortality probabilities were 0.10--0.30\% versus 0.576--0.90\%. Across runs, the baseline probabilities of assigning simulated patients to the five etiological subgroups ranged from 10--20\% (genetic susceptibility), 15--30\% (early-life lung development), 20--30\% (respiratory infections), 10--30\% (tobacco smoke), and 15--30\% (other environmental exposures), and initial hidden-state probabilities ranged from 8--36\%, 12--24\%, 25--40\%, and 15--40\% for the four states, respectively. The daily loss/transfer probability was zero in all runs, in line with the agreed baseline scenario.

\begin{figure}[htbp]
\centering
\includegraphics[width=\textwidth]{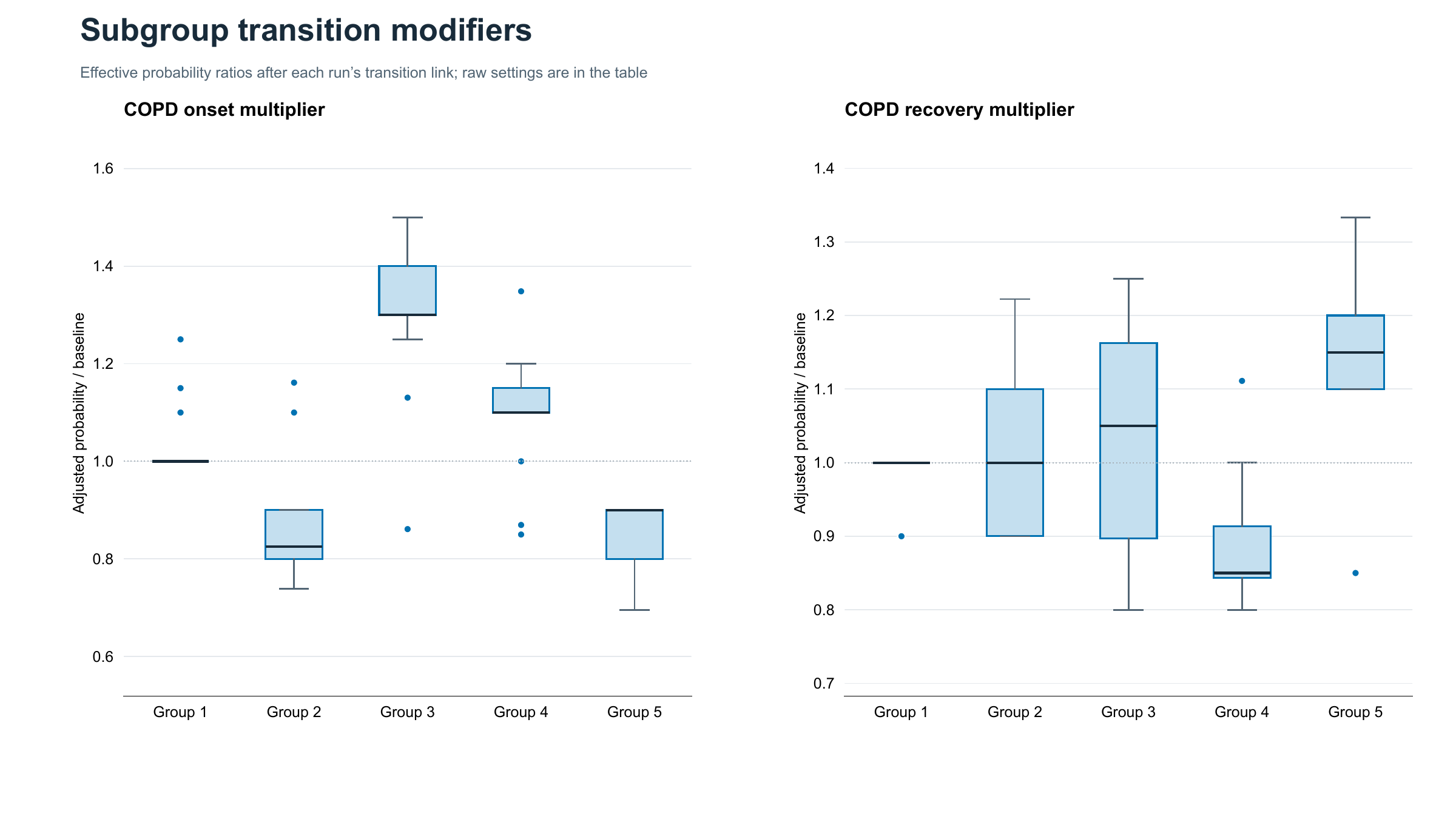}
\caption{Subgroup modifiers of the COPD onset and recovery transitions across the 20 runs, converted to the ratio of subgroup-adjusted to baseline transition probability, so that a ratio of one is neutral in every run regardless of the link convention. Boxes show the 25th--75th percentiles across runs, horizontal lines the medians, whiskers 1.5$\,\times\,$IQR, and points values beyond the whiskers.}
\label{s2:fig:modifiers}
\end{figure}

The interpretation of subgroup-modifier values requires care because the runs used different link conventions for translating a state-specific baseline probability $p$ and a subgroup modifier $m$ into the resulting event probability $q$ (Table \ref{s2:tab:links}); the neutral modifier therefore differs between runs. For the COPD onset and recovery transition modifiers, the same links do not apply uniformly: runs 12 and 18 applied additive log-odds, run 14 applied hazard multipliers, and the remaining runs multiplied the baseline probability directly; Figure \ref{s2:fig:modifiers} therefore converts all conventions to adjusted-to-baseline probability ratios, so that a ratio of one is neutral in every run. Runs 7, 8, and 17 inherited unspecified defaults of the code template for some parameters, and run 18 used a single shared scalar duration median repeated across the four states.

\begin{table}[htbp]
\caption{Link conventions used for subgroup modifiers across the 20 runs. $p$: state-specific baseline probability; $m$: subgroup modifier; $q$: resulting event probability.}
\label{s2:tab:links}
\centering
\small
\begin{tabular}{lllc}
\toprule
Runs & Convention & Formula & Neutral $m$ \\
\midrule
1--3, 8, 12, 16, 18 & Additive log-odds & $q = p \cdot \exp(m) \,/\, (1 - p + p \cdot \exp(m))$ & 0 \\
4--6, 9--11, 15, 19, 20 & Odds multiplier & $q = p \cdot m \,/\, (1 - p + p \cdot m)$ & 1 \\
7, 13, 14, 17 & Hazard multiplier & $q = 1 - (1 - p)^{m}$ & 1 \\
\bottomrule
\end{tabular}
\end{table}

\begin{figure}[htbp]
\centering
\includegraphics[width=\textwidth]{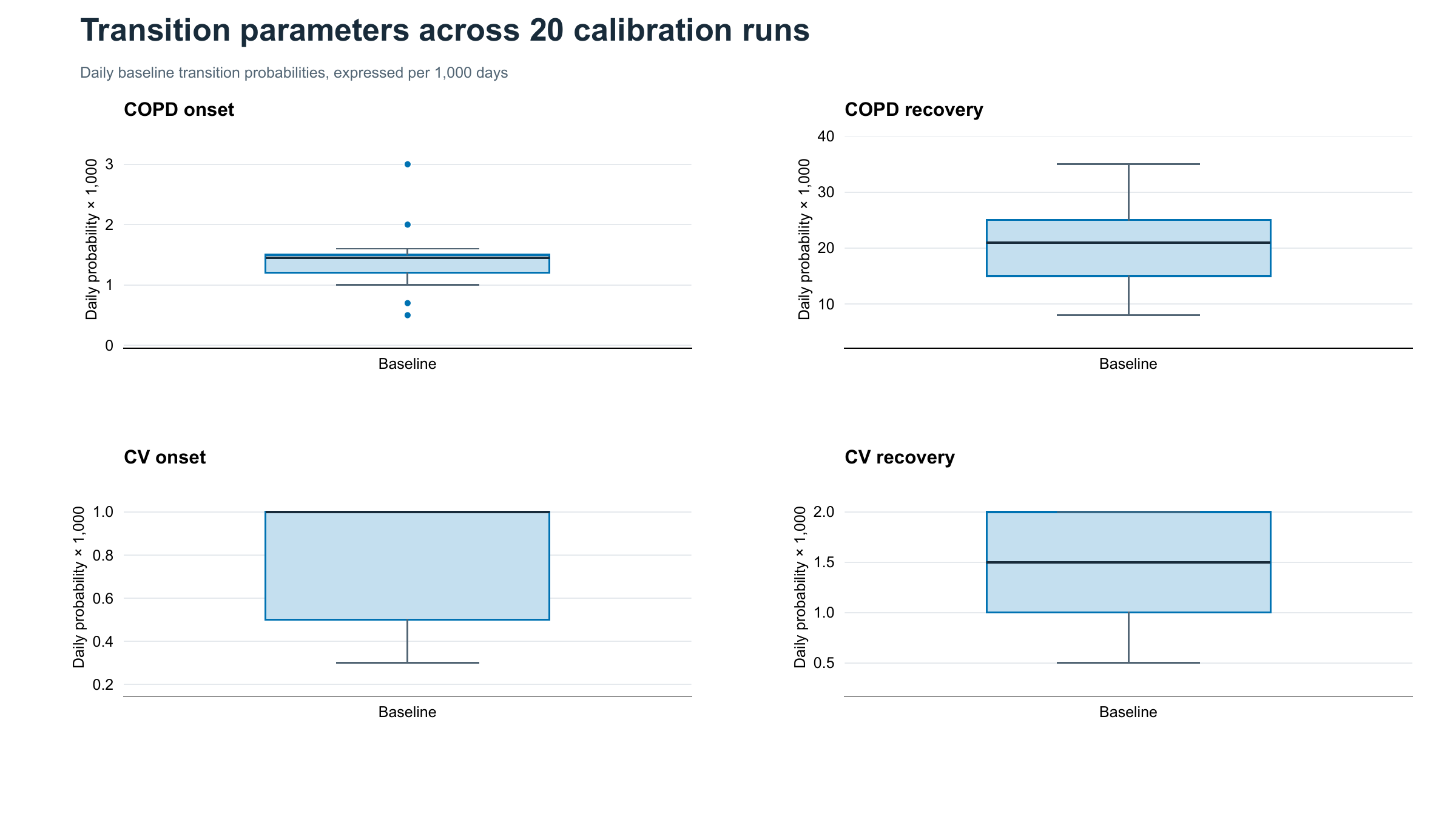}
\caption{Final calibrated baseline transition probabilities across the 20 runs: COPD onset (stable $\to$ exacerbated) and recovery (exacerbated $\to$ stable), and cardiovascular (CV) onset (low $\to$ elevated) and recovery (elevated $\to$ low), as daily probabilities. Boxes show the 25th--75th percentiles across runs, horizontal lines the medians, whiskers 1.5$\,\times\,$IQR, and points values beyond the whiskers.}
\label{s2:fig:trans}
\end{figure}

\begin{figure}[htbp]
\centering
\includegraphics[width=\textwidth]{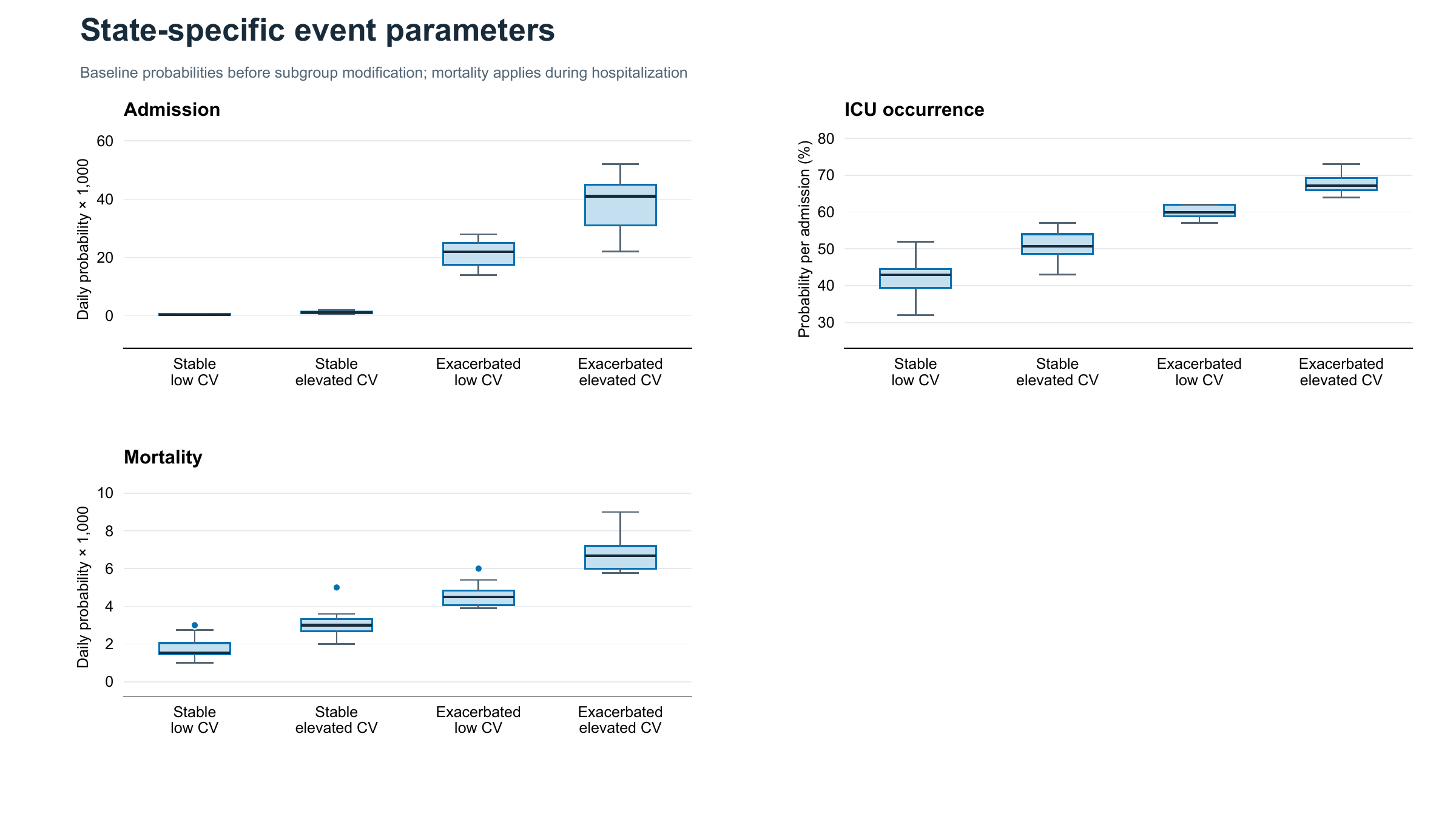}
\caption{Final calibrated state-specific event probabilities across the 20 runs (daily admission probability, ICU probability per admission, and daily in-hospital mortality), before subgroup modification. Boxes show the 25th--75th percentiles across runs, horizontal lines the medians, whiskers 1.5$\,\times\,$IQR, and points values beyond the whiskers.}
\label{s2:fig:events}
\end{figure}

\begin{figure}[htbp]
\centering
\includegraphics[width=\textwidth]{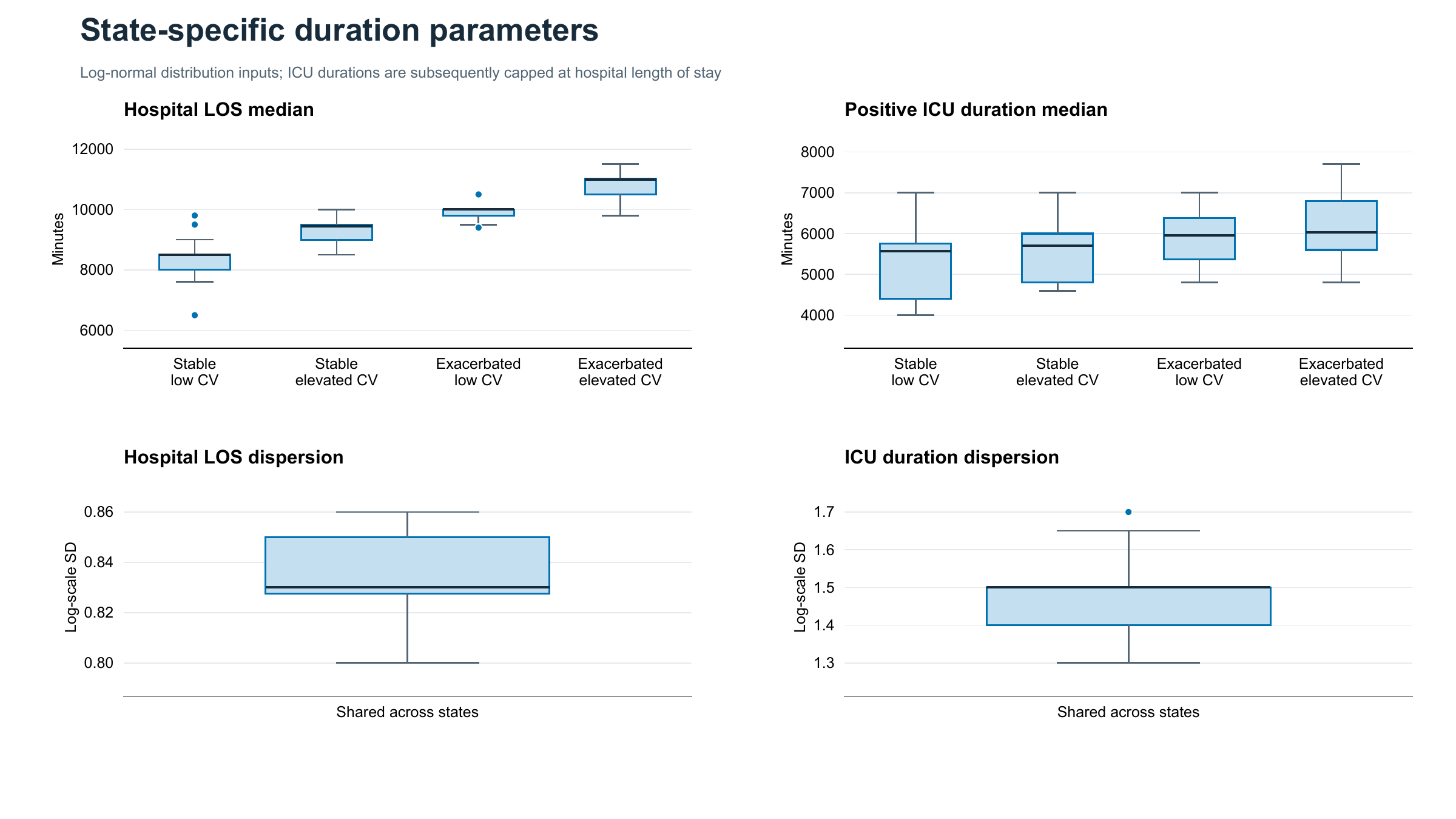}
\caption{Final calibrated duration parameters across the 20 runs: medians of the state-specific log-normal planned hospital length of stay and positive ICU duration (minutes), and the shared log-scale SDs. Boxes show the 25th--75th percentiles across runs, horizontal lines the medians, whiskers 1.5$\,\times\,$IQR, and points values beyond the whiskers.}
\label{s2:fig:durations}
\end{figure}

\begin{figure}[htbp]
\centering
\includegraphics[width=\textwidth]{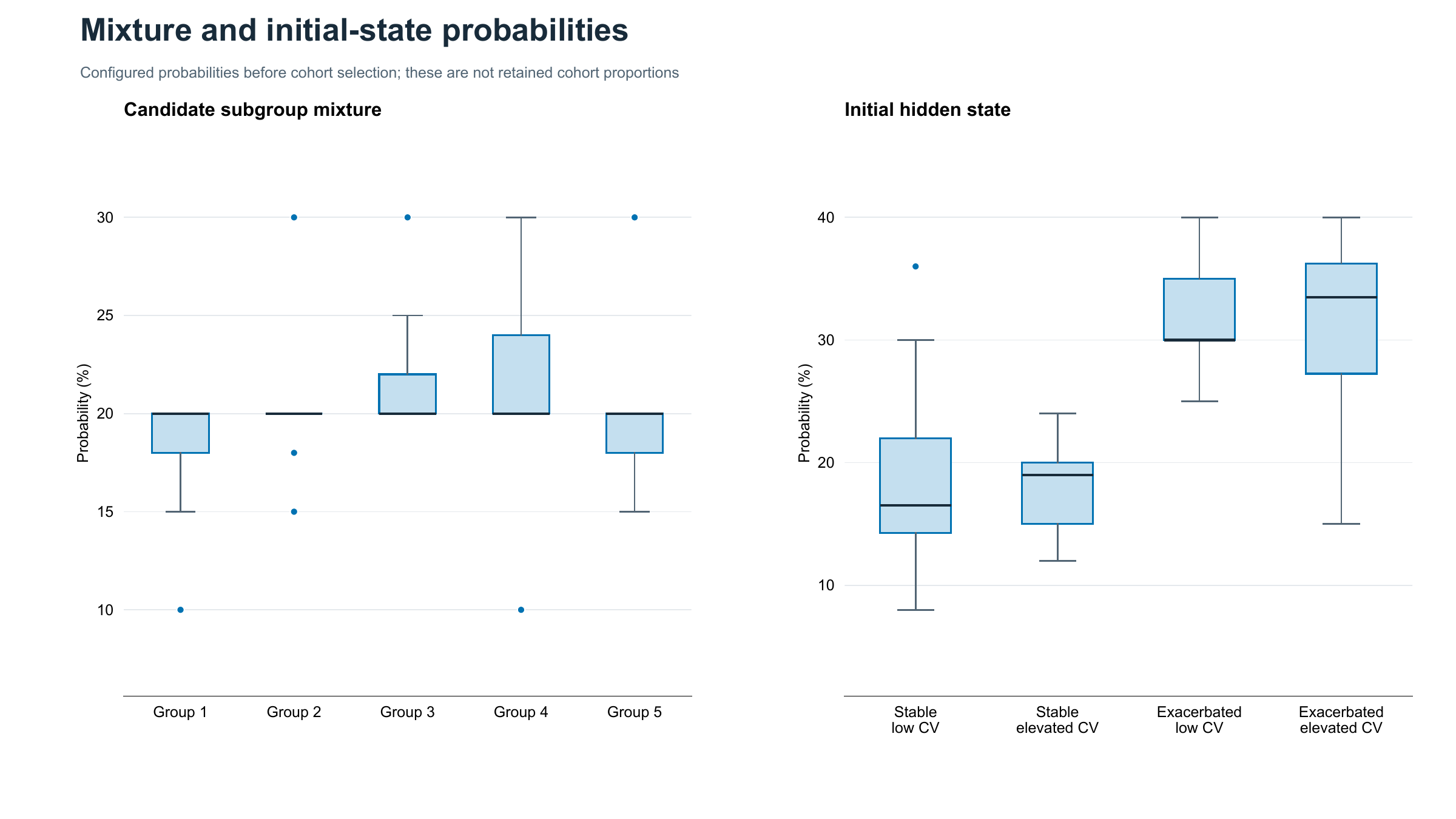}
\caption{Final calibrated subgroup mixture probabilities (before cohort selection) and initial hidden-state probabilities across the 20 runs. Boxes show the 25th--75th percentiles across runs, horizontal lines the medians, whiskers 1.5$\,\times\,$IQR, and points values beyond the whiskers.}
\label{s2:fig:mixture}
\end{figure}

\begin{figure}[htbp]
\centering
\includegraphics[width=\textwidth]{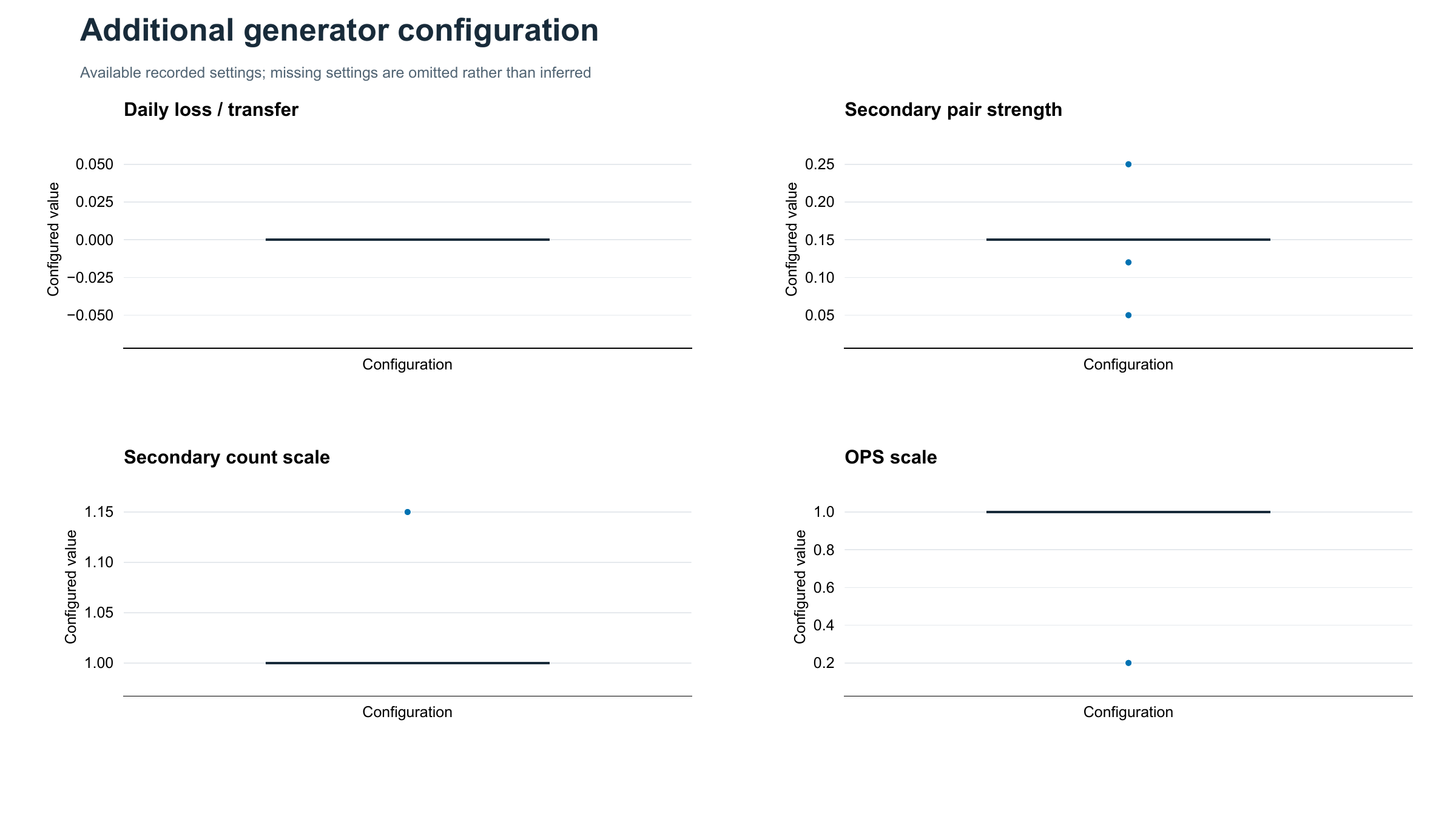}
\caption{Further calibrated settings that are not state-specific (e.g., pair strength and scaling parameters for secondary diagnoses and procedures, tolerance settings). Missing entries denote unrecorded or non-applicable values; coding configuration values may act in different algorithms across runs.}
\label{s2:fig:additional}
\end{figure}

Figures \ref{s2:fig:trans}--\ref{s2:fig:additional} display the final calibrated configurations across runs: baseline transition probabilities (Figure \ref{s2:fig:trans}), state-specific event probabilities before subgroup modification (Figure \ref{s2:fig:events}), duration parameters (Figure \ref{s2:fig:durations}), subgroup mixture and initial-state probabilities (Figure \ref{s2:fig:mixture}), transition modifiers converted to adjusted-probability ratios (Figure \ref{s2:fig:modifiers}), and further configuration settings (Figure \ref{s2:fig:additional}). Boxes summarize the distribution across the 20 runs; within a panel, boxes over different categories share the same vertical scale and carry no run identity; median lines and whiskers are descriptive, not confidence intervals.

\section{Hidden-state trajectories across runs}
\label{s2:sec:trajectories}

\begin{figure}[p]
\centering
\includegraphics[width=\textwidth]{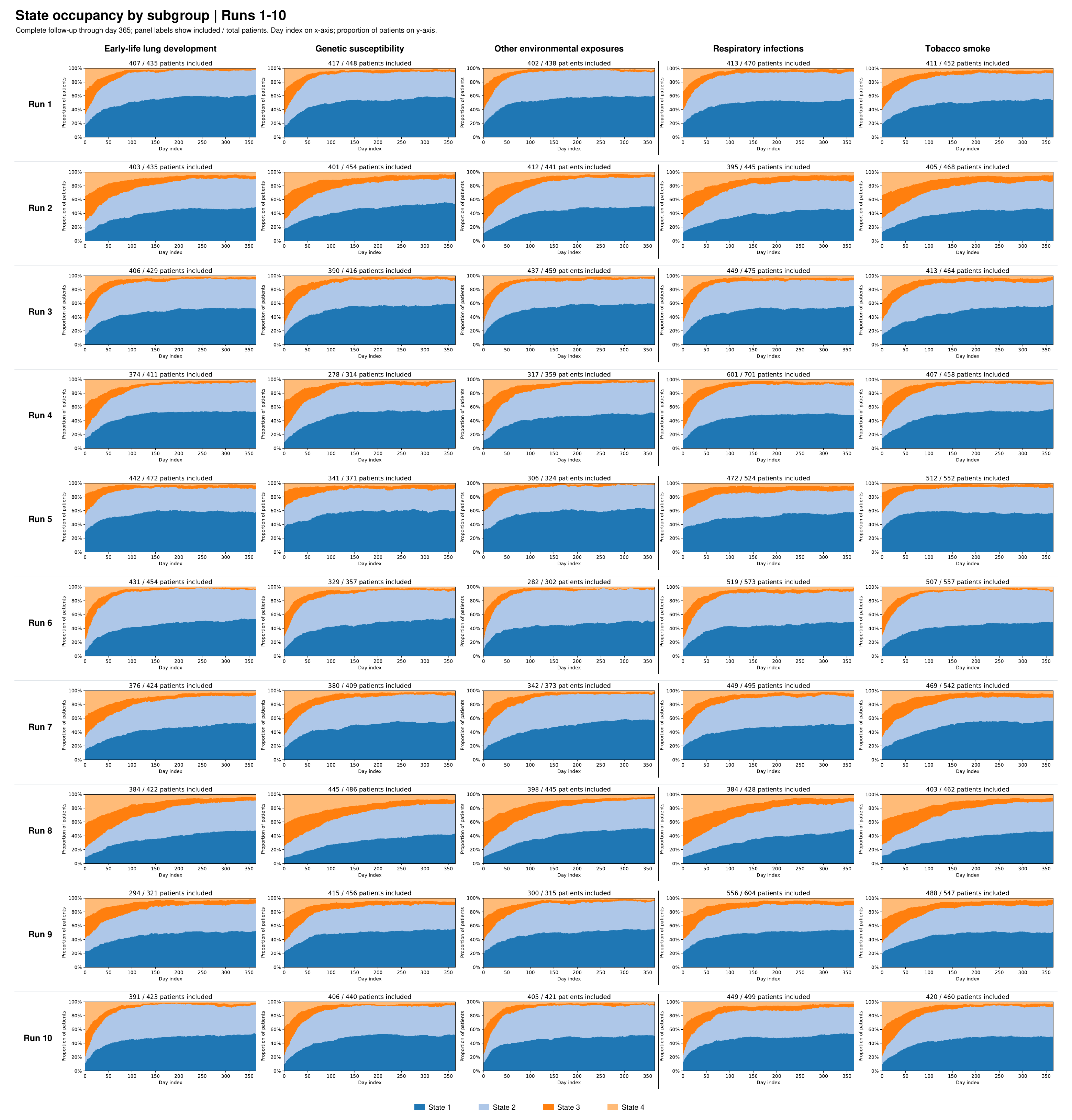}
\caption{Hidden-state occupancy over the first 365 days after admission for runs 1--10 of the agentic COPD benchmark generation. Each panel corresponds to one run; within a panel, lines show the proportion of patients in each of the four underlying states by day since admission, stratified by the five etiological subgroups.}
\label{s2:fig:occupancy_first}
\end{figure}

\begin{figure}[p]
\centering
\includegraphics[width=\textwidth]{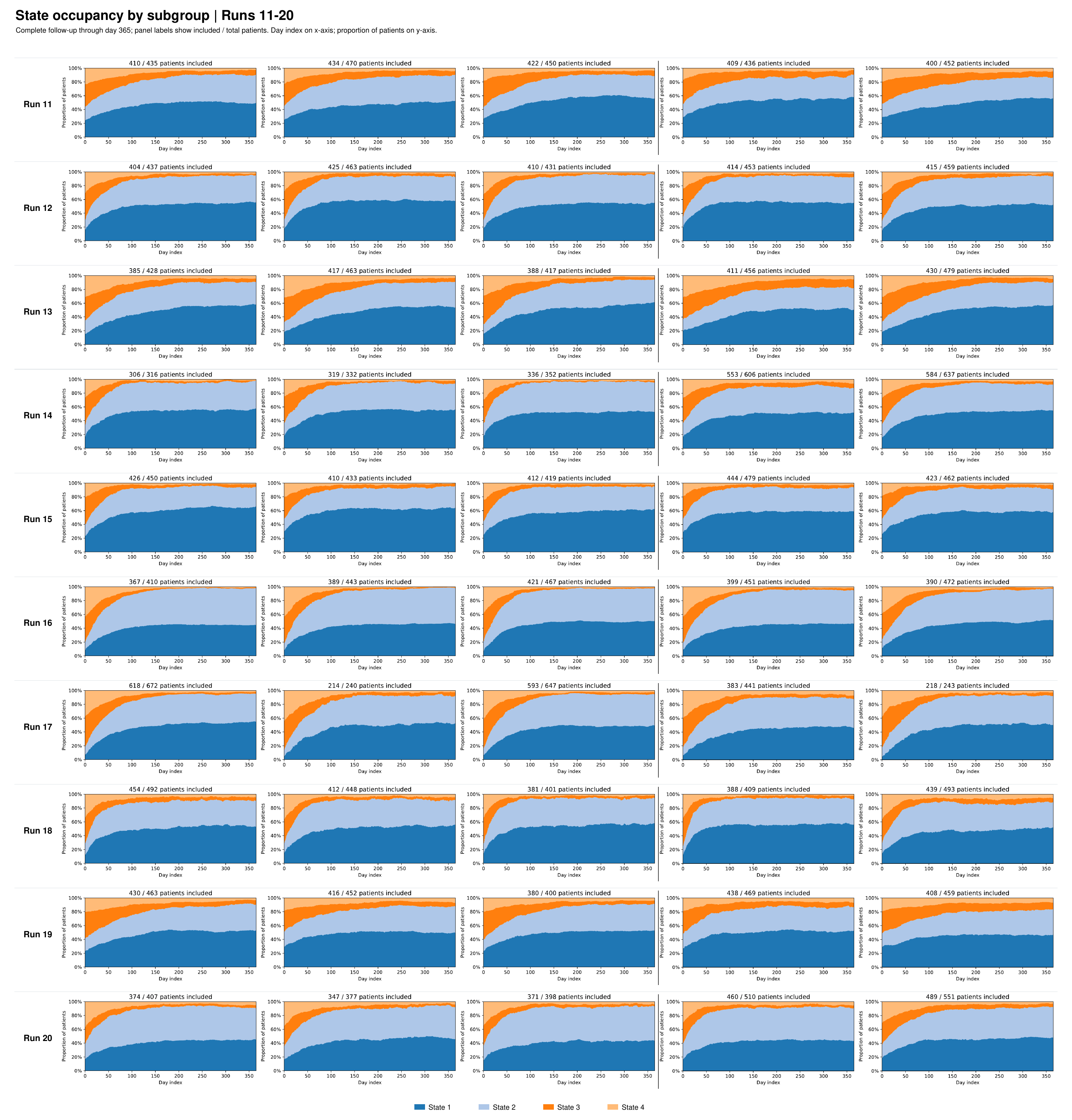}
\caption{Hidden-state occupancy over the first 365 days after admission for runs 11--20 of the agentic COPD benchmark generation. Each panel corresponds to one run; within a panel, lines show the proportion of patients in each of the four underlying states by day since admission, stratified by the five etiological subgroups.}
\label{s2:fig:occupancy_second}
\end{figure}

Because the generating model is a Markov model for the underlying disease process, trajectories can be assessed in terms of the underlying states. Figures \ref{s2:fig:occupancy_first} and \ref{s2:fig:occupancy_second} show, for all 20 runs, the proportion of patients in each of the four underlying COPD--cardiovascular states over the first year after admission, stratified by the five etiological subgroups, while the main manuscript shows three exemplary runs. Patterns are visible when the state information is known, but modeling will be challenging without state information, as would be the case in real-world data. The state-specific patterns differ visibly between runs, consistent with the run-to-run variation in calibrated transition and event parameters (Section \ref{s2:sec:parameters}); the subgroup-specific differences are apparent but subtle, reflecting the qualitative prior knowledge encoded in the specification document, since the calibration targets included only the marginal subgroup distribution.

\section{Exemplary run documentation (run 1)}
\label{s2:sec:examplerun}

Each of the 20 runs produced the adapted code template, the final stay-level dataset with ground-truth columns, the per-patient hidden-state sequence file, a calibration report with the validation results, a design report authored by a subagent, and structured calibration results including per-run denominators. This section documents run 1 as an example.

\paragraph{Calibration procedure and validation}
Run 1 calibrated a small subset of free parameters (shared COPD onset/recovery rates, common admission/death scaling, an ICU logit shift, and the positive ICU-duration median and spread) via a manual coordinate/feasibility search, with an alternative subgroup mixture compared against the equal starting mixture; the equal mixture was retained as the simpler scenario. Final validation used 10 independently seeded cohorts of 2{,}243 included patients each (seeds 10{,}000--10{,}009) that were not used for tuning. Table \ref{s2:tab:acceptance} reports the nine high-priority acceptance criteria, all of which passed.

\begin{table}[htbp]
\caption{Run 1: high-priority acceptance criteria evaluated on 10 independent validation cohorts (2{,}243 patients each). SD is the between-run SD; the 95\% Monte Carlo (MC) interval is a normal-approximation interval for the replicate mean. Proportion tolerances are absolute (10 percentage points); duration tolerances are relative (20\% of the target). Hospital LOS and ICU durations are in minutes.}
\label{s2:tab:acceptance}
\centering
\scriptsize
\setlength{\tabcolsep}{4pt}
\begin{tabular}{l r@{}l r@{}l r@{}l r@{}l r@{}l l}
\toprule
Metric  & \multicolumn{2}{c}{Target} & \multicolumn{2}{c}{Replicate mean (SD)} & \multicolumn{2}{c}{95\% MC interval} & \multicolumn{2}{c}{Error} & \multicolumn{2}{c}{Allowed} &  Result  \\
\midrule
Readmission 30 d  & 0. & 2846 & 0. & 3055 (0.0038) & 0. & 3031--0.3078 & 0. & 0208 & 0. & 1000 &  PASS  \\
Readmission 90 d  & 0. & 4610 & 0. & 4174 (0.0052) & 0. & 4142--0.4206 & 0. & 0436 & 0. & 1000 &  PASS  \\
Readmission 365 d  & 0. & 6849 & 0. & 6421 (0.0059) & 0. & 6385--0.6458 & 0. & 0428 & 0. & 1000 &  PASS  \\
ICU use  & 0. & 5905 & 0. & 5682 (0.0043) & 0. & 5655--0.5709 & 0. & 0223 & 0. & 1000 &  PASS  \\
Patient death  & 0. & 1810 & 0. & 1925 (0.0085) & 0. & 1872--0.1978 & 0. & 0115 & 0. & 1000 &  PASS  \\
LOS mean (min)  & 13{,} & 108.20 & 13{,} & 478.15 (140.08) & 13{,} & 391.33--13{,}564.97 & 369. & 95 & 2{,} & 621.64 &  PASS  \\
LOS median (min)  & 9{,} & 598.80 & 9{,} & 832.05 (82.94) & 9{,} & 780.64--9{,}883.46 & 233. & 25 & 1{,} & 919.76 &  PASS  \\
ICU mean (min)  & 3{,} & 957.73 & 3{,} & 806.04 (61.73) & 3{,} & 767.78--3{,}844.30 & 151. & 69 & 791. & 55 &  PASS  \\
ICU median (min)  & 1{,} & 312.33 & 1{,} & 147.23 (71.51) & 1{,} & 102.91--1{,}191.55 & 165. & 10 & 262. & 47 &  PASS  \\
\bottomrule
\end{tabular}
\end{table}

\paragraph{Structural verification and reproducibility}
Every validation and sensitivity cohort passed the internal assertions for transition validity, fixed subgroup membership, completed stays before observation cutoff, non-overlapping stays without same-day readmission, date/minute consistency, $0 \le \code{ICU\_los\_minutes} \le \code{los}$, unique grouped codes with exactly one primary diagnosis, required horizon coverage, and no living trajectory after death. The implementation includes standard-library unit tests covering seed reproducibility, CSV/JSON round trips, loss/death stress scenarios, and invalid transition or event settings. Timestamps represent Europe/Berlin local wall time with 1{,}440 model minutes per day; daylight-saving differences in elapsed UTC time are not modeled, which is documented as an explicit approximation. The commands used for validation and generation were:

\begin{tcolorbox}[colback=gray!5, colframe=gray!50, boxrule=0.5pt, arc=2pt]
\code{python3 calibrate\_cohort.py --patients 2243 --replicates 10 --seed-start 10000 \textbackslash}\\
\code{\hspace*{2em}--output calibration\_results.json}\\[0.4em]
\code{python3 syntheticcohort.py --patients 2243 --seed 42 \textbackslash}\\
\code{\hspace*{2em}--trajectories state\_sequences.json --evaluation evaluation.json \textbackslash}\\
\code{\hspace*{2em}--summary summary.json > cohort.csv}
\end{tcolorbox}

Both scripts accept \code{--config} JSON overrides; validation replicate count, initial seed, and output paths are configurable. The design report (\code{design.md}), authored by the requested subagent, documents encodings, formulas, and all changes made to the template, serving as an audit trail of the agent's modifications. In run 1, it documents the state and subgroup encodings; the construction of each subgroup's daily transition matrix as the product of independent COPD and cardiovascular flip probabilities; the additive log-odds convention for subgroup effects on admission, ICU use, and mortality, with the genetic subgroup as reference; the start-of-day state and midnight-admission conventions; and the log-normal duration distributions with ICU durations capped at actual hospital length of stay.

\clearpage
\section{Transcript of the specification chat conversation}
\label{s2:sec:chat}

The following pages reproduce the transcript of the chat conversation in which the specification document (Section \ref{s2:sec:specification}) was completed question by question with agentic support in the ChatGPT application (OpenAI). The transcript illustrates the structured item-by-item questioning of the framework steps, the context-sensitive follow-up questions, the agent's request for the summary statistics required for calibration, and the iterative refinement of the specification document.



# Review folder contents

Conversation transcript | Exported 3 December 2026

User and assistant messages in chronological order. Internal tool calls, command outputs, and system instructions are omitted. Original wording is retained; Markdown styling is simplified.

## User | 30 Nov 2026, 09:24

Familiarize yourself with the content of this folder.

## Assistant - progress | 30 Nov 2026, 09:24

I’ll review the folder’s structure and main files to understand its purpose and contents.

## Assistant | 30 Nov 2026, 09:24

I’ve read both files and understand the folder’s structure:

- specification.md (/Users/imbi/Documents/prompt_variante2/specification.md) describes a nine-step framework for translating expert knowledge into synthetic longitudinal disease cohorts, covering disease dynamics, treatment, observation, calibration, and complexity.
- syntheticcohort.py (/Users/imbi/Documents/prompt_variante2/syntheticcohort.py) implements a standard-library Python simulator. The default cohort has 100 patients, three disease states, two baseline transition groups, and 720 days of follow-up. It generates BMI and biomarker measurements at baseline and state-dependent admissions, with treatments that modify disease transitions.

The script separates reusable framework classes from a configurable Cohort specification section. Its embedded instructions preserve that structure and the output contract: CSV to stdout, summary logs to stderr.

No files changed.

## User | 30 Nov 2026, 09:30

Support me to complete specification.md, question by question, such that it can be used to cus-\
tomize syntheticcohort.py. These files, along with my summary statistics from my cohort at hand,\
will then be used to generate my longitudinal cohort data.

## Assistant | 30 Nov 2026, 09:30

We’ll work through the nine questions one at a time. I’ll help turn your answers into concrete simulation requirements and update specification.md as we agree on them. We’ll also identify which parameters your cohort summary statistics need to supply.

Starting with 1. Clinical context:

What disease or condition does your cohort cover, who are the patients, and what primary clinical question should the synthetic longitudinal data help answer?

A brief description is enough to start; we can refine it together.

## User | 30 Nov 2026, 09:33

COPD. Patients diagnosed with COPD, >=40 years old, and at least 1 acute exacerbation, whose clinical data are recorded longitudinally during hospital stays. Primary clinical question: At discharge from the current hospital stay, given the patient’s observed clinical characteristics and information from previous stays, what is the probability of each underlying COPD–cardiovascular state at 30, 90, and 365 days after discharge?

## Assistant - progress | 30 Nov 2026, 09:33

I’ll record this clinical context in specification.md, then move to the prediction target and evaluation goals in question 2.

## Assistant | 30 Nov 2026, 09:33

I’ve recorded your answer in specification.md (/Users/imbi/Documents/prompt_variante2/specification.md), including discharge as the prediction landmark and the three forecast horizons.

For question 2: the method and its evaluation, your aim appears to be prediction of the underlying COPD–cardiovascular state, with the simulated hidden states providing ground truth.

Which statistical or AI method do you want to evaluate, and should it discover the hidden states from observed hospital data, or predict future states whose definitions are supplied in advance?

If you haven’t chosen a method yet, we can keep the specification method-neutral.

## User | 30 Nov 2026, 09:38

Keep it method-neutral for now. The COPD–cardiovascular states will be defined in advance, but they are not directly observed; the method should predict future state probabilities from hospital data.

## Assistant - progress | 30 Nov 2026, 09:38

I’ll record the method-neutral prediction goal and distinguish the predefined hidden states from the observed hospital data used to predict them.

## Assistant | 30 Nov 2026, 09:38

Updated specification.md (/Users/imbi/Documents/prompt_variante2/specification.md): the task is method-neutral prediction of predefined, unobserved state probabilities at 30, 90, and 365 days. Simulated true states will be kept separately for evaluation.

Moving to question 3: the hidden disease model:

Which COPD–cardiovascular states should the model represent, and what clinically distinguishes each state?

You can describe them in plain language. We’ll then clarify possible transitions and how death fits into the model.

## User | 30 Nov 2026, 09:49

We consider an underlying fully-connected subgroup-specific hidden disease model defined by four states\
1\. stable COPD with low cardiovascular severity,\
2\. stable COPD with elevated cardiovascular severity,

3\. exacerbated COPD with low cardiovascular severity,\
4\. exacerbated COPD with elevated cardiovascular severity.

Clinical distinction could be: 

1. Admission risk is the lowest of the four states. Admission are uncommon and usually elective or for elective procedures 
2. Admission risk is Moderate, but admissions are more often *cardiovascular* than respiratory. The COPD itself is not the acute trigger, yet CV events (e.g., decompensated HF, arrhythmia) can unmask or worsen underlying COPD.
3. Admission risk is High, driven by respiratory failure
4. Admission risk is Highest. Admission is frequently required even for a modest exacerbation.

## Assistant - progress | 30 Nov 2026, 09:49

I’ll record the four states, subgroup-specific transitions, and admission-risk patterns. Then we’ll clarify the subgroups.

## Assistant | 30 Nov 2026, 09:49

Recorded in specification.md (/Users/imbi/Documents/prompt_variante2/specification.md): four latent states, all pairwise transitions allowed, subgroup-specific dynamics, and admission risk increasing from state 1 through state 4. Numerical admission rates remain to be specified.

Continuing question 3: Which patient subgroups should have different disease dynamics, and how is subgroup membership determined?

For example, membership could depend on observed baseline characteristics or represent an unobserved patient subtype. If you haven’t defined the subgroups yet, describe the differences in disease course you want them to capture.

## User | 30 Nov 2026, 10:04

Based on literature, we consider 5 subgroups with different transition dynamics: genetic susceptibility, early-life lung development, respiratory infections, tobacco smoke, and other environmental exposures. Subgroups should modify transition probabilities. E.g. from stable to exacerbation: Different subgroups may have different baseline susceptibility to exacerbations. For example, genetic and early-life developmental subgroups may follow distinct lung-function trajectories and exacerbation propensities compared with tobacco-driven disease. Or from exacerbation to stable: Recovery speed may differ by etiology and by the underlying inflammatory phenotype. Within each of the four clinical states, the subgroup can adjust the probability of admission, ICU need, or mortality. For instance, tobacco-related COPD may more often overlap with elevated cardiovascular severity (shared risk factors such as smoking and ageing), whereas biomass/environmental exposure may present more as airway-predominant chronic bronchitis with milder airflow limitation but different exacerbation patterns. (DOI: 10.1016/S0140-6736(22)01273-9 (https://doi.org/10.1016/S0140-6736\(22\)01273-9))

## Assistant - progress | 30 Nov 2026, 10:04

I’ll record the five proposed subgroups and how they can affect disease transitions and hospital outcomes. I’ll also check the cited paper to distinguish its support from assumptions we still need to specify.

## Assistant | 30 Nov 2026, 10:04

Updated specification.md (/Users/imbi/Documents/prompt_variante2/specification.md) with the five etiological subgroups and their potential effects on transitions, admissions, ICU need, and mortality. I’ve recorded your clinical examples as candidate assumptions requiring calibration. The cited Lancet Commission (https://pubmed.ncbi.nlm.nih.gov/36075255/) is included as the motivating reference.

One modeling choice remains before we specify their dynamics:

Should each patient belong to one fixed, dominant etiological subgroup, or can patients belong to several overlapping subgroups—for example, genetic susceptibility plus tobacco exposure?

## User | 30 Nov 2026, 10:08

For simplicity, each patient belong to one fixed subgroup

## Assistant - progress | 30 Nov 2026, 10:08

I’ll record subgroup membership as fixed and mutually exclusive.

## Assistant | 30 Nov 2026, 10:08

Updated specification.md (/Users/imbi/Documents/prompt_variante2/specification.md): each patient belongs to exactly one subgroup, fixed throughout follow-up.

Is subgroup membership known from the observed hospital data and available to the prediction method, or is it hidden, with only indirect clues such as smoking history and clinical measurements available?

## User | 30 Nov 2026, 10:09

It is hidden. We dont know subgroup membershio from the observed hospital data

## Assistant - progress | 30 Nov 2026, 10:09

I’ll record subgroup membership as hidden and exclude it from the prediction inputs.

## Assistant | 30 Nov 2026, 10:09

Updated specification.md (/Users/imbi/Documents/prompt_variante2/specification.md): subgroup membership is hidden, fixed per patient, and retained only as simulation ground truth.

Next, how should death be handled? Because you mentioned subgroup-specific mortality, I suggest representing death as an additional absorbing outcome: once a patient dies, no further transitions or admissions occur. Predictions at each horizon would then give probabilities for the four living states plus death, summing to one.

Would you prefer that, or probabilities for the four states conditional on being alive at each horizon?

## User | 30 Nov 2026, 10:17

No, dont include death as an additional absorbing state.

## Assistant - progress | 30 Nov 2026, 10:17

I’ll keep the model at four states and record that death must not be added as an absorbing state.

## Assistant | 30 Nov 2026, 10:17

Recorded: the hidden disease model will retain only the four COPD–cardiovascular states.

Should mortality be omitted entirely from the simulation, or represented as a separate event that ends a patient’s follow-up without becoming a disease state? This clarifies how to handle your earlier mention of subgroup-specific mortality.

## User | 30 Nov 2026, 10:22

We only want to simulate in-hospital mortality (as this is also the only information that we have in observational hospital data ) that can end the patient's follow up. In-hospital mortality is not the only reason for follow-up end, as typical in observational data.

## Assistant - progress | 30 Nov 2026, 10:22

I’ll record in-hospital death as a separate event that ends follow-up, and keep other reasons for follow-up ending distinct.

## Assistant | 30 Nov 2026, 10:22

Updated specification.md (/Users/imbi/Documents/prompt_variante2/specification.md): only in-hospital mortality is simulated, as a separate event ending follow-up. Other follow-up endings will be represented separately. The disease model retains four states.

Which other mechanisms should end observed follow-up? For example, a fixed study end date, loss to follow-up or transfer outside the hospital network, or a maximum observation duration per patient.

We’ll distinguish the end of observed hospital data from the end of the simulated underlying disease trajectory.

## User | 30 Nov 2026, 10:23

Include a fixed study end date and loss to follow-up or transfer outside the hospital network. These should end observed follow-up, but the underlying disease trajectory should continue for evaluation.

## Assistant - progress | 30 Nov 2026, 10:23

I’ll record study end and loss to follow-up or transfer as observation cutoffs, while preserving the underlying disease trajectory for evaluation.

## Assistant | 30 Nov 2026, 10:23

Updated specification.md (/Users/imbi/Documents/prompt_variante2/specification.md): a shared study end date and loss to follow-up or transfer will stop observed data collection, while latent disease trajectories continue for evaluation.

One prediction-target detail remains: if a patient dies in hospital before a forecast horizon, how should that prediction be evaluated?

With only four living states, a coherent option is to predict state probabilities conditional on being alive at that horizon. Patients who die before the horizon would have no living-state outcome there. Should we use that interpretation?

## User | 30 Nov 2026, 10:24

yes

## Assistant - progress | 30 Nov 2026, 10:24

I’ll define the prediction target as state probabilities conditional on being alive at each forecast horizon.

## Assistant | 30 Nov 2026, 10:24

Updated specification.md (/Users/imbi/Documents/prompt_variante2/specification.md): the four state probabilities are conditional on being alive at each horizon and sum to one. Patients who die before a horizon have no living-state outcome for evaluation at that horizon.

Next: should every eligible live discharge serve as a prediction landmark, allowing multiple predictions per patient, or only one selected discharge per patient?

## User | 30 Nov 2026, 10:25

Every eligible live discharge should serve as a prediction landmark, allowing multiple predictions per patient.

## Assistant - progress | 30 Nov 2026, 10:25

I’ll record every eligible live discharge as a prediction landmark, with each prediction using only the information available at that discharge.

## Assistant | 30 Nov 2026, 10:25

Updated specification.md (/Users/imbi/Documents/prompt_variante2/specification.md): every eligible live discharge contributes predictions at all three horizons. Evaluation will account for repeated predictions within patients.

Next, let’s clarify when a patient becomes eligible: must the qualifying acute exacerbation have occurred by that discharge, including during the current stay? Or does cohort selection use an exacerbation recorded at any time, potentially after an earlier discharge?

## User | 30 Nov 2026, 10:27

Cohort selection use an exacerbation recorded at any time. Does this answer your question?

## Assistant | 30 Nov 2026, 10:27

Yes. Cohort inclusion uses an exacerbation recorded at any time, including after an earlier discharge. Earlier live discharges can therefore be prediction landmarks, but their prediction inputs must contain only information available at that discharge.

I’ll record this distinction: future exacerbation information may determine cohort inclusion, but cannot be used as a predictor at earlier landmarks.

## User | 30 Nov 2026, 10:28

what do you mean

## Assistant | 30 Nov 2026, 10:28

For example, suppose a patient has:

- A hospital discharge in January, with no exacerbation recorded yet.
- A recorded exacerbation in June.

Under your rule, the June exacerbation makes the patient eligible for the cohort. Their January discharge can then also be used as a prediction landmark.

But the January prediction must use only information available by January—it cannot use the June exacerbation or later measurements.

Is that what you intend, or should predictions start only after the first recorded exacerbation?

## User | 30 Nov 2026, 10:29

Yes, that is what I intend. Include discharges before the first recorded exacerbation, but use only information available at each discharge for prediction.

## Assistant - progress | 30 Nov 2026, 10:29

I’ll record that cohort inclusion can use a later exacerbation, while prediction inputs remain limited to information available at each discharge.

## Assistant | 30 Nov 2026, 10:29

Recorded in specification.md (/Users/imbi/Documents/prompt_variante2/specification.md): discharges before the first recorded exacerbation are included, with prediction inputs restricted to information available at each discharge.

At each eligible discharge, must the patient already be at least 40 years old and have a recorded COPD diagnosis?

## User | 30 Nov 2026, 10:47

yes at each eligible discharge the patient must be at least 40 years old, but do not necessarily have recorded COPD diagnosis. So our cohort definition is that the patient need to have at least one acute exacerbation and is at least 40 years old, and we extract all visits recorded within a specific study time period.

## Assistant - progress | 30 Nov 2026, 10:47

I’ll revise the cohort definition: inclusion requires a recorded acute exacerbation, prediction landmarks require age 40 or older, and a recorded COPD diagnosis is not required at each discharge.

## Assistant | 30 Nov 2026, 10:47

Updated specification.md (/Users/imbi/Documents/prompt_variante2/specification.md): extract all recorded visits within the study period for included patients; use live discharges at age ≥40 as prediction landmarks. A COPD diagnosis need not be recorded by that discharge.

What identifies a qualifying acute exacerbation in your data—for example, specific diagnosis codes or a clinical rule—and does that criterion itself establish COPD, without requiring a separate COPD diagnosis?

## User | 30 Nov 2026, 10:48

Specific diagnosis code: J44.1 or J44.0

## Assistant - progress | 30 Nov 2026, 10:48

I’ll record J44.1 and J44.0 as the qualifying diagnosis codes.

## Assistant | 30 Nov 2026, 10:48

Recorded in specification.md (/Users/imbi/Documents/prompt_variante2/specification.md): J44.1 or J44.0 qualifies as a recorded acute exacerbation.

Should either code qualify in any diagnosis position, including secondary diagnoses, or only as the primary diagnosis?

## User | 30 Nov 2026, 10:48

yes

### Assistant | 30 Nov 2026, 10:48

Do you mean either code qualifies in any diagnosis position, including secondary diagnoses?

### User | 30 Nov 2026, 10:48

yes

### Assistant - progress | 30 Nov 2026, 10:48

I’ll record that J44.1 or J44.0 qualifies in any diagnosis position, including secondary diagnoses.

### Assistant | 30 Nov 2026, 10:48

Recorded in specification.md (/Users/imbi/Documents/prompt_variante2/specification.md): either code qualifies in any diagnosis position.

Is that qualifying J44.1 or J44.0 code sufficient for cohort inclusion, without requiring a separate COPD diagnosis?

### User | 30 Nov 2026, 10:49

yes

### Assistant - progress | 30 Nov 2026, 10:49

I’ll mark the diagnosis criterion as complete: J44.1 or J44.0 is sufficient, with no separate COPD diagnosis required.

### Assistant | 30 Nov 2026, 10:49

Updated specification.md (/Users/imbi/Documents/prompt_variante2/specification.md): no separate COPD diagnosis is required.

Returning to question 3, disease dynamics: should we use one-day simulation steps, allowing subgroup-specific probabilities of staying in or moving between the four states each day? This matches the existing simulator and supports your 30-, 90-, and 365-day horizons.

### User | 30 Nov 2026, 10:54

yes

### Assistant - progress | 30 Nov 2026, 10:54

I’ll record a daily simulation time step with subgroup-specific transition probabilities.

### Assistant | 30 Nov 2026, 10:54

Updated specification.md (/Users/imbi/Documents/prompt_variante2/specification.md): daily simulation steps, with a separate 4×4 transition matrix for each subgroup.

For the initial model, should daily transition probabilities depend only on the patient’s current state and fixed subgroup, or also on factors such as time already spent in that state or previous exacerbations?

Using only current state and subgroup would match the existing simulator’s simplest structure. We’ll address treatment effects separately.

### User | 30 Nov 2026, 10:55

Depending only on patient's current state

### Assistant - progress | 30 Nov 2026, 10:55

I’ll record that transitions depend on the current state, with no additional dependence on state duration or prior history.

### Assistant | 30 Nov 2026, 10:55

Updated specification.md (/Users/imbi/Documents/prompt_variante2/specification.md): within each fixed subgroup, daily transitions depend only on the current state, using a constant subgroup-specific matrix.

For question 4: model architecture, I suggest keeping disease transitions, hospital events, measurements, and observation cutoffs as separate configurable components, so each can be calibrated independently.

Should we also allow observed clinical measurements to differ by subgroup within the same disease state, or should their distributions depend only on the four clinical states?

### User | 30 Nov 2026, 10:58

For simplicity, clinical measurement distributions should depend only on the four clinical states, not on subgroup membership.

### Assistant - progress | 30 Nov 2026, 10:58

I’ll record that measurement distributions depend only on the four clinical states, with no direct subgroup effect.

### Assistant | 30 Nov 2026, 10:58

Updated specification.md (/Users/imbi/Documents/prompt_variante2/specification.md): measurement distributions depend only on the current clinical state and are shared across subgroups.

Moving to question 5: treatment: should treatments explicitly change disease-transition probabilities, or should the initial simulation omit treatment effects?

Your goal is prediction, so an explicit treatment model is optional. If omitted, the calibrated transition probabilities would represent disease courses under the care patterns already present in your cohort.

### User | 30 Nov 2026, 11:00

Omit explicit treatment effects in the initial simulation. Transition probabilities should reflect the care patterns already present in our cohort.

### Assistant - progress | 30 Nov 2026, 11:00

I’ll record that transition probabilities reflect care patterns in your cohort, with no explicit treatment effects in the initial simulation.

### Assistant | 30 Nov 2026, 11:00

Updated specification.md (/Users/imbi/Documents/prompt_variante2/specification.md): no explicit treatment effects; subgroup-specific transitions will reflect existing care patterns.

Moving to question 6: the observation process: which clinical measurements and hospital variables should be generated?

Please list the variables available in your cohort that you want to use for prediction, and roughly when they are recorded—for example, at admission, repeatedly during a stay, or at discharge. Variable names are enough to start; we’ll specify distributions and missingness afterward.

## User | 30 Nov 2026, 11:10

 Demographics: age at hospital admission ('admission_age'), sex ('gender'); Current Stay features: 
– Admission date ('admission_d'), discharge date ('discharge_d')
– Length of stay in minutes ('los')
– primary (representing the main reason for stay) and secondary diagnoses at discharge (con-\
firmed diagnoses by means of ICD-10-GM codes)\
– executed procedures (by means of OPS codes)
– ICU use (ICU length of stay in minutes 'ICU_los_minutes')
– in-hospital death (0,1) 'dead_in_fall'

for ICD and OPS coding: 'code_type':{diagnosis, ops}, d_hierarchy:{H,N} H... primary, N... secondary, 'code'

The data represents multiple visits 'fall' per patient, and except for age_at_admission, all varibales are recorded at discharge.

## Assistant - progress | 30 Nov 2026, 11:10

I’ll record these variables, their coding structure, and when they become available. I’ll also distinguish admission age from the age at discharge used for landmark eligibility.

## Assistant | 30 Nov 2026, 11:10

Recorded in specification.md (/Users/imbi/Documents/prompt_variante2/specification.md), including stay-level variables, ICD-10-GM/OPS code records, and discharge-time availability.

One important detail: should discharge diagnoses reflect the disease states experienced throughout the stay, including the state that prompted admission, rather than only the state on discharge day?

For example, a patient admitted during an exacerbation may recover before discharge but still receive J44.1 for that stay.

## User | 30 Nov 2026, 11:11

yes

## Assistant - progress | 30 Nov 2026, 11:11

I’ll record that discharge diagnoses reflect the course of the stay, including the admission-triggering condition, even if the patient recovers before discharge.

## Assistant | 30 Nov 2026, 11:11

Updated specification.md (/Users/imbi/Documents/prompt_variante2/specification.md): discharge diagnoses reflect the entire stay, including the condition prompting admission, even if it resolves before discharge.

For the initial simulation, should diagnoses and procedures use a selected set of clinically relevant ICD-10-GM and OPS codes, or reproduce the full range of codes present in your cohort?

## User | 30 Nov 2026, 11:12

For simplicity, use a selected set of ICD-10-GM and OPS codes in the initial simulation present in my cohort.

## Assistant - progress | 30 Nov 2026, 11:12

I’ll record that the initial simulation will use a selected set of codes from your cohort.

## Assistant | 30 Nov 2026, 11:12

Updated specification.md (/Users/imbi/Documents/prompt_variante2/specification.md): the initial simulation will use a selected subset of ICD-10-GM and OPS codes present in your cohort. We’ll define that subset alongside your summary statistics.

What value does d_hierarchy have for OPS records in your data—is it empty, or does it use a particular value?

## User | 30 Nov 2026, 11:12

NA

## Assistant - progress | 30 Nov 2026, 11:12

I’ll record NA as the hierarchy value for OPS records.

## Assistant | 30 Nov 2026, 11:12

Recorded: OPS records use d_hierarchy = NA.

Should ICU use and in-hospital death depend on the disease states experienced during the stay, so they can still occur in patients who subsequently improve before discharge? Subgroup effects on these events would remain as previously specified.

## User | 30 Nov 2026, 11:13

ok

## Assistant - progress | 30 Nov 2026, 11:13

I’ll record that ICU use and in-hospital mortality depend on the disease course during the stay, with subgroup-specific modifiers.

## Assistant | 30 Nov 2026, 11:13

Recorded in specification.md (/Users/imbi/Documents/prompt_variante2/specification.md): ICU use and in-hospital mortality depend on the within-stay disease course, with subgroup-specific modifiers.

How should hospital stays end in the initial model: sample a length of stay based on the admission state, or let the daily clinical state influence discharge probability? The latter allows recovery to affect discharge timing.

## User | 30 Nov 2026, 11:14

Sample a length of stays based on the admission state

## Assistant - progress | 30 Nov 2026, 11:14

I’ll record length of stay as sampled from an admission-state-specific distribution, with in-hospital death able to end the stay earlier.

## Assistant | 30 Nov 2026, 11:14

Updated specification.md (/Users/imbi/Documents/prompt_variante2/specification.md): planned length of stay is sampled from an admission-state-specific distribution. Later recovery does not change it; in-hospital death can end the stay earlier.

For simplicity, should loss to follow-up or transfer outside the network occur independently of disease state and subgroup, using a constant daily probability? The fixed study end date would remain a separate observation cutoff.

## User | 30 Nov 2026, 11:16

what does this mean

## Assistant | 30 Nov 2026, 11:16

It means giving every patient the same chance each day of permanently leaving the hospital network’s records, regardless of how ill they are or which subgroup they belong to.

For example, a hypothetical daily probability of 0.01% would mean roughly 3.6% leave over a year. We would choose the actual rate using your cohort summary statistics.

After leaving, the patient would generate no more observed hospital records, but their hidden disease trajectory would continue for evaluation.

Would you like this simple assumption, or should leaving the network depend on the patient’s health or hospital history?

## User | 30 Nov 2026, 11:17

yes use the simple assumption

## Assistant - progress | 30 Nov 2026, 11:17

I’ll record a constant daily probability of loss to follow-up or transfer, independent of disease state, subgroup, and hospital history.

## Assistant | 30 Nov 2026, 11:17

Recorded in specification.md (/Users/imbi/Documents/prompt_variante2/specification.md): loss/transfer has a constant daily probability, independent of patient health and history. We’ll set the rate from your summary statistics.

If observed follow-up ends during a hospital stay, should that incomplete stay be excluded from the discharge-level dataset? That would mean it contributes no discharge record or prediction landmark, while its hidden trajectory continues for evaluation.

## User | 30 Nov 2026, 11:17

yes

## Assistant - progress | 30 Nov 2026, 11:17

I’ll record that stays still ongoing when observed follow-up ends are excluded from the discharge-level dataset.

## Assistant | 30 Nov 2026, 11:17

Recorded in specification.md (/Users/imbi/Documents/prompt_variante2/specification.md): incomplete stays at an observation cutoff contribute no discharge record or prediction landmark.

For the initial simulation, should the requested fields be complete for every retained stay, or should we reproduce missing values found in your cohort? Having no OPS codes or no ICU use would represent absence of those events, rather than missing data.

## User | 30 Nov 2026, 11:19

For simplicity, keep all requested fields complete for every retained stay in the initial simulation. No OPS codes or ICU use should represent absence, not missing data.

## Assistant - progress | 30 Nov 2026, 11:19

I’ll record complete fields for retained stays, with explicit values for no procedures and no ICU use.

## Assistant | 30 Nov 2026, 11:19

Updated specification.md (/Users/imbi/Documents/prompt_variante2/specification.md): retained stays have complete fields; no procedures means an empty OPS collection, and no ICU use means ICU_los_minutes = 0.

Should the simulation allow a new admission only when the patient is outside hospital, preventing overlapping stays for the same patient?

## User | 30 Nov 2026, 11:24

yes

## Assistant - progress | 30 Nov 2026, 11:24

I’ll record that stays cannot overlap and new admissions can occur only while a patient is outside hospital.

## Assistant | 30 Nov 2026, 11:24

Recorded in specification.md (/Users/imbi/Documents/prompt_variante2/specification.md): no overlapping stays; admissions occur only while the patient is outside hospital.

We can now move to question 7: parameter sources. Which summary statistics do you already have available? For example:

- Patient counts, age and sex distributions.
- Study dates, stays per patient, and times between stays.
- Hospital and ICU length-of-stay distributions.
- In-hospital mortality rates.
- Frequencies and co-occurrence of diagnosis and procedure codes.

A list is enough initially. The states and subgroups are hidden, so their transition parameters will need assumptions and calibration rather than direct estimation from observed counts.

## User | 01 Dec 2026, 09:23

What do you mean by study dates

## Assistant | 01 Dec 2026, 09:23

By study dates, I mean the calendar period covered by your hospital data:

- Study start date: the earliest date included in the extraction.
- Study end date: the fixed cutoff after which hospital records are no longer included.

For example, 1 January 2015 to 31 December 2024. Individual patients can first appear later or leave earlier within that period.

What start and end dates apply to your cohort?

## User | 01 Dec 2026, 09:36

Study start date= 01. january 2017, study end date= 01.03.2024

## Assistant - progress | 01 Dec 2026, 09:36

I’ll record the study period as 1 January 2017 to 1 March 2024.

## Assistant | 01 Dec 2026, 09:36

Recorded in specification.md (/Users/imbi/Documents/prompt_variante2/specification.md): 1 January 2017 to 1 March 2024.

Next, how many unique patients and hospital stays are in your cohort during this period?

## User | 01 Dec 2026, 09:45

i inserted summaries_variante2.md with your requested summaries. Do you need more? 

In addition i provided codebook.json with Frequencies and co-occurrence of diagnosis and procedure codes. I put assumptions for the states. is this what you meant? or do you need something else?

## Assistant - progress | 01 Dec 2026, 09:45

I’ll review both new files against the specification and identify what they supply and any remaining gaps.

## Assistant | 01 Dec 2026, 09:45

Yes—these are the kinds of inputs I meant. I reviewed both files and recorded their role in specification.md (/Users/imbi/Documents/prompt_variante2/specification.md).

Your summaries provide useful calibration targets. The codebook supplies primary diagnosis probabilities by assumed state, secondary diagnoses, procedures, and code co-occurrence. State-specific assumptions are appropriate, since the true states are unobserved. One distinction: stayprob describes which primary diagnosis occurs given a state and admission, rather than how likely admission is that day.

We still need hidden-model assumptions such as subgroup proportions, transition matrices, and admission rates. We can work through those together.

First, there’s a duration inconsistency to resolve:

- Hospital LOS is labeled minutes, with mean 218.47 and maximum 3,672.72.
- ICU LOS is also labeled minutes, with mean 3,957.73 and maximum 95,148.

Could hospital LOS actually be in hours? And are the ICU summaries calculated across all stays or only stays with ICU use? ICU time cannot exceed total hospital time for the same stay.

## User | 01 Dec 2026, 09:47

you are right, hospital LOS is in hours

## Assistant - progress | 01 Dec 2026, 09:47

I’ll correct the hospital LOS units to hours in the summaries and specification, while keeping the requested generated los field in minutes.

## Assistant | 01 Dec 2026, 09:47

Corrected hospital LOS to hours in both files. The generated los field will remain in minutes, with conversion applied.

Are the ICU duration summaries calculated across all hospital stays, including zero ICU time, or only stays with ICU use?

## User | 01 Dec 2026, 09:48

including zero icu time

## Assistant - progress | 01 Dec 2026, 09:48

I’ll record that the ICU duration summaries cover all stays, including those with zero ICU time.

## Assistant | 01 Dec 2026, 09:48

Recorded in both files: ICU duration summaries include all stays, including zero ICU time.

What proportion of stays have any ICU use (ICU_los_minutes > 0)? This lets us separately calibrate the chance of ICU use and its duration when it occurs.

## User | 01 Dec 2026, 09:51

0.5905418 of the stays have ICU use

## Assistant - progress | 01 Dec 2026, 09:51

I’ll add the ICU-use proportion to both files.

## Assistant | 01 Dec 2026, 09:51

Recorded in both files: 59.05418% of stays involve ICU use.

Next, what units does mlos use in codebook.json—days, hours, or minutes? This is the mean length of stay associated with each primary diagnosis.

## User | 01 Dec 2026, 09:58

days

## Assistant - progress | 01 Dec 2026, 09:58

I’ll record mlos as days and add the unit to the codebook metadata.

## Assistant | 01 Dec 2026, 09:58

Recorded: codebook mlos is in days, converted to minutes by multiplying by 1,440. Updated the specification and codebook metadata.

Is the admission-to-next-admission interval summary—median 70, IQR 196—also in days?

## User | 01 Dec 2026, 09:59

yes

## Assistant - progress | 01 Dec 2026, 09:59

I’ll record the admission-to-next-admission intervals as days.

## Assistant | 01 Dec 2026, 09:59

Recorded in both files: admission-to-next-admission intervals have a median of 70 days and IQR of 196 days.

Next, do you have assumed proportions for the five hidden subgroups—genetic susceptibility, early-life lung development, respiratory infections, tobacco smoke, and other environmental exposures—or should we develop these assumptions together?

## User | 01 Dec 2026, 09:59

no i have not assumed proportions

## Assistant | 01 Dec 2026, 09:59

We can use 20% in each subgroup as a simple starting assumption. This would be a simulation choice, not an estimate of their clinical prevalence.

Because inclusion requires a recorded exacerbation, selection may change the subgroup proportions among patients retained in the final cohort.

Shall we start with equal proportions in the population before cohort selection, and later check sensitivity to different mixtures?

## User | 01 Dec 2026, 10:00

If i want to calibrate my synthetic data against my real data, is a fixed proportion definition hindering from calibrating?

## Assistant | 01 Dec 2026, 10:00

A fixed subgroup mixture can limit calibration, but it does not necessarily prevent it. You may still match the observed summaries by adjusting transition probabilities and admission rates. However, an unsuitable mixture could force those parameters into implausible values.

Because subgroup membership is hidden, your summaries generally cannot uniquely determine both subgroup proportions and subgroup-specific dynamics: several combinations may fit the observed data similarly well.

I recommend making the proportions configurable calibration parameters, rather than fixing them permanently at 20%. Equal proportions can be an initial value. We would calibrate a limited set of parameters, check clinical plausibility, and

explore alternative mixtures.

We should assess calibration after applying your cohort-selection rules, because those rules can change the subgroup mixture in the retained cohort.

Shall we record subgroup proportions as parameters to calibrate, with equal proportions used only as starting values?

## User | 01 Dec 2026, 10:01

yes

## Assistant - progress | 01 Dec 2026, 10:01

I’ll record subgroup proportions as calibration parameters, with equal proportions used only as starting values.

## Assistant | 01 Dec 2026, 10:01

Updated specification.md (/Users/imbi/Documents/prompt_variante2/specification.md): subgroup proportions will be calibrated, starting at 20% each. Calibration will assess the selected cohort, with sensitivity checks for alternative mixtures.

Do you have numerical assumptions for the subgroup-specific daily transition probabilities, or only the qualitative differences we discussed?

## User | 01 Dec 2026, 10:01

I only have the qualitative differences we discussed. Can we calibrate the transition probabilities against my cohort summaries?

## Assistant - progress | 01 Dec 2026, 10:01

I’ll record transition probabilities as calibration parameters and distinguish matching observed summaries from recovering the true hidden dynamics.

## Assistant | 01 Dec 2026, 10:01

Yes—we can calibrate plausible transition probabilities against your cohort summaries. We would simulate cohorts, compare their observed summaries with yours, and adjust parameters to improve the match.

The limitation is that your summaries cannot uniquely reveal the hidden transitions. For example, frequent admissions could reflect more time in exacerbated states, a higher admission probability during exacerbations, or both. Different hidden models may therefore fit similarly well.

I recommend starting with a shared baseline transition model plus a few subgroup modifiers for exacerbation susceptibility and recovery, rather than independently fitting all five matrices. We would calibrate these alongside admission rates and subgroup proportions, then check alternative plausible scenarios. I’ve recorded this approach as a proposal in specification.md (/Users/imbi/Documents/prompt_variante2/specification.md).

Can you obtain the proportions of live discharges followed by readmission within 30, 90, and 365 days? These would add useful information about timing beyond the median interval between admissions. If unavailable, we can proceed with your existing summaries and acknowledge greater uncertainty.

## User | 01 Dec 2026, 10:03

can you provide an r code for that?

## Assistant | 01 Dec 2026, 10:03

Yes. This assumes one row per stay, with patient ID PID, and calculates readmission after each eligible live discharge. A subsequent stay counts even if it ends in death.

```r
library(dplyr)

# Replace hospital_data and PID with your dataset and patient ID column.
```

```r
# admission_d and discharge_d must already be Date or POSIXct columns.
study_end <- as.Date("2024-03-01")

stays <- hospital_data %>%
  mutate(
    admission_time = as.POSIXct(admission_d, tz = "Europe/Berlin"),
    discharge_time = as.POSIXct(discharge_d, tz = "Europe/Berlin")
  ) %>%
  arrange(PID, admission_time, discharge_time) %>%
  group_by(PID) %>%
  mutate(
    next_admission = lead(admission_time),
    days_to_readmission = as.numeric(
      difftime(next_admission, discharge_time, units = "days")
    ),
    age_at_discharge = admission_age +
      as.numeric(difftime(
        discharge_time, admission_time, units = "days"
      )) / 365.25
  ) %>%
  ungroup()

# Check that stays do not overlap before calculating readmissions.
if (any(stays$days_to_readmission < 0, na.rm = TRUE)) {
  stop("Overlapping stays found: reconcile transfers/overlaps first.")
}

landmarks <- stays %>%
  filter(
    dead_in_fall == 0,
    age_at_discharge >= 40,
    discharge_time >= as.POSIXct(
      "2017-01-01", tz = "Europe/Berlin"
    ),
    discharge_time < as.POSIXct(
      study_end, tz = "Europe/Berlin"
    )
  ) %>%
  mutate(
    # If patient-specific observation cutoffs are known, replace
    # study_end here with the earlier of that cutoff and study_end.
    available_days = as.numeric(difftime(
      as.POSIXct(study_end, tz = "Europe/Berlin"),
      discharge_time,
      units = "days"
    ))
  )

readmission_summary <- bind_rows(lapply(c(30, 90, 365), function(h) {
  # Use discharges with the full calendar observation window.
  eligible <- landmarks %>%
    filter(available_days >= h)

  readmitted <- with(
    eligible,
    !is.na(days_to_readmission) &
      days_to_readmission >= 0 &
      days_to_readmission <= h
  )

  tibble(
    horizon_days = h,
    n_discharges = nrow(eligible),
    n_patients = n_distinct(eligible$PID),
    n_readmissions = sum(readmitted),
    proportion_readmitted = if (nrow(eligible) > 0) {
      mean(readmitted)
    } else {
      NA_real_
    }
  )
}))

readmission_summary
```

Run this on your already selected cohort, retaining discharges before the first recorded exacerbation. Each discharge contributes separately, so a patient can contribute multiple times.

This estimates recorded all-cause readmission, without conditioning on survival at the horizon. It excludes discharges too close to study end. If loss/transfer dates are known, use those as additional observation cutoffs; otherwise, readmissions outside the network cannot be distinguished from no readmission.

## User | 01 Dec 2026, 10:11

I added the readmission summaries to summaries_variante2.md. Can you review them and continue with the next question?

## Assistant - progress | 01 Dec 2026, 10:11

I’ll review the readmission summaries, add the calibration targets to the specification, and continue with the next unresolved question.

## Assistant | 01 Dec 2026, 10:11

The readmission summaries are consistent: each proportion matches its numerator and denominator.

| Horizon | Readmissions / eligible discharges | Proportion |
|---|---:|---:|
| 30 days | 2,389 / 8,393 | 28.46% |
| 90 days | 3,782 / 8,204 | 46.10% |
| 365 days | 5,046 / 7,367 | 68.49% |

The decreasing denominators are expected because longer horizons require earlier discharges to provide enough observation time. I’ve added these targets and their definitions to specification.md (/Users/imbi/Documents/prompt_variante2/specification.md).

Next: shall we use a shared baseline transition model with a few subgroup-specific modifiers for exacerbation onset and recovery, rather than independently calibrating all five transition matrices? This keeps the initial calibration manageable while preserving different subgroup dynamics.

## User | 01 Dec 2026, 10:14

yes

## Assistant - progress | 01 Dec 2026, 10:14

I’ll record the shared baseline transition model with subgroup modifiers for exacerbation onset and recovery.

## Assistant | 01 Dec 2026, 10:14

Updated specification.md (/Users/imbi/Documents/prompt_variante2/specification.md): use a shared baseline transition model with subgroup-specific modifiers for exacerbation onset and recovery.

Next, do you have dates or counts identifying loss to follow-up or transfer outside the hospital network? A patient’s last recorded stay alone cannot distinguish leaving the network from simply having no further admissions.

## User | 01 Dec 2026, 10:15

no

## Assistant - progress | 01 Dec 2026, 10:15

I’ll record that loss/transfer is unobserved, so its daily probability cannot be estimated directly from the supplied summaries.

## Assistant | 01 Dec 2026, 10:15

Recorded. Without that information, we cannot reliably separate loss from the network from having no further admissions.

I recommend keeping the loss/transfer mechanism configurable, using zero loss in the baseline scenario, and exploring nonzero rates in sensitivity analyses. Zero would be a simplifying assumption, not a claim about your cohort.

Would you like to use that approach?

## User | 01 Dec 2026, 10:15

ok

## Assistant - progress | 01 Dec 2026, 10:15

I’ll record zero loss/transfer for the baseline scenario and retain nonzero rates for sensitivity analyses.

## Assistant | 01 Dec 2026, 10:15

Recorded in specification.md (/Users/imbi/Documents/prompt_variante2/specification.md): zero loss/transfer in the baseline scenario, with nonzero rates reserved for sensitivity analyses.

Next, can you provide the number of patients whose first recorded admission occurred in each study year, 2017–2024? This would help reproduce staggered patient entry and the differing amounts of observation time available per patient.

## User | 01 Dec 2026, 10:35

I added this to summaries_variante2.md. Can you review them and continue with the next question?

## Assistant - progress | 01 Dec 2026, 10:35

I’ll review the patient-entry counts and add them to the calibration specification.

## Assistant | 01 Dec 2026, 10:35

The entry-year counts sum to 2,243 patients, and the proportions match. I’ve added them to specification.md (/Users/imbi/Documents/prompt_variante2/specification.md), noting that 2024 covers only the period up to 1 March.

For simplicity, should first-admission dates be sampled uniformly within each year’s observed study period, while matching these annual proportions? This would omit seasonal patterns in initial admissions.

## User | 01 Dec 2026, 10:37

yes

## Assistant - progress | 01 Dec 2026, 10:37

I’ll record uniform sampling of first-admission dates within each year’s observed study period.

## Assistant | 01 Dec 2026, 10:37

Updated specification.md (/Users/imbi/Documents/prompt_variante2/specification.md): first-admission dates will be sampled uniformly within each year’s observed period, matching the annual proportions.

Next, the codebook uses J44 in many places but J44.1 explicitly in others. Does J44 represent codes grouped to three characters, combining J44.0, J44.1, and other J44 subcodes? This matters because cohort inclusion specifically requires J44.0 or J44.1.

## User | 01 Dec 2026, 10:38

J44 groups J44.8 and J44.9. J44.1 groups the exacerbation code which our clinicians consider as J44.1 or J44.0

### Assistant - progress | 01 Dec 2026, 10:38

I’ll document that code grouping in the specification and codebook metadata, so cohort selection uses the intended exacerbation category.

### Assistant | 01 Dec 2026, 10:38

Recorded in the specification and codebook metadata:

- J44 groups J44.8 and J44.9 and does not qualify as an exacerbation.
- J44.1 is your local exacerbation category combining J44.1 and J44.0; it qualifies in any diagnosis position.

Should the synthetic output retain these grouped categories? That would avoid needing assumptions about how to split each group into its original codes.

### User | 01 Dec 2026, 10:39

yes

### Assistant - progress | 01 Dec 2026, 10:39

I’ll record that the synthetic output retains your grouped diagnosis categories.

### Assistant | 01 Dec 2026, 10:39

Updated specification.md (/Users/imbi/Documents/prompt_variante2/specification.md): synthetic output will retain your grouped diagnosis categories.

Next, should the initial synthetic cohort contain 2,243 included patients, matching your real cohort, or would you prefer a different number? We can keep population size configurable either way.

### User | 01 Dec 2026, 10:39

Use 2243 patients to match my real cohort, but keep the population size configurable.

### Assistant - progress | 01 Dec 2026, 10:39

I’ll set the specification’s default to 2,243 included patients and keep it configurable.

### Assistant | 01 Dec 2026, 10:39

Recorded in specification.md (/Users/imbi/Documents/prompt_variante2/specification.md): default to 2,243 patients after cohort selection, with population size configurable.

Next: after observed follow-up ends, should we continue simulating unobserved hospital stays and in-hospital mortality alongside the hidden disease states? This would let us determine survival at each evaluation horizon while keeping those future hospital records out of the observed dataset.

### User | 01 Dec 2026, 10:41

Yes, continue simulating unobserved hospital stays and in-hospital mortality for evaluation, but keep them out of the observed dataset.

### Assistant - progress | 01 Dec 2026, 10:41

I’ll record that hospital stays and in-hospital mortality continue after observation ends, solely for evaluation.

### Assistant | 01 Dec 2026, 10:41

Updated specification.md (/Users/imbi/Documents/prompt_variante2/specification.md): unobserved stays and in-hospital mortality continue through the evaluation horizons, with those events kept separate from observed data and predictors.

Next, should the initial model generate age and sex independently of hidden subgroup membership? Their overall distributions would match your cohort, without adding demographic differences between subgroups.

### User | 01 Dec 2026, 10:41

yes

### Assistant - progress | 01 Dec 2026, 10:41

I’ll record age and sex as independent of hidden subgroup membership in the initial model.

### Assistant | 01 Dec 2026, 10:41

Recorded in specification.md (/Users/imbi/Documents/prompt_variante2/specification.md): age and sex will be generated independently of hidden subgroup membership, with overall distributions calibrated to your cohort.

Next, should daily admission risk depend only on current disease state and fixed subgroup, without additional effects from age, sex, previous admissions, or calendar time? This would keep the initial admission model simple.

### User | 01 Dec 2026, 10:41

yes

### Assistant - progress | 01 Dec 2026, 10:41

I’ll record daily admission risk as depending only on current disease state and fixed subgroup.

### Assistant | 01 Dec 2026, 10:41

Updated specification.md (/Users/imbi/Documents/prompt_variante2/specification.md): daily admission risk depends only on current state and fixed subgroup, with no direct age, sex, history, or calendar-time effects.

Next, should ICU use and in-hospital mortality also omit direct age and sex effects, depending only on the within-stay disease course and subgroup?

### User | 01 Dec 2026, 10:42

for simplicity no

### Assistant | 01 Dec 2026, 10:42

To confirm: by “for simplicity, no,” do you mean no direct age or sex effects on ICU use or in-hospital mortality—only effects of the within-stay disease course and subgroup?

### User | 01 Dec 2026, 10:44

yes

### Assistant - progress | 01 Dec 2026, 10:44

I’ll record that ICU use and in-hospital mortality have no direct age or sex effects.

### Assistant | 01 Dec 2026, 10:44

Recorded in specification.md (/Users/imbi/Documents/prompt_variante2/specification.md): ICU use and in-hospital mortality depend on the within-stay disease course and subgroup, without direct age or sex effects.

Next, shall we use the admission-day state to select the primary diagnosis from stayprob, then allow secondary diagnoses to reflect conditions experienced throughout the stay? This gives the codebook a concrete role while preserving the main reason for admission after recovery.

### User | 01 Dec 2026, 10:44

yes

### Assistant - progress | 01 Dec 2026, 10:44

I’ll record that the primary diagnosis is sampled from the admission-day state, while secondary diagnoses can reflect the full stay.

### Assistant | 01 Dec 2026, 10:44

Updated specification.md (/Users/imbi/Documents/prompt_variante2/specification.md): sample one primary diagnosis from the admission-day state’s stayprob distribution; secondary diagnoses may reflect the full stay.

Next, should each diagnosis or OPS code appear at most once per stay, treating codes as present/absent rather than reproducing repeated coding entries? This would simplify code generation and co-occurrence calibration.

### User | 01 Dec 2026, 10:45

yes

### Assistant - progress | 01 Dec 2026, 10:45

I’ll record codes as present or absent per stay, without repeated entries.

### Assistant | 01 Dec 2026, 10:45

Recorded in specification.md (/Users/imbi/Documents/prompt_variante2/specification.md): each grouped diagnosis or OPS code appears at most once per stay.

Were the codebook’s mean_secondary_counts and mean_ops_counts calculated using distinct grouped codes per stay, or did they include repeated entries? This determines whether we can use those means directly as calibration targets.

### User | 01 Dec 2026, 10:45

They were calculated using distinct grouped codes per stay, without repeated entries.

### Assistant - progress | 01 Dec 2026, 10:45

I’ll record that the code-count means use distinct grouped codes and match the agreed simulation convention.

### Assistant | 01 Dec 2026, 10:45

Recorded in the specification and codebook metadata: both means use distinct grouped codes per stay, so they match the simulation’s counting convention.

Next, should procedure codes be generated conditional on the stay’s primary and secondary diagnoses, using ops_mapping, without additional direct effects of subgroup? Subgroup effects would still act indirectly through disease course and hospital events.

### User | 01 Dec 2026, 10:46

yes

### Assistant - progress | 01 Dec 2026, 10:46

I’ll record diagnosis-based procedure generation using ops_mapping, without direct subgroup effects.

### Assistant | 01 Dec 2026, 10:46

Updated specification.md (/Users/imbi/Documents/prompt_variante2/specification.md): generate OPS codes from primary and secondary diagnoses using ops_mapping, without direct subgroup effects.

Before defining the evaluation checks, one earlier question remains: should true simulated states be available only for evaluation, with model training using observed hospital data alone, or also be available as training labels? This determines whether the benchmark tests learning from hidden-state data or supervised prediction with known labels.

## User | 01 Dec 2026, 10:49

True simulated states should only be available for evaluation. Prediction m#odel training should use observed hospital data alone.

## Assistant - progress | 01 Dec 2026, 10:49

I’ll record that training uses observed hospital data only, with true states reserved for evaluation.

## Assistant | 01 Dec 2026, 10:49

Recorded in specification.md (/Users/imbi/Documents/prompt_variante2/specification.md): training uses observed hospital data alone; true states and subgroup labels are reserved for evaluation.

For question 8: feasibility and evaluation, I suggest evaluating predictions separately at 30, 90, and 365 days using:

- Multiclass Brier score: accuracy of the four predicted probabilities.
- Log loss: penalizes confident predictions of the wrong state.
- State-specific calibration: checks whether predicted probabilities agree with actual state frequencies.

These would use eligible patients alive at each horizon, including hidden outcomes after observation ends.

Shall we use these as the initial prediction-performance checks?

## User | 01 Dec 2026, 10:50

Is this necessary for synthetic data generation?

## Assistant | 01 Dec 2026, 10:50

No. Those metrics evaluate a prediction method after the synthetic data are generated. They are optional and can be deferred.

For synthetic data generation, the necessary checks are:

- Calibration: do simulated hospital records reproduce your cohort summaries, including readmissions, code patterns, lengths of stay, ICU use, and mortality?
- Internal consistency: no overlapping stays, ICU duration ≤ hospital duration, correct cohort selection, and no records after death.
- Usable evaluation truth: hidden states are stored separately and available at the requested horizons.

We can keep prediction-performance metrics outside the initial generation specification and focus question 8 on these checks.

## User | 01 Dec 2026, 13:00

Focus question 8 on generation specification

## Assistant - progress | 01 Dec 2026, 13:00

I’ll focus question 8 on calibration, consistency, and evaluation ground truth, and leave prediction-method scoring outside the initial generation scope.

## Assistant | 01 Dec 2026, 13:00

Updated question 8 in specification.md (/Users/imbi/Documents/prompt_variante2/specification.md) to cover:

- Agreement with your observed cohort summaries.
- Internal consistency and eligibility checks.
- Separate, correctly linked evaluation ground truth.
- Reproducibility and calibration across random seeds.

Prediction-method performance metrics are outside the initial scope.

Should all supplied summaries have equal calibration priority, or should readmissions, ICU use, mortality, and lengths of stay take priority over detailed code co-occurrence patterns?

## User | 01 Dec 2026, 13:04

Prioritize readmissions, ICU use, mortality, and lengths of stay over detailed code co-occurrence patterns.

## Assistant - progress | 01 Dec 2026, 13:04

I’ll record those outcomes as the higher-priority calibration targets, with detailed code co-occurrence as a secondary target.

## Assistant | 01 Dec 2026, 13:04

Updated specification.md (/Users/imbi/Documents/prompt_variante2/specification.md): readmissions, ICU use, mortality, and lengths of stay take priority over detailed code co-occurrence.

Moving to question 9: complexity, shall we keep the initial model limited to the agreed components and add complexity only when calibration reveals a meaningful mismatch that the existing parameters cannot resolve?

## User | 01 Dec 2026, 13:07

Yes, keep the initial model simple and add complexity only if calibration shows a meaningful mismatch that the existing parameters cannot resolve.

## Assistant - progress | 01 Dec 2026, 13:07

I’ll record that complexity rule in question 9, then continue with the remaining generation choices.

## Assistant | 01 Dec 2026, 13:07

Updated question 9 in specification.md (/Users/imbi/Documents/prompt_variante2/specification.md): add complexity only when existing parameters cannot resolve a meaningful calibration mismatch.

All nine framework topics are now covered, though some generation details remain.

Next, how closely should the high-priority summaries match? As initial, configurable tolerances, I suggest:

- Readmission, ICU-use, and mortality proportions: within 3 percentage points.
- Mean and median hospital/ICU lengths of stay: within 10%.

These would assess averages across simulation runs, with variability reported separately. Shall we use these starting tolerances?

## User | 01 Dec 2026, 13:09

- Readmission, ICU-use, and mortality proportions: within 10 percentage points.
- Mean and median hospital/ICU lengths of stay: within 20%.

## Assistant - progress | 01 Dec 2026, 13:09

I’ll record your tolerances: 10 percentage points for the proportions and 20% relative error for mean and median lengths of stay.

## Assistant | 01 Dec 2026, 13:09

Recorded in specification.md (/Users/imbi/Documents/prompt_variante2/specification.md):

- Readmission, ICU-use, and mortality proportions: ±10 percentage points.
- Mean and median hospital/ICU lengths of stay: ±20% relative error.

Each target will be checked separately across validation runs.

Shall we use 10 independently seeded simulation runs for the initial calibration validation? Each would contain 2,243 included patients by default.

## User | 01 Dec 2026, 13:10

Do you think 10 is sufficient?

## Assistant | 01 Dec 2026, 13:10

Ten runs are a reasonable starting point, given your fairly broad tolerances, but they are not a guarantee of stable results.

I recommend starting with 10 independent validation runs and increasing to 30 if:

- A high-priority target is close to its acceptance boundary.
- Results vary enough between runs that the pass/fail conclusion is uncertain.

Validation should use fresh random seeds that were not used to tune parameters.

Shall we record this adaptive approach?

## User | 01 Dec 2026, 13:11

Lets start with this.

## Assistant - progress | 01 Dec 2026, 13:11

I’ll record 10 validation runs initially, increasing to 30 when variability makes the calibration conclusion uncertain, using fresh seeds separate from parameter tuning.

## Assistant | 01 Dec 2026, 13:11

Recorded in specification.md (/Users/imbi/Documents/prompt_variante2/specification.md): start with 10 independent validation runs, increase to 30 when needed, and use fresh seeds separate from calibration.

Next, shall we produce separate output files for hospital stays, linked diagnosis/procedure codes, and evaluation ground truth? This would keep the observed training data clearly separated from hidden states and subgroup labels.

## User | 01 Dec 2026, 13:15

Create one dataset that includes hospital stays, with all its observed variables, and the corresponding admission hidden state and subgroup membership. Also save a json file with a patients hidden disease trajectory as ground truth evaluation. Is it clear? do you understand what i mean or would you propose something else?

## Assistant | 01 Dec 2026, 13:15

Yes, that’s clear. I suggest:

- One CSV, one row per observed completed stay, containing patient/stay IDs, all observed variables, diagnosis and OPS code collections, plus admission_hidden_state and hidden_subgroup.
- One JSON containing every patient’s ground-truth trajectory, including daily states, subgroup, hospital events, and any in-hospital death. It continues beyond observation cutoffs through the required evaluation horizons.

Because the CSV includes hidden information, its two hidden columns must be explicitly excluded from training and prediction inputs. This revises our earlier file-separation plan while preserving your rule that ground truth is evaluation-only.

I interpret “a patient’s trajectory” as all patients’ trajectories in one JSON file. Is that what you intend?

## User | 01 Dec 2026, 13:16

What do you mean with hospital events in the JSON file? I just mean the generated hidden state sequence per patient. for the JSON file.

## Assistant | 01 Dec 2026, 13:16

By hospital events, I meant admissions, discharges, ICU use, and deaths. Those do not need to be in the JSON.

Your intended output is clear:

- CSV: one row per observed completed stay, with all observed variables, admission hidden state, and fixed subgroup membership.
- JSON: only the generated hidden-state sequence for each patient, indexed by date, continuing through the evaluation horizons and stopping at simulated death.

The CSV’s hidden-state and subgroup columns must be excluded from prediction-model training.

## User | 01 Dec 2026, 13:16

Yes, that's what I mean. Update specification.md with this output structure and continue with the next question.

## Assistant - progress | 01 Dec 2026, 13:16

I’ll update the specification with the stay-level CSV and state-sequence-only JSON, then continue with the next unresolved detail.

## Assistant | 01 Dec 2026, 13:16

Updated specification.md (/Users/imbi/Documents/prompt_variante2/specification.md) with:

- One CSV: one row per completed observed stay, all observed variables, code collections, admission hidden state, and subgroup.
- One JSON: date-indexed hidden-state sequences per patient, without hospital events.

The CSV’s hidden columns remain evaluation-only.

Next, should a patient discharged on a given day become eligible for readmission starting the following day? This is the simplest convention for the daily simulation and excludes same-day readmissions.

## User | 01 Dec 2026, 13:17

yes

## Assistant - progress | 01 Dec 2026, 13:17

I’ll record that readmission eligibility starts on the day after a live discharge.

## Assistant | 01 Dec 2026, 13:17

Updated specification.md (/Users/imbi/Documents/prompt_variante2/specification.md): readmission eligibility begins the following calendar day; no same-day readmissions.

Next, should 1 March 2024 be included as a full observation day, or be the cutoff at its start? The R code provided earlier used the start of 1 March as the cutoff, excluding stays completed on that date.

## User | 01 Dec 2026, 13:17

Use the start of 1 March 2024 as the cutoff, consistent with the R code.

## Assistant - progress | 01 Dec 2026, 13:17

I’ll record the study window as ending at 00:00 on 1 March 2024, excluding stays completed at or after that cutoff.

## Assistant | 01 Dec 2026, 13:17

Recorded in specification.md (/Users/imbi/Documents/prompt_variante2/specification.md): the observation window ends exclusively at 00:00 on 1 March 2024, consistent with the R code.

Next, should age at first admission and sex be generated independently of each other, using your supplied overall distributions? This avoids adding an age–sex relationship that the current summaries do not describe.

### User | 01 Dec 2026, 13:17

yes

### Assistant - progress | 01 Dec 2026, 13:17

I’ll record independent generation of age at first admission and sex.

### Assistant | 01 Dec 2026, 13:17

Updated specification.md (/Users/imbi/Documents/prompt_variante2/specification.md): age at first admission and sex will be generated independently.

Next, should initial admission-state proportions also be calibrated, rather than assuming equal proportions across the four states? These describe the hidden state at each patient’s first recorded admission.

### User | 01 Dec 2026, 13:18

yes

### Assistant - progress | 01 Dec 2026, 13:18

I’ll record the initial admission-state proportions as calibration parameters.

### Assistant | 01 Dec 2026, 13:18

Updated specification.md (/Users/imbi/Documents/prompt_variante2/specification.md): initial admission-state proportions will be calibrated.

For simplicity, should these initial proportions be shared across all five subgroups? Subgroup-specific transition dynamics would begin operating from that initial state onward.

### User | 01 Dec 2026, 13:19

yes

### Assistant - progress | 01 Dec 2026, 13:19

I’ll record one shared initial admission-state distribution across all five subgroups.

### Assistant | 01 Dec 2026, 13:19

Updated specification.md (/Users/imbi/Documents/prompt_variante2/specification.md): all five subgroups share one calibrated initial admission-state distribution.

Next, shall we use right-skewed distributions, such as log-normal distributions, for hospital length of stay and positive ICU durations? Zero ICU time would remain a separate “no ICU use” outcome. Their parameters would be calibrated to your summaries.

### User | 01 Dec 2026, 13:19

yes

### Assistant - progress | 01 Dec 2026, 13:19

I’ll record log-normal duration distributions, with zero ICU time represented separately.

### Assistant | 01 Dec 2026, 13:19

Updated specification.md (/Users/imbi/Documents/prompt_variante2/specification.md): use log-normal distributions initially for hospital LOS and positive ICU durations, calibrated to the observed summaries.

Next, should ICU duration be capped at the actual hospital length of stay, including when death shortens the stay? This ensures ICU time never exceeds total stay time.

### User | 01 Dec 2026, 13:19

yes

### Assistant - progress | 01 Dec 2026, 13:19

I’ll record that ICU duration is capped at the actual hospital length of stay, including stays shortened by death.

### Assistant | 01 Dec 2026, 13:19

Updated specification.md (/Users/imbi/Documents/prompt_variante2/specification.md): ICU duration is capped at actual hospital LOS, including stays shortened by death. Calibration will use the capped durations.

Next, should the hidden trajectory record each day’s state at the start of the day, with a state on the death date representing the patient’s last living state and no entries afterward? This gives the JSON a consistent daily indexing convention.

### User | 01 Dec 2026, 13:20

yes

### Assistant - progress | 01 Dec 2026, 13:20

I’ll record start-of-day state indexing and end each trajectory with the last living state on the death date.

### Assistant | 01 Dec 2026, 13:20

Updated specification.md (/Users/imbi/Documents/prompt_variante2/specification.md): trajectories use start-of-day states, include the last living state on the death date, and contain no later entries.

Next, should all codes in your supplied codebook be eligible for generation, or do you want to select a smaller subset from it? Earlier we agreed on selected codes; this clarifies whether the codebook already represents that selection.

### User | 01 Dec 2026, 13:20

Use all codes in the supplied codebook. It already represents the selected set.

### Assistant - progress | 01 Dec 2026, 13:20

I’ll record the supplied codebook as the complete selected code set for the initial simulation.

### Assistant | 01 Dec 2026, 13:20

Updated specification.md (/Users/imbi/Documents/prompt_variante2/specification.md): use the full supplied codebook as the selected code set, preserving each code’s documented role.

Next, should daily in-hospital death risk depend on the current day’s clinical state and subgroup, without an additional effect of previous states during that stay? Earlier severe states would still increase cumulative risk through the days spent in them.

### User | 01 Dec 2026, 13:22

ok

### Assistant - progress | 01 Dec 2026, 13:22

I’ll record daily in-hospital mortality risk as depending on the current state and fixed subgroup, without an additional history effect.

### Assistant | 01 Dec 2026, 13:22

Recorded in specification.md (/Users/imbi/Documents/prompt_variante2/specification.md): daily in-hospital mortality risk depends only on current state and subgroup.

Should ICU initiation follow the same simple rule: each day in hospital, a patient not yet using ICU has a state- and subgroup-specific chance of starting ICU, with at most one ICU episode per stay?

### User | 01 Dec 2026, 13:22

i dont understand that. explain

### Assistant | 01 Dec 2026, 13:22

I mean: during each hospital stay, we check once per day whether the patient starts needing ICU care. That chance depends on their disease state that day and their fixed subgroup.

For example, someone could be admitted without ICU care, worsen on day 3, and then start ICU care. We would sample an ICU duration and limit it to the time remaining in the hospital stay.

“At most one ICU episode” means we would not simulate leaving ICU and returning to ICU during the same stay. Your output would still contain only total ICU minutes.

Would you prefer this daily approach, or the simpler option of deciding once at admission whether the stay includes ICU use?

### User | 01 Dec 2026, 13:23

For simplicity, decide once at admission whether the stay includes ICU use.

### Assistant - progress | 01 Dec 2026, 13:23

I’ll record ICU use as a one-time decision at admission, based on admission state and subgroup, and revise the earlier daily-course wording.

### Assistant | 01 Dec 2026, 13:23

Updated specification.md (/Users/imbi/Documents/prompt_variante2/specification.md): decide ICU use once at admission, based on admission state and subgroup. Later state changes do not trigger ICU use in the initial model.

Next, should positive ICU duration depend only on admission state, with the same duration distribution across subgroups? Subgroups would still affect the probability of ICU use.

### User | 01 Dec 2026, 13:24

yes

### Assistant - progress | 01 Dec 2026, 13:24

I’ll record admission-state-specific ICU duration distributions shared across subgroups.

### Assistant | 01 Dec 2026, 13:24

Updated specification.md (/Users/imbi/Documents/prompt_variante2/specification.md): positive ICU durations depend only on admission state, with distributions shared across subgroups.

Next, should admission, ICU-use, and mortality probabilities each use a shared state-specific baseline plus subgroup modifiers, rather than independently calibrating every state–subgroup combination? This would follow the simpler approach already chosen for disease transitions.

### User | 01 Dec 2026, 13:27

Yes, use shared state-specific baselines plus subgroup modifiers for admission, ICU use, and mortality.

### Assistant - progress | 01 Dec 2026, 13:27

I’ll record shared state-specific baselines with subgroup modifiers for admission, ICU use, and mortality.

## Assistant | 01 Dec 2026, 13:27

Updated specification.md (/Users/imbi/Documents/prompt_variante2/specification.md): admission, ICU use, and mortality will each use shared state-specific baselines with subgroup modifiers.

One coding detail remains: your secondary-diagnosis templates depend on the primary diagnosis. Should we initially use those templates alone, or also adjust secondary-diagnosis probabilities when the patient’s state changes during the stay? Templates alone are simpler; the latter preserves your earlier preference that secondary diagnoses reflect the full stay.

## User | 01 Dec 2026, 13:29

For simplicity, use the secondary-diagnosis templates alone in the initial simulation.

Can you elaborate, how admission ICU use and mortality are used in the synthetic data generation? I thought that for each patient, a disease trajectory is simulated. Based on these states admission is triggered or not, if this is triggered it checks whether ICU use or mortality is triggered? Do i understand it correctly

## Assistant - progress | 01 Dec 2026, 13:29

I’ll record template-only secondary diagnoses and explain how the hidden trajectory drives admissions, ICU use, and mortality.

## Assistant | 01 Dec 2026, 13:29

Yes, you understand it correctly. The distinction is that ICU use is checked once at admission, while mortality is checked each day during the stay.

For each patient:

1. Assign a fixed hidden subgroup and initial state. The disease state then evolves daily using the subgroup-specific transition probabilities.

2. While outside hospital, check for admission each day. Admission probability depends on that day’s hidden state and the patient’s subgroup. An exacerbation therefore increases admission risk but does not automatically cause admission.

3. When admission occurs:
- Sample planned length of stay from the admission-state-specific distribution.
- Decide once whether the stay includes ICU use, using admission state and subgroup.
- If ICU use occurs, sample its duration.
- Sample the primary diagnosis from admission state, then secondary diagnoses from its templates and procedures from the diagnoses.

4. During the stay, the disease continues evolving. Each day, check for in-hospital death using the current state and subgroup. Death ends the stay and trajectory. Otherwise, discharge occurs when the sampled stay duration ends. Recorded ICU time cannot exceed actual stay duration.

5. After live discharge, repeat, allowing readmission from the following day.

The first recorded admission is initialized directly because that is where we start observing each patient.

You can think of the hidden trajectory as the underlying process, with hospital events generated from it. In practice, generating them together day by day makes it straightforward to stop at death. Admissions and ICU use do not themselves change disease transitions, consistent with omitting explicit treatment effects.

I also updated specification.md (/Users/imbi/Documents/prompt_variante2/specification.md): secondary diagnoses use the templates alone, without adjustments for later state changes.

## User | 01 Dec 2026, 13:31

Ok do you have any open question?

### Assistant - progress | 01 Dec 2026, 13:31

I’ll check the specification for unresolved choices and separate those needing your input from technical defaults I can document.

### Assistant | 01 Dec 2026, 13:31

No further essential questions about the cohort definition or output structure. The main generation decisions are covered.

Two areas remain:

- Clinical plausibility bounds: do you have rough expectations for how long stable/exacerbated COPD and low/elevated cardiovascular severity typically persist? These could constrain calibration. If not, we can use configurable exploratory bounds and report the uncertainty.
- Technical implementation choices: combining code probabilities, parameter initialization, calibration weights, and partial-day event timing. I can choose and document consistent defaults for these.

The specification also needs a cleanup pass to remove outdated “pending” statements and superseded wording. The only remaining clinical question is whether you have those rough state-duration expectations.

### User | 01 Dec 2026, 13:32

No i have no expectations

### Assistant - progress | 01 Dec 2026, 13:32

I’ll record that no expert state-duration expectations are available and leave duration-related bounds as configurable calibration assumptions. I’ll also remove outdated “pending” statements so the specification reflects our decisions consistently.

### Assistant | 01 Dec 2026, 13:32

Recorded in specification.md (/Users/imbi/Documents/prompt_variante2/specification.md): no expert state-duration expectations are available. Transition bounds will be documented as exploratory assumptions and checked through sensitivity analyses.

I also cleaned up outdated pending statements. No further clinical questions are needed before implementation. Remaining technical choices can use documented, configurable defaults.

syntheticcohort.py is unchanged.

### User | 01 Dec 2026, 14:39

Can you add in the specification document, that it should write the final calibrated CSV with the observed data and the JSON file with the hidden state sequence. Do you get what i mean.

### Assistant - progress | 01 Dec 2026, 14:39

I’ll make explicit that the CSV and trajectory JSON must come from the same final simulation run using the calibrated parameters.

### Assistant | 01 Dec 2026, 14:39

Yes. Updated specification.md (/Users/imbi/Documents/prompt_variante2/specification.md) to require writing:

- The final calibrated CSV with observed stay data and the requested hidden-state/subgroup columns.
- The corresponding JSON with each patient’s hidden-state sequence.

Both files must come from the same final simulation run using the calibrated parameters—not intermediate calibration runs.



\startsupplement{S3}{S3}\layoutcode\codelayout\lstset{style=pycode}

\suppmaketitle{Supplement 3: \\ Synthetic Cohort Code Template}{Model reference and source listing for \code{syntheticcohort.py}}

\begin{suppabstract}
\noindent
\code{syntheticcohort.py} is the code template of the agentic workflow: a single-file,
standard-library-only generator of synthetic longitudinal patient data. A cohort is described by a discrete-time
Markov process over a small state space, together with observation triggers
(scheduled visits and state-dependent admissions), measurement instruments, and
interventions that temporarily replace the transition process. This document
specifies the model formally, tabulates the default parameterization, and
reproduces the complete source in code notation.
\end{suppabstract}

\section{Scope and interface} 

The generator has a deliberately narrow command-line contract, which the source
marks as fixed:

\begin{center}
\begin{tabular}{@{}ll@{}}
\toprule
Stream & Content \\
\midrule
stdout & the generated dataset as CSV, one row per follow-up record \\
stderr & human-readable run summary (counts, stay statistics) \\
\bottomrule
\end{tabular}
\end{center}

\noindent
A run is therefore invoked as

\begin{lstlisting}[language=bash,numbers=none,backgroundcolor=\color{codebg}]
python3 syntheticcohort.py > cohort.csv 2> run.log
\end{lstlisting}

\noindent
The CSV header is the union of all record keys in first-seen order; every cell is
quoted, booleans are written as \code{true}/\code{false}, and nested structures
(treatment lists, dictionaries) are serialised as compact JSON inside the quoted
cell. Because rows are emitted per measurement rather than per day, the dataset is
sparse in time: a patient contributes a \code{Baseline} row at $t=0$ plus one row
for each triggered admission.

\section{Formal model}

\subsection{Time, states and the cohort}

Time is discrete and measured in days, $t = 0,1,\dots,T$ with the default horizon
$T = 720$. The state space is
\[
S=\{\Sstable,\Sinter,\Sprog\}=\{0,1,2\},
\]
ordered from best to worst. A cohort of $N=100$ patients is generated
independently; patient $i$ receives an age
\[
a_i=\operatorname{round}\bigl(U(18,85)\bigr),
\]
a transition group $g_i\sim\mathrm{Categorical}(\pi)$ with
$\pi=(0.5,0.5)$ over \{\code{baseline\_a}, \code{baseline\_b}\}, and a start
state $s_{i,0}\sim\mathrm{Categorical}(\rho)$ with $\rho=(0.8,0.2)$.

\subsection{State process}

Each group $g$ is a row-stochastic matrix $P^{(g)}\in[0,1]^{3\times3}$ whose
off-diagonal entries are set explicitly and whose diagonal is the complement,
\[
p^{(g)}_{ii} \;=\; 1-\sum_{j\neq i} p^{(g)}_{ij},
\]
so that every row sums to one. Conditional on the current state, the next state is
drawn by inverse-transform sampling,
\[
s_{t+1} \;=\; \min\Bigl\{\, j \;:\; u \le \textstyle\sum_{k=0}^{j} p^{(g)}_{s_t k} \Bigr\},
\qquad u\sim U(0,1).
\]
If a treatment override is active at time $t$, the group $g$ in the formula above is
replaced by the override's transition group; otherwise the patient's baseline group is
used.

\subsection{Admissions and stays}

Admissions are state-triggered. For a patient in state $s$ at day $t$, an admission
occurs with probability $\lambda_s$; conditional on admission, the length of stay is
\[
D_s =
\begin{cases}
2, & s=\Sstable,\\
\lfloor 2 + u\,(10-2)\rceil, & s=\Sinter,\ u\sim U(0,1),\\
\lfloor 5 + u\,(20-5)\rceil, & s=\Sprog.
\end{cases}
\]
The stay indicator is then set for $t,\dots,t+D_s-1$, i.e.\ $D_s$ consecutive days
starting on the admission day. The admission day itself is the observation day: the
measurement panel is evaluated at $t$, and the record carries \code{stay = true}.

\subsection{Interventions}

A post-stay intervention is evaluated at the admission day. Given the state $s_t$,
treatment is applied with probability $\kappa_{s_t}$ and installs a transition override
on the window $[\,\tau,\ \tau+E\,]$, where $\tau$ is the stay start and
\[
E=\begin{cases}
\tau + D_s, & \text{duration pinned to the stay},\\
\infty, & \text{no end time}.
\end{cases}
\]
Overrides are stored in a stack and the most recent matching window wins, so a later
admission supersedes an earlier one. While an override is active the patient's
\code{group} field in the output reports the override's model identifier rather than the
baseline group.

\subsection{Measurement instruments}

A panel maps each instrument label to a scalar value. The default instruments are
Gaussian,
\[
X_t \;=\; \mu_{s_t} + \sigma_{s_t} Z, \qquad Z\sim N(0,1),
\]
evaluated at the observation day. Two further instruments are provided but unused by
the default specification: an incremental instrument,
\[
X_t \;=\; X_0 + \sum_{k=1}^{t} \delta_{s_k},
\]
and an age-adjusted instrument, $X_t = f(t) + h(a_i)$, which shifts a measurement by
the patient's index age.

\section{Default parameterization}

\begin{table}[htbp]
\centering
\small
\begin{tabular}{@{}lll@{}}
\toprule
Parameter & Value & Meaning \\
\midrule
\code{npat} & 100 & cohort size \\
\code{age\_range} & $(18,85)$ & index-age support, uniform \\
\code{DEFAULT\_FOLLOWUP\_HORIZON\_DAYS} & 720 & simulated days per patient \\
\code{start\_states} & $\{0,1\}$ & admissible start states \\
\code{start\_state\_weights} & $(0.8,0.2)$ & start-state mixture \\
\code{group\_weights} & $(0.5,0.5)$ & baseline group mixture \\
\bottomrule
\end{tabular}
\caption{Population parameters.}
\end{table}

\begin{table}[htbp]
\centering
\small
\setlength{\tabcolsep}{4pt}
\begin{tabular}{@{}l r@{}l r@{}l r@{}l r@{}l r@{}l r@{}l r@{}l@{}}
\toprule
Group  & \multicolumn{2}{c}{$p_{01}$} & \multicolumn{2}{c}{$p_{02}$} & \multicolumn{2}{c}{$p_{10}$} & \multicolumn{2}{c}{$p_{12}$} & \multicolumn{2}{c}{$p_{20}$} & \multicolumn{2}{c}{$p_{21}$} & \multicolumn{2}{c}{$p_{00}$ / $p_{11}$ / $p_{22}$} \\
\midrule
\code{baseline\_a}  & 0. & 099 & 0. & 0001 & 0. & 099 & 0. & 001 & 0. & 0 & 0. & 0 & 0. & 9009 / 0.9 / 1.0 \\
\code{baseline\_b}  & 0. & 010 & 0. & 0001 & 0. & 099 & 0. & 001 & 0. & 0 & 0. & 0 & 0. & 9899 / 0.9 / 1.0 \\
\code{treatment}  & 0. & 030 & 0. & 00005 & 0. & 150 & 0. & 0005 & 0. & 020 & 0. & 050 & 0. & 96995 / 0.8495 / 0.93 \\
\bottomrule
\end{tabular}
\caption{Transition probabilities. The diagonal is not specified directly; it is
the complement of the off-diagonal mass in each row. Indices are state numbers.}
\end{table}

\begin{table}[htbp]
\centering
\small
\begin{tabular}{@{}lccc@{}}
\toprule
Instrument & \Sstable & \Sinter & \Sprog \\
\midrule
\code{BMI} & $N(22,1^2)$ & $N(19,1^2)$ & $N(20,1^2)$ \\
\code{marker1} & $N(10,2^2)$ & $N(8,2^2)$ & $N(6,2^2)$ \\
\bottomrule
\end{tabular}
\caption{Default measurement panel: state-conditional Gaussian parameters $(\mu_s,\sigma_s)$.}
\end{table}

\begin{table}[htbp]
\centering
\small
\begin{tabular}{@{}l r@{}l r@{}l r@{}l@{}}
\toprule
Quantity  & \multicolumn{2}{c}{\Sstable} & \multicolumn{2}{c}{\Sinter} & \multicolumn{2}{c}{\Sprog} \\
\midrule
Admission hazard $\lambda_s$  & 0. & 0001 & 0. & 001 & 0. & 01 \\
Stay length $D_s$  & 2 &  & \multicolumn{2}{c}{$2$--$10$} & \multicolumn{2}{c}{$5$--$20$} \\
Post-stay treatment $\kappa_s$  & 0. & 05 & 0. & 10 & 0. & 20 \\
Treatment end  & \multicolumn{2}{c}{pinned to stay} & \multicolumn{2}{c}{pinned to stay} & \multicolumn{2}{c}{open-ended} \\
Treatment code & \multicolumn{3}{c}{\code{TRT-POST}} \\
\bottomrule
\end{tabular}
\caption{Admission and intervention specification. Ranges denote an integer
uniform draw on the closed interval.}
\end{table}

\section{Run summary and derived statistics}

After simulation, the program reports cohort size, number of follow-up records,
and stay statistics. For patient $i$ let
\[
\text{stayDays}_i=\sum_{t}\mathbf{1}\{\text{stay}_{i,t}\},
\qquad
\text{stayEpisodes}_i=\#\{\text{maximal runs of consecutive stay days}\},
\]
and the reported means are the arithmetic averages of these quantities over the
cohort. The stay summary is computed over the full daily history, so it counts days
that never appear as CSV rows.

\section{Extension points}

The source is organized so that the cohort description can be replaced without
touching the framework:

\begin{itemize}
\item \code{define\_population} --- size, age range, baseline group mix, start states;
\item \code{define\_transition\_groups} --- states and transition matrices;
\item \code{define\_measurements} --- biomarker and clinical panels;
\item \code{define\_followups} --- visits, admissions, stays, and treatments.
\end{itemize}

\noindent
New instruments subclass \code{MeasurementInstrument} or compose a
\code{MeasurementPanel}. New event logic subclasses \code{ObservationTrigger}.
Output columns are assembled in \code{Patient.to\_records}. The framework
classes and the CSV/logging contract are intended to remain stable.

\clearpage
\section{Complete source listing}

The following is the exact contents of \code{syntheticcohort.py}, reproduced in code
notation with line numbers for reference.

\begin{lstlisting}[style=pycode]
#!/usr/bin/env python3
"""
Synthetic cohort simulation template.

Agent instructions:
- Preserve the framework classes and CSV/logging behavior unless explicitly asked to refactor them.
- Modify cohort behavior primarily in the "Cohort specification" section.
- Add new measurement instruments by subclassing MeasurementInstrument or composing MeasurementPanel.
- Add new follow-up/event logic by subclassing ObservationTrigger or editing define_followups().
- Keep CLI behavior: summary logs go to stderr; generated dataset CSV goes to stdout.
- Avoid adding non-standard-library dependencies unless explicitly requested.
"""

import json
import random
import sys


# ============================================================
# Output contract. Do not change unless requested.
# ============================================================

def log(msg):
    print(msg, file=sys.stderr)


def csv_escape(value):
    if value is None:
        return ""
    if isinstance(value, (dict, list)):
        text = json.dumps(value, separators=(",", ":"))
    elif isinstance(value, bool):
        text = "true" if value else "false"
    else:
        text = str(value)
    return f'"{text.replace(chr(34), chr(34) + chr(34))}"'


def records_to_csv(records):
    if not records:
        return ""

    headers = []
    seen = set()
    for record in records:
        for key in record:
            if key not in seen:
                seen.add(key)
                headers.append(key)

    lines = [",".join(csv_escape(header) for header in headers)]
    for record in records:
        lines.append(",".join(csv_escape(record.get(header)) for header in headers))
    return "\n".join(lines)


# ============================================================
# Stable simulation framework. Prefer not to edit below.
# ============================================================

def cumsum(values):
    total = 0
    result = []
    for value in values:
        total += value
        result.append(total)
    return result


def sample_index_from_cumulative(cumweights):
    rsample = random.random()
    for index, weight in enumerate(cumweights[:-1]):
        if rsample <= weight:
            return index
    return len(cumweights) - 1


def sample_weighted(items, weights):
    return items[sample_index_from_cumulative(cumsum(weights))]


def summarize_stays(patients):
    summaries = []
    for patient in patients:
        stay_days = sum(1 for value in patient.stay_history if value)
        stay_episodes = 0
        in_stay = False
        for value in patient.stay_history:
            if value and not in_stay:
                stay_episodes += 1
                in_stay = True
            elif not value and in_stay:
                in_stay = False
        summaries.append({"PID": patient.id, "stayDays": stay_days, "stayEpisodes": stay_episodes})

    totals = {
        "totalStayDays": sum(summary["stayDays"] for summary in summaries),
        "totalStayEpisodes": sum(summary["stayEpisodes"] for summary in summaries),
    }
    return {
        "perPatient": summaries,
        "totals": totals,
        "avgStayDays": totals["totalStayDays"] / len(summaries) if summaries else 0,
        "avgStayEpisodes": totals["totalStayEpisodes"] / len(summaries) if summaries else 0,
    }


class StateTransitionModel:
    idcounter = 1

    def __init__(self, nstates):
        self.nstates = nstates
        self.transition_probabilities = []
        self.cumulative_transition_probabilities = []
        self.id = StateTransitionModel.idcounter
        StateTransitionModel.idcounter += 1

        for i in range(nstates):
            row = [1.0 if j == i else 0 for j in range(nstates)]
            self.transition_probabilities.append(row)
            self.cumulative_transition_probabilities.append(cumsum(row))

    def set_trans_prob(self, curstate, nextstate, prob):
        if curstate == nextstate:
            raise ValueError("Probabilities for staying in state are calculated automatically.")

        probdelta = prob - self.transition_probabilities[curstate][nextstate]
        self.transition_probabilities[curstate][nextstate] += probdelta
        self.transition_probabilities[curstate][curstate] -= probdelta
        self.cumulative_transition_probabilities[curstate] = cumsum(self.transition_probabilities[curstate])
        return self

    def next_state(self, curstate):
        return sample_index_from_cumulative(self.cumulative_transition_probabilities[curstate])


class Patient:
    idcounter = 1

    def __init__(
        self,
        transitions=None,
        startstate=0,
        followups=None,
        measurements=None,
        treatments=None,
        age=18,
    ):
        if transitions is None:
            raise ValueError("Transitions need to be specified for a patient.")

        self.transitions = transitions
        self.base_transitions = transitions
        self.state_history = [startstate]
        self.followups = followups or []
        self.measurements = measurements or []
        self.treatments = treatments or []
        self.id = Patient.idcounter
        Patient.idcounter += 1
        self.stay_history = []
        self.age = age
        self.scheduled_state_overrides = {}
        self.transition_overrides = []

        self.run_followups_at_time()

    def record_measurement(self, label, time, values):
        self.measurements.append({"followup": label, "time": time, "values": values})

    def run_followups_at_time(self):
        state_history = self.state_history
        curtime = len(state_history) - 1
        for curfollowup in self.followups:
            curflabel, curvalues, treatment, meta = curfollowup.perform(self, curtime)
            if not curflabel:
                continue

            self.record_measurement(curflabel, curtime, curvalues)
            if not treatment:
                continue

            result = treatment.apply(self, curtime, meta)
            if not result:
                continue

            curlabel, curcodes, newstates, newpatgroup, record_time, effect_time, treatment_end_time = result
            ttime = curtime if record_time is None else record_time
            self.treatments.append({
                "treatment": curlabel,
                "time": ttime,
                "codes": curcodes,
                "effectTime": effect_time,
                "endTime": treatment_end_time,
                "transitionGroup": newpatgroup.id if newpatgroup else None,
            })
            if newstates:
                state_history.extend(newstates)
            if newpatgroup:
                self.add_transition_override(ttime, treatment_end_time, newpatgroup)

    def advance_state(self, state=None):
        curstate = state
        state_history = self.state_history
        if curstate is None:
            next_time = len(state_history)
            if next_time in self.scheduled_state_overrides:
                curstate = self.scheduled_state_overrides.pop(next_time)
            else:
                active_transitions = self.get_transitions_at(next_time)
                curstate = active_transitions.next_state(state_history[-1])

        state_history.append(curstate)
        self.run_followups_at_time()
        return state_history[-1]

    def get_state(self, time):
        state_history = self.state_history
        while len(state_history) < time + 1:
            self.advance_state()
        return state_history[time]

    def add_stay(self, start, end):
        stay_history = self.stay_history
        if len(stay_history) < start:
            stay_history.extend([False] * (start - len(stay_history)))

        for pos in range(start, end + 1):
            if len(stay_history) < pos + 1:
                stay_history.append(True)
            else:
                stay_history[pos] = True

    def get_stay(self, time):
        stay_history = self.stay_history
        if len(stay_history) < time + 1:
            stay_history.extend([False] * (time + 1 - len(stay_history)))
        return stay_history[time]

    def schedule_state_change(self, time, state):
        if time in self.scheduled_state_overrides and self.scheduled_state_overrides[time] != state:
            raise ValueError(f"Conflicting scheduled state changes at time {time}.")
        self.scheduled_state_overrides[time] = state

    def add_transition_override(self, start_time, end_time, transition_group):
        self.transition_overrides.append({
            "startTime": start_time,
            "endTime": end_time,
            "transitionGroup": transition_group,
        })

    def get_transitions_at(self, time):
        for override in reversed(self.transition_overrides):
            end_time = override["endTime"]
            if time >= override["startTime"] and (end_time is None or time <= end_time):
                return override["transitionGroup"]
        return self.base_transitions

    def get_index_age(self):
        return self.age

    def to_records(self, time):
        self.get_state(time)
        desc = []
        treatments_by_time = {}

        for treatment in self.treatments:
            treatments_by_time.setdefault(treatment["time"], []).append(treatment)

        for curmeasurement in self.measurements:
            curtime = curmeasurement["time"]
            state = self.get_state(curtime)
            curdesc = {
                "PID": self.id,
                "group": self.get_transitions_at(curtime).id,
                "followup": curmeasurement["followup"],
                "time": curtime,
                "state": state,
                "stay": self.get_stay(curtime),
            }
            curdesc.update(curmeasurement["values"])
            curdesc["treatments"] = [
                {
                    "label": treatment["treatment"],
                    "codes": treatment["codes"],
                    "effectTime": treatment["effectTime"],
                    "endTime": treatment["endTime"],
                    "transitionGroup": treatment["transitionGroup"],
                }
                for treatment in treatments_by_time.get(curtime, [])
            ]
            desc.append(curdesc)

        return desc


class Population:
    def __init__(self, npat, age_range, followups, groups, group_weights, start_states, start_state_weights):
        self.npat = npat
        self.age_range = age_range
        self.followups = followups
        self.groups = groups
        self.group_weights = group_weights
        self.start_states = start_states
        self.start_state_weights = start_state_weights

    def sample_age(self):
        min_age, max_age = self.age_range
        return round(random.random() * (max_age - min_age) + min_age)

    def normalize_weights(self, weights, count):
        if not weights:
            return [1 / count] * count
        if len(weights) != count:
            raise ValueError("Weights array length must match items length.")
        if any(weight < 0 for weight in weights):
            raise ValueError("Weights must be non-negative.")
        total = sum(weights)
        if total <= 0:
            raise ValueError("Weights must sum to a positive value.")
        return [weight / total for weight in weights]

    def generate(self):
        patients = []
        group_weights = self.normalize_weights(self.group_weights, len(self.groups))
        start_state_weights = self.normalize_weights(self.start_state_weights, len(self.start_states))

        for _ in range(self.npat):
            patients.append(Patient(
                transitions=sample_weighted(self.groups, group_weights),
                startstate=sample_weighted(self.start_states, start_state_weights),
                followups=self.followups,
                measurements=[],
                treatments=[],
                age=self.sample_age(),
            ))

        return patients


class Intervention:
    def __init__(self, label, probmap, codes=None):
        self.label = label
        self.probmap = probmap
        self.codes = codes

    def apply(self, patient, time, meta):
        return [self.label, None, None, None, None, None, None]


class PostStayIntervention(Intervention):
    def apply(self, patient, time, meta):
        if not meta or not meta.get("stay"):
            return None

        from_state = patient.get_state(time)
        curmap = self.probmap.get(from_state)
        if not curmap:
            return None

        stay_end_time = meta["stay"]["start"] + meta["stay"]["duration"]
        if random.random() > curmap["prob"]:
            return None

        treatment_end_time = None
        if curmap.get("duration") == "stay":
            treatment_end_time = stay_end_time

        return [
            self.label,
            self.codes,
            None,
            curmap.get("transitionGroup"),
            meta["stay"]["start"],
            None,
            treatment_end_time,
        ]


class ObservationTrigger:
    def __init__(self, label, instruments, treatment=None):
        self.label = label
        self.instruments = instruments
        self.treatment = treatment

    def triggered(self, patient, time):
        return False

    def perform(self, patient, time):
        if not self.triggered(patient, time):
            return [None, None, None, None]
        return [self.label, self.instruments.measure(patient, time), self.treatment, None]


class TimeTriggeredFollowUp(ObservationTrigger):
    def __init__(self, label, time, instruments, treatment=None):
        super().__init__(label, instruments, treatment)
        self.time = time

    def triggered(self, patient, time):
        return time == self.time


class StateTriggeredFollowUp(ObservationTrigger):
    def __init__(self, label, probmap, instruments, treatment=None):
        super().__init__(label, instruments, treatment)
        self.probmap = probmap

    def perform(self, patient, time):
        curstate = patient.get_state(time)
        curmap = self.probmap.get(curstate)
        if not curmap or random.random() > curmap["prob"]:
            return [None, None, None, None]

        meta = {}
        curstay = curmap.get("stay")
        if curstay:
            duration = curstay["duration"]
            if isinstance(duration, list) and len(duration) == 2:
                curstayduration = round(random.random() * (duration[1] - duration[0]) + duration[0])
            else:
                curstayduration = duration
            patient.add_stay(time, time + curstayduration - 1)
            meta["stay"] = {"start": time, "duration": curstayduration}

        return [self.label, self.instruments.measure(patient, time), self.treatment, meta]


class MeasurementInstrument:
    def __init__(self, label):
        self.label = label

    def generate(self, patient, time):
        return 0

    def measure(self, patient, time):
        return {"label": self.label, "value": self.generate(patient, time)}


class IncrementalInstrument(MeasurementInstrument):
    def __init__(self, label, instrument, incrmap):
        super().__init__(label)
        self.instrument = instrument
        self.incrmap = incrmap

    def generate(self, patient, time):
        value = self.instrument.generate(patient, 0)
        for curtime in range(1, time + 1):
            value += self.incrmap[patient.get_state(curtime)]
        return value


class AgeInstrument(MeasurementInstrument):
    def __init__(self, label, instrument, agefunc):
        super().__init__(label)
        self.instrument = instrument
        self.agefunc = agefunc

    def generate(self, patient, time):
        return self.instrument.generate(patient, time) + self.agefunc(patient.get_index_age())


class GaussianInstrument(MeasurementInstrument):
    def __init__(self, label, state_params):
        super().__init__(label)
        self.state_params = state_params

    def generate(self, patient, time):
        curstate = patient.get_state(time)
        params = self.state_params[curstate]
        return random.gauss(params["mean"], params["std"])


class MeasurementPanel:
    def __init__(self, instruments):
        self.instruments = instruments

    def measure(self, patient, time):
        values = {}
        for curinstrument in self.instruments:
            result = curinstrument.measure(patient, time)
            values[result["label"]] = result["value"]
        return values


# Example extension for agents adapting a cohort description:
#
# class BinaryRiskInstrument(MeasurementInstrument):
#     def __init__(self, label, probability_by_state):
#         super().__init__(label)
#         self.probability_by_state = probability_by_state
#
#     def generate(self, patient, time):
#         probability = self.probability_by_state[patient.get_state(time)]
#         return random.random() < probability


# ============================================================
# Cohort specification. Agents should edit this section.
# ============================================================
#
# When adapting to a cohort description:
# - population size, age range, and baseline state mix go in define_population()
# - disease states and transition probabilities go in define_transition_groups()
# - biomarkers and clinical measurements go in define_measurements()
# - admissions, visits, treatments, and interventions go in define_followups()
# - output fields are assembled in Patient.to_records()

DEFAULT_POPULATION_SIZE = 100
DEFAULT_AGE_RANGE = (18, 85)
DEFAULT_FOLLOWUP_HORIZON_DAYS = 720
DEFAULT_START_STATES = [0, 1]
DEFAULT_START_STATE_WEIGHTS = [0.8, 0.2]
DEFAULT_GROUP_WEIGHTS = [0.5, 0.5]

DEFAULT_STATE_COUNT = 3
STATE_STABLE = 0
STATE_INTERMEDIATE = 1
STATE_PROGRESSED = 2

DEFAULT_MEASUREMENT_PARAMS = {
    "BMI": {
        STATE_STABLE: {"mean": 22.0, "std": 1.0},
        STATE_INTERMEDIATE: {"mean": 19.0, "std": 1.0},
        STATE_PROGRESSED: {"mean": 20.0, "std": 1.0},
    },
    "marker1": {
        STATE_STABLE: {"mean": 10.0, "std": 2.0},
        STATE_INTERMEDIATE: {"mean": 8.0, "std": 2.0},
        STATE_PROGRESSED: {"mean": 6.0, "std": 2.0},
    },
}


def transition_model(rows):
    model = StateTransitionModel(DEFAULT_STATE_COUNT)
    for curstate, nextstate, prob in rows:
        model.set_trans_prob(curstate, nextstate, prob)
    return model


def define_transition_groups():
    transition_group_a = transition_model([
        (STATE_STABLE, STATE_INTERMEDIATE, 0.099),
        (STATE_STABLE, STATE_PROGRESSED, 0.0001),
        (STATE_INTERMEDIATE, STATE_STABLE, 0.099),
        (STATE_INTERMEDIATE, STATE_PROGRESSED, 0.001),
        (STATE_PROGRESSED, STATE_STABLE, 0.0),
        (STATE_PROGRESSED, STATE_INTERMEDIATE, 0.0),
    ])
    transition_group_b = transition_model([
        (STATE_STABLE, STATE_INTERMEDIATE, 0.010),
        (STATE_STABLE, STATE_PROGRESSED, 0.0001),
        (STATE_INTERMEDIATE, STATE_STABLE, 0.099),
        (STATE_INTERMEDIATE, STATE_PROGRESSED, 0.001),
        (STATE_PROGRESSED, STATE_STABLE, 0.0),
        (STATE_PROGRESSED, STATE_INTERMEDIATE, 0.0),
    ])
    transition_group_treatment = transition_model([
        (STATE_STABLE, STATE_INTERMEDIATE, 0.030),
        (STATE_STABLE, STATE_PROGRESSED, 0.00005),
        (STATE_INTERMEDIATE, STATE_STABLE, 0.150),
        (STATE_INTERMEDIATE, STATE_PROGRESSED, 0.0005),
        (STATE_PROGRESSED, STATE_STABLE, 0.020),
        (STATE_PROGRESSED, STATE_INTERMEDIATE, 0.050),
    ])

    return {
        "baseline_a": transition_group_a,
        "baseline_b": transition_group_b,
        "treatment": transition_group_treatment,
    }


def define_measurements():
    return MeasurementPanel([
        GaussianInstrument(label, state_params)
        for label, state_params in DEFAULT_MEASUREMENT_PARAMS.items()
    ])


def define_followups(transition_groups, instrument_collection):
    stay_spec_by_state = {
        STATE_STABLE: {"prob": 0.0001, "stay": {"duration": 2}},
        STATE_INTERMEDIATE: {"prob": 0.001, "stay": {"duration": [2, 10]}},
        STATE_PROGRESSED: {"prob": 0.01, "stay": {"duration": [5, 20]}},
    }
    post_stay_intervention = PostStayIntervention(
        "Treatment",
        {
            STATE_STABLE: {
                "prob": 0.05,
                "transitionGroup": transition_groups["treatment"],
                "duration": "stay",
            },
            STATE_INTERMEDIATE: {
                "prob": 0.10,
                "transitionGroup": transition_groups["treatment"],
                "duration": "stay",
            },
            STATE_PROGRESSED: {
                "prob": 0.20,
                "transitionGroup": transition_groups["treatment"],
            },
        },
        ["TRT-POST"],
    )
    return [
        TimeTriggeredFollowUp("Baseline", 0, instrument_collection),
        StateTriggeredFollowUp("Admission Type 1", stay_spec_by_state, instrument_collection, post_stay_intervention),
    ]


def define_population(followups, transition_groups):
    return Population(
        npat=DEFAULT_POPULATION_SIZE,
        age_range=DEFAULT_AGE_RANGE,
        followups=followups,
        groups=[transition_groups["baseline_a"], transition_groups["baseline_b"]],
        group_weights=DEFAULT_GROUP_WEIGHTS,
        start_states=DEFAULT_START_STATES,
        start_state_weights=DEFAULT_START_STATE_WEIGHTS,
    )


def validate_dataset(patients, dataset):
    assert patients, "Simulation produced no patients."
    assert dataset, "Simulation produced no records."
    assert all("PID" in record and "time" in record for record in dataset)
    assert all("followup" in record and "state" in record for record in dataset)


def build_dataset():
    transition_groups = define_transition_groups()
    instrument_collection = define_measurements()
    followups = define_followups(transition_groups, instrument_collection)
    population = define_population(followups, transition_groups)
    patients = population.generate()
    dataset = [record for patient in patients for record in patient.to_records(DEFAULT_FOLLOWUP_HORIZON_DAYS)]
    validate_dataset(patients, dataset)
    return patients, dataset


# ============================================================
# Output contract. Do not change unless requested.
# ============================================================

def main():
    patients, dataset = build_dataset()
    stay_summary = summarize_stays(patients)

    log(f"n={len(patients)} patients with a total of {len(dataset)} follow-ups")
    log("Stay summary:")
    log(f"  total stay days: {stay_summary['totals']['totalStayDays']}")
    log(f"  total stay episodes: {stay_summary['totals']['totalStayEpisodes']}")
    log(f"  avg stay days/patient: {stay_summary['avgStayDays']:.2f}")
    log(f"  avg stay episodes/patient: {stay_summary['avgStayEpisodes']:.2f}")
    log(f"  per-patient (first 5): {json.dumps(stay_summary['perPatient'][:5], separators=(',', ':'))}")

    csv_text = records_to_csv(dataset)
    if csv_text:
        print(csv_text)


if __name__ == "__main__":
    main()
\end{lstlisting}

\startsupplement{S4}{S4}\layoutcode\codelayout\lstset{style=htmlcode}

\suppmaketitle{Supplement 4: \\ HTML Reporting Template}{Model reference and source listing for \code{index.html}}

\begin{suppabstract}
\noindent
\code{index.html} is a single-file, self-contained HTML reporting template that ships alongside the code template \code{syntheticcohort.py} (Supplement 3). Opened in a browser, it runs a small embedded Python script client-side (via Pyodide) and renders interactive longitudinal plots of the resulting measurements with Vega-Lite: a marker selector, one line per patient with tooltips, a run log, and a CSV export button. The shipped file demonstrates this behaviour on placeholder demo markers; in the agentic workflow, the agent adapts a copy of the file to the use-case specification while keeping the reporting structure. This document describes the page structure and the reporting contract, tabulates the shipped demo parameterization, and reproduces the complete source in code notation.
\end{suppabstract}

\section{Scope and interface}

The template is a single \code{index.html} file with no build step and no server
component: it is opened directly in a browser. It loads three libraries from
public content delivery networks at view time:

\begin{center}
\begin{tabular}{@{}lp{9.2cm}@{}}
\toprule
Dependency & Role \\
\midrule
Pyodide v0.26.4 & CPython runtime compiled to WebAssembly; executes the embedded Python script \\
Vega-Lite v5 (with Vega v5) & Grammar of interactive graphics; chart specification and rendering \\
Vega-Embed v6 & Embeds the compiled Vega-Lite specification into the page \\
\bottomrule
\end{tabular}
\end{center}

\noindent
The page is titled \code{Synthetic Longitudinal Patient Data} and arranges its
content in a responsive two-column grid: a chart card (heading
\code{Longitudinal Markers}, marker selector, save button, status line, chart
area) and a log panel (read-only textarea). Below a viewport width of 800\,px the
grid collapses to a single column.

Unlike \code{syntheticcohort.py}, the shipped template is fully self-contained:
it does not read the generator's CSV output. Instead, its embedded Python script
generates a small demo dataset in the browser (Section \ref{s4:sec:embeddedgen}), so
that the reporting behaviour can be inspected without any other file. In the
agentic workflow, the agent adapts a copy of the file to the use case ---
replacing the demo data source with the cohort-specific content --- while keeping
the page structure (Supplement 1, Section S1.2).

\section{Page structure and reporting components}

The page consists of four interacting components.

\begin{description}[leftmargin=2.2em, style=nextline]
  \item[Marker selector.] A dropdown that lists the markers contained in the data
  as \code{name (unit)}. It is disabled while the data is generated and populated
  once generation completes; changing the selection re-renders the chart.
  \item[Chart area.] A Vega-Lite line chart, rendered as SVG: one line with
  point markers per patient over the time points, coloured by patient
  (Tableau~20 scheme), with tooltips for patient, time point, marker, value, and
  unit; the chart title states the marker and its unit. Axis and legend fonts
  inherit the page font; the legend is placed below the chart in six columns.
  \item[Log panel.] A read-only textarea that captures the Python execution:
  standard output is appended as-is, standard error is prefixed with
  \code{ERROR:}. The panel serves as a visible audit trail of the data
  generation step.
  \item[Save CSV button.] Exports the records as CSV. Where the File System
  Access API is available, a native save dialog opens with the suggested file
  name \code{synthetic-longitudinal-markers.csv}; otherwise the file is offered
  as a download. CSV writing quotes every cell and doubles embedded quotes; the
  header is the union of all record keys in first-seen order, mirroring the
  generator's CSV contract (Supplement 3, Section S3.1).
\end{description}

A status line next to the selector reports the progress
(\code{Initializing}, \code{Generating data}, \code{Failed}) and is cleared on
success. If generation or rendering fails, the status line shows \code{Failed}
and the error stack is written to the log panel.

\section{Embedded data generation and JSON contract}
\label{s4:sec:embeddedgen}

The template embeds a Python script as a template literal. The script is executed
by Pyodide when the page loads; its \code{print()} output appears in the log
panel, and its final expression --- a \code{json.dumps(...)} string --- is
returned to JavaScript, parsed, and used as the data source for the selector and
the chart.

The script generates a synthetic demo cohort: a fixed set of markers observed on
a fixed grid of time points for a fixed number of patients, with a per-patient
random effect, a per-patient severity factor, a deterministic periodic wave, and
Gaussian noise. For patient $p$ (index $i$, starting at 1), time point $t$, and
marker $m$, the generated value is
\[
X_{i,t,m} \;=\; \mathrm{base}_m
\;+\; \mathrm{severity}_i \cdot \mathrm{trend}_m \cdot t
\;+\; \mathrm{wave}_m \cdot \sin\!\Bigl(\tfrac{2\pi}{24}\,t + 0.37\,i\Bigr)
\;+\; s_m \cdot e_i
\;+\; \varepsilon,
\]
with $e_i \sim N(0, 0.7^2)$, $\mathrm{severity}_i \sim U(0.75, 1.35)$,
$\varepsilon \sim N(0, \mathrm{noise}_m^2)$, marker-specific scale
$s_m = 13$ for \code{Platelets} and $s_m = 1$ otherwise, and clipping at
$0.05$ ($80$ for \code{Platelets}). Values are rounded to two decimals. The
random generator is seeded with $42$, so the shipped page always produces the
same dataset. The script additionally prints a run summary (record count,
cohort size, and per-marker means by time point) to standard output, which the
log panel displays.

The returned JSON object has three keys:

\begin{center}
\begin{tabular}{@{}lp{9.5cm}@{}}
\toprule
Key & Content \\
\midrule
\code{markers} & list of \{\code{name}, \code{unit}\} objects, in definition order \\
\code{time\_points} & the ordered list of observation time points \\
\code{records} & one flat object per measurement: \code{patient}, \code{time\_point}, \code{marker}, \code{value}, \code{unit} \\
\bottomrule
\end{tabular}
\end{center}

\noindent
This record schema is the template's reporting contract: the chart, the selector,
and the CSV export consume only these keys, so an adapted data source that
produces the same schema renders without further changes.

\section{Default parameterization}

The shipped demo dataset uses the following marker parameters (Table~\ref{s4:tab:markers})
and cohort settings (Table~\ref{s4:tab:cohort}).

\begin{table}[htbp]
\centering
\small
\begin{tabular}{@{}l r@{}l r@{}l r@{}l r@{}l l@{}}
\toprule
Marker & \multicolumn{2}{c}{Base} & \multicolumn{2}{c}{Trend} & \multicolumn{2}{c}{Wave} & \multicolumn{2}{c}{Noise} & Unit \\
\midrule
\code{CRP}         & 7. & 5   & $-0$. & 42   & 1. & 25  & 0. & 55 & mg/L \\
\code{Hemoglobin}  & 12. & 6  & 0. & 10    & 0. & 34  & 0. & 28 & g/dL \\
\code{Neutrophils} & 5. & 8   & $-0$. & 13   & 0. & 72  & 0. & 34 & 10\textsuperscript{9}/L \\
\code{Platelets}   & 255 &    & 2. & 8     & 12. & 0  & 8. & 5  & 10\textsuperscript{9}/L \\
\bottomrule
\end{tabular}
\caption{Demo marker parameters: intercept (\code{base}), linear
\code{trend} per time point, amplitude of the periodic \code{wave}, and standard
deviation of the Gaussian \code{noise}.}
\label{s4:tab:markers}
\end{table}

\begin{table}[htbp]
\centering
\small
\begin{tabular}{@{}lll@{}}
\toprule
Parameter & Value & Meaning \\
\midrule
\code{patient\_count} & 12 & number of synthetic patients (\code{P01}--\code{P12}) \\
\code{time\_points} & $(0,2,4,8,12,16,24)$ & observation grid, interpreted as weeks \\
\code{random.seed} & 42 & seed of the embedded generator \\
Patient effect & $N(0,0.7^2)$ & per-patient offset $e_i$, shared across markers \\
Severity factor & $U(0.75,1.35)$ & per-patient multiplier on the marker trend \\
Platelet scale & 13 & amplifies the patient effect for \code{Platelets} \\
Clipping & $0.05$ / $80$ & lower bound; $80$ applies to \code{Platelets} \\
\bottomrule
\end{tabular}
\caption{Demo cohort settings.}
\label{s4:tab:cohort}
\end{table}

The demo markers and units are placeholders with no disease-specific meaning;
they demonstrate the selector, the tooltip layout, and the CSV export. The
periodic wave has a period of 24 time units with a patient-specific phase shift
of $0.37\,i$, producing visually distinct but regular patient trajectories.

\section{Extension points}

The template is designed so that the division between report infrastructure and
data content is easy to communicate to an LLM agent:

\begin{itemize}
  \item \emph{Report infrastructure (kept stable):} the page skeleton and
  styling, the Pyodide/Vega-Lite loading, the selector--chart--log--export
  wiring, the CSV writing helpers, and the status/error handling.
  \item \emph{Data content (adapted per use case):} the embedded Python script
  (its marker set, cohort definition, and output schema instantiation) and the
  chart specification where the encoding axes or tooltips must follow the
  cohort's instruments.
\end{itemize}

\noindent
Unlike \code{syntheticcohort.py}, the file does not mark fixed and modifiable
regions in source comments; the division above is the convention followed in the
agentic workflow. The two generation prompts instruct the agent to copy
\code{index.html} (e.g., to \code{index\_MS.html}) before modifying it, so that
the shipped template remains untouched (Supplement 1, Section S1.2). The report
generated within run 12 of the MS benchmark (\code{index\_MS.html}) exemplifies
an adapted copy (Supplement 1, Section S1.6). Any adaptation that keeps the
\{\code{markers}, \code{time\_points}, \code{records}\} JSON schema renders
without changes to the infrastructure components.

\section{Complete source listing}

The following is the exact contents of \code{index.html}, reproduced in code
notation with line numbers for reference.

\begin{lstlisting}[style=htmlcode]
<!doctype html>
<html lang="en">
<head>
  <meta charset="utf-8">
  <meta name="viewport" content="width=device-width, initial-scale=1">
  <title>Synthetic Longitudinal Patient Data</title>
  <script src="https://cdn.jsdelivr.net/pyodide/v0.26.4/full/pyodide.js"></script>
  <script src="https://cdn.jsdelivr.net/npm/vega@5"></script>
  <script src="https://cdn.jsdelivr.net/npm/vega-lite@5"></script>
  <script src="https://cdn.jsdelivr.net/npm/vega-embed@6"></script>
  <style>
    body { margin: 2rem; font: 16px/1.4 sans-serif; color: #222; background: #fafafa; }
    main { max-width: 1100px; margin: auto; }
    h1, h2 { font-size: 20px; line-height: 1.4; }
    .shell { display: grid; grid-template-columns: 1fr 320px; gap: 1rem; }
    .card { padding: 1rem; border: 1px solid #ddd; border-radius: 8px; background: white; }
    aside.card { display: flex; flex-direction: column; }
    .controls { display: flex; justify-content: space-between; gap: 1rem; margin-bottom: 1rem; }
    button, select, textarea { font: inherit; }
    select { margin-left: 0.5rem; }
    #vis { width: 100%; overflow-x: auto; }
    textarea { flex: 1; width: 100%; min-height: 0; box-sizing: border-box; resize: none; font: 13px/1.4 monospace; }
    @media (max-width: 800px) { .shell { grid-template-columns: 1fr; } }
  </style>
</head>
<body>
  <main>
    <section class="shell">
      <div class="card chart-card">
        <h1>Longitudinal Markers</h1>
        <div class="controls">
          <label for="marker-select">
            Marker
            <select id="marker-select" disabled>
              <option>Loading Pyodide...</option>
            </select>
          </label>
          <button id="save-csv" type="button" disabled>Save CSV</button>
          <span class="status" id="status">Initializing</span>
        </div>
        <div id="vis"></div>
      </div>

      <aside class="card">
        <h2>Log</h2>
        <textarea id="log" readonly>Starting Pyodide...</textarea>
      </aside>
    </section>
  </main>

  <script>
    const logField = document.getElementById("log");
    const markerSelect = document.getElementById("marker-select");
    const saveCsvButton = document.getElementById("save-csv");
    const statusField = document.getElementById("status");
    const pageFont = getComputedStyle(document.body).fontFamily;
    const regularFontSize = 16;
    const headingFontSize = 20;

    const pythonScript = String.raw`
import json
import math
import random
from collections import defaultdict
from statistics import mean

random.seed(42)

markers = {
    "CRP": {"base": 7.5, "trend": -0.42, "wave": 1.25, "noise": 0.55, "unit": "mg/L"},
    "Hemoglobin": {"base": 12.6, "trend": 0.10, "wave": 0.34, "noise": 0.28, "unit": "g/dL"},
    "Neutrophils": {"base": 5.8, "trend": -0.13, "wave": 0.72, "noise": 0.34, "unit": "10^9/L"},
    "Platelets": {"base": 255, "trend": 2.8, "wave": 12.0, "noise": 8.5, "unit": "10^9/L"},
}

patient_count = 12
time_points = [0, 2, 4, 8, 12, 16, 24]
records = []

for patient_idx in range(1, patient_count + 1):
    patient_id = f"P{patient_idx:02d}"
    patient_effect = random.gauss(0, 0.7)
    severity = random.uniform(0.75, 1.35)

    for time_point in time_points:
        for marker_name, params in markers.items():
            marker_scale = 13.0 if marker_name == "Platelets" else 1.0
            circadian_like_wave = math.sin((time_point / 24.0 * math.tau) + patient_idx * 0.37)
            value = (
                params["base"]
                + severity * params["trend"] * time_point
                + params["wave"] * circadian_like_wave
                + patient_effect * marker_scale
                + random.gauss(0, params["noise"])
            )

            if marker_name != "Platelets":
                value = max(0.05, value)
            else:
                value = max(80.0, value)

            records.append({
                "patient": patient_id,
                "time_point": time_point,
                "marker": marker_name,
                "value": round(value, 2),
                "unit": params["unit"],
            })

print(f"Generated {len(records)} measurements")
print(f"Patients: {patient_count}; time points: {len(time_points)}; markers: {len(markers)}")
print("")
print("Per-marker average by time point")
print("--------------------------------")

values_by_marker_time = defaultdict(list)
for record in records:
    values_by_marker_time[(record["marker"], record["time_point"])].append(record["value"])

for marker_name in markers:
    unit = markers[marker_name]["unit"]
    print(f"{marker_name} ({unit})")
    for time_point in time_points:
        values = values_by_marker_time[(marker_name, time_point)]
        print(f"  week {time_point:>2}: mean={mean(values):>7.2f}, n={len(values)}")
    print("")

json.dumps({
    "markers": [
        {"name": name, "unit": params["unit"]}
        for name, params in markers.items()
    ],
    "time_points": time_points,
    "records": records,
})
`;

    function appendLog(text) {
      const prefix = logField.value.trim() ? "\n" : "";
      logField.value += `${prefix}${text}`;
      logField.scrollTop = logField.scrollHeight;
    }

    function markerUnit(data, markerName) {
      return data.markers.find((marker) => marker.name === markerName)?.unit ?? "";
    }

    function csvEscape(value) {
      if (value === null || value === undefined) return "";
      const text = typeof value === "object" ? JSON.stringify(value) : String(value);
      return `"${text.replace(/"/g, '""')}"`;
    }

    function recordsToCsv(records) {
      if (!records.length) return "";
      const headers = [...new Set(records.flatMap((record) => Object.keys(record)))];
      return [
        headers.map(csvEscape).join(","),
        ...records.map((record) => headers.map((header) => csvEscape(record[header])).join(",")),
      ].join("\n");
    }

    function downloadCsv(csv) {
      const blob = new Blob([`${csv}\n`], { type: "text/csv;charset=utf-8" });
      const url = URL.createObjectURL(blob);
      const link = document.createElement("a");
      link.href = url;
      link.download = "synthetic-longitudinal-markers.csv";
      document.body.appendChild(link);
      link.click();
      link.remove();
      URL.revokeObjectURL(url);
    }

    async function saveCsv(records) {
      const csv = recordsToCsv(records);
      if (!csv) return;

      if (!window.showSaveFilePicker) {
        downloadCsv(csv);
        return;
      }

      const handle = await window.showSaveFilePicker({
        suggestedName: "synthetic-longitudinal-markers.csv",
        types: [{
          description: "CSV file",
          accept: { "text/csv": [".csv"] },
        }],
      });
      const writable = await handle.createWritable();
      await writable.write(`${csv}\n`);
      await writable.close();
    }

    function saveCsvWithFallback(records) {
      saveCsv(records).catch((error) => {
        if (error.name !== "AbortError") {
          appendLog(`CSV save failed: ${error.message || error}`);
        }
      });
    }

    async function renderChart(data, markerName) {
      const unit = markerUnit(data, markerName);
      const filteredRecords = data.records.filter((record) => record.marker === markerName);

      const spec = {
        $schema: "https://vega.github.io/schema/vega-lite/v5.json",
        width: "container",
        height: 430,
        background: "transparent",
        data: { values: filteredRecords },
        title: {
          text: `${markerName} over time`,
          subtitle: unit ? `Value (${unit}) for each synthetic patient` : "Value for each synthetic patient",
          anchor: "start",
          font: pageFont,
          fontSize: headingFontSize,
          subtitleFont: pageFont,
          subtitleFontSize: regularFontSize,
          color: "#15201f",
          subtitleColor: "#5d6b68",
        },
        mark: {
          type: "line",
          point: { filled: true, size: 54 },
          strokeWidth: 2.5,
        },
        encoding: {
          x: {
            field: "time_point",
            type: "quantitative",
            title: "Time point (weeks)",
            axis: { grid: true, tickMinStep: 1 },
          },
          y: {
            field: "value",
            type: "quantitative",
            title: unit ? `${markerName} (${unit})` : markerName,
            scale: { zero: false },
          },
          color: {
            field: "patient",
            type: "nominal",
            title: "Patient",
            scale: { scheme: "tableau20" },
          },
          detail: { field: "patient" },
          tooltip: [
            { field: "patient", type: "nominal", title: "Patient" },
            { field: "time_point", type: "quantitative", title: "Week" },
            { field: "marker", type: "nominal", title: "Marker" },
            { field: "value", type: "quantitative", title: "Value" },
            { field: "unit", type: "nominal", title: "Unit" },
          ],
        },
        config: {
          view: { stroke: null },
          axis: {
            labelFont: pageFont,
            titleFont: pageFont,
            labelFontSize: regularFontSize,
            titleFontSize: regularFontSize,
            labelColor: "#33413f",
            titleColor: "#15201f",
            gridColor: "#e2d6c4",
          },
          legend: {
            labelFont: pageFont,
            titleFont: pageFont,
            labelFontSize: regularFontSize,
            titleFontSize: regularFontSize,
            orient: "bottom",
            columns: 6,
          },
        },
      };

      await vegaEmbed("#vis", spec, { actions: false, renderer: "svg" });
    }

    async function main() {
      try {
        const pyodide = await loadPyodide({
          stdout: (text) => appendLog(text),
          stderr: (text) => appendLog(`ERROR: ${text}`),
        });

        logField.value = "";
        statusField.textContent = "Generating data";
        const rawJson = pyodide.runPython(pythonScript);
        const data = JSON.parse(rawJson);

        markerSelect.innerHTML = "";
        for (const marker of data.markers) {
          const option = document.createElement("option");
          option.value = marker.name;
          option.textContent = `${marker.name} (${marker.unit})`;
          markerSelect.appendChild(option);
        }

        markerSelect.disabled = false;
        saveCsvButton.disabled = false;
        markerSelect.addEventListener("change", () => renderChart(data, markerSelect.value));
        saveCsvButton.addEventListener("click", () => saveCsvWithFallback(data.records));

        await renderChart(data, markerSelect.value);
        statusField.textContent = "";
      } catch (error) {
        statusField.textContent = "Failed";
        appendLog(error.stack || String(error));
      }
    }

    main();
  </script>
</body>
</html>
\end{lstlisting}

\end{document}